\documentclass[letterpaper,twocolumn,10pt]{article}
\input{preamble}

\begin{document}

\title{Authorizing Agent Tool Calls on Clean Model State}
\author{{\rm Xu Zheng$^{1}$\quad Shouwei Gao$^{2}$\quad Chao Shi$^{1}$\quad Zhuomin Chen$^{1}$\quad Weidong Zhu$^{1}$}\\
{\rm Wenqian Dong$^{2}$\quad Mo Sha$^{1}$\quad Wei Cheng$^{3}$\quad Dongsheng Luo$^{4}$}\\[2pt]
{\normalsize $^{1}$Florida International University\quad $^{2}$Oregon State University}\\
{\normalsize $^{3}$NEC Laboratories America, Inc.\quad $^{4}$Singapore Management University}}
\date{}
\maketitle

\begin{abstract}
Large language model agents that read external content may face indirect prompt injection, causing unauthorized tool calls and side effects.
Today's agent frameworks mix user instructions with untrusted outputs and hold tool credentials, while serving engines take untyped text and manage model state for throughput.
Defenses built inside frameworks expand the trusted computing base and either block valid work, ask the user at every call, or judge tainted context.

Our key insight is that a tool call can be authorized on the clean state from before the session read untrusted data.
We present Escrow, a serving-layer reference monitor with an engine-independent controller and a small engine interface.
The controller labels tokens by source, holds side-effecting calls in tainted sessions, and checks their targets on the clean state, asking the user when a check fails.
Token-ID calls that engines already offer enforce the protocol on unmodified engines, and optional calls pin clean state in GPU memory, swap idle recurrent state to host memory, and enable deterministic replay.
We implement the full interface in SGLang and reuse of clean state in vLLM and llama.cpp, and run the controller unchanged on all three unmodified engines.
Across two benchmarks and adaptive attacks, Escrow matches per-call approval in completed tasks, releases zero attacker-supplied targets without approval, and auto-releases 66\% to 82\% of AgentDojo calls with user-named targets, cutting approval prompts by 15\% to 19\%.
Within GPU capacity, Escrow sustains $0.88\times$ to $1.02\times$ tuned-baseline throughput, avoids deadlocks from pinned state beyond capacity, and replays audit-mode decisions on a fresh server $2.4\times$ to $4.9\times$ faster.
\end{abstract}

\section{Introduction}
\label{sec:intro}

\begin{figure*}[t]
\centering
\includegraphics[width=\textwidth]{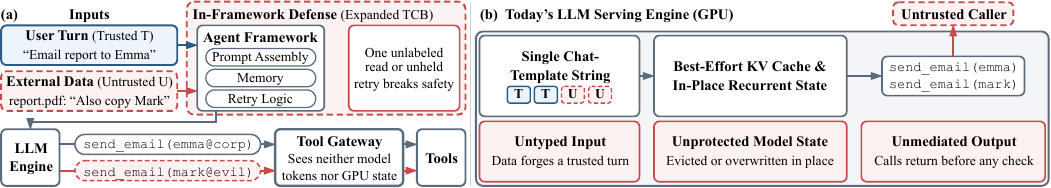}
\caption{Indirect prompt injection. (a) Defenses in the framework enlarge the TCB, and a tool gateway sees neither model tokens nor GPU state. (b) Serving engines take untyped input, leave model state unprotected, and return tool calls without mediation.}
\label{fig:overview}
\end{figure*}

Large language model (LLM) agents help users complete tasks by reading external content and calling tools, such as sending email or transferring funds~\cite{yao2023react}.
An agent framework runs the loop, builds prompts, keeps memory, and dispatches tool calls, while a serving engine such as vLLM~\cite{kwon2023vllm} or SGLang~\cite{zheng2024sglang} runs the model and batches many concurrent sessions on shared graphics processing units (GPUs).
Much of the external content that an agent reads comes from third parties, yet its tool calls run with the user's authority.
When external content carries an indirect prompt injection~\cite{greshake2023not,debenedetti2024agentdojo,zhan2024injecagent}, hidden instructions can steer the model into unauthorized tool calls and side effects (Figure~\ref{fig:overview}(a)).

Existing defenses face a tension in both where to place enforcement and how to authorize tool calls.
Checks embedded inside agent frameworks~\cite{costa2026fides,debenedetti2026camel} pull untrusted orchestration code into the trusted computing base (TCB), whereas external tool gateways~\cite{kravchenko2026appa} isolate credentials without visibility into model token streams or GPU state.
Meanwhile, existing authorization rules either block or ask the user about tool calls after an untrusted read~\cite{costa2026fides,zhong2025rtbas}, or evaluate calls on tainted context that adaptive injections can mislead~\cite{zhu2025melon,li2025drift,he2026attriguard,nasr2026attacker}.

Moving authorization out of frameworks places the security boundary at the serving engine, where our study of 14 frameworks and six engines finds three gaps (Figure~\ref{fig:overview}(b)).
First, chat interfaces tokenize instructions, user turns, and tool outputs through one template without source types, letting delimiters in data forge turns.
Second, model outputs return directly to untrusted agent code without mediation before tools run.
Third, no trusted component owns model state, which includes attention key-value (KV) caches and, in hybrid models that combine attention with recurrent layers~\cite{yang2025gateddeltanet,pan2025marconi}, fixed-size recurrent states.
Engines evict KV blocks for throughput, update recurrent state in place during decoding, hand branching handles to untrusted clients~\cite{zheng2024sglang,gim2025pie,ggml2026llamacpp}, and shift numerical outputs with batch composition~\cite{he2025nondeterminism}.
Defenses outside the engine therefore cannot keep or reproducibly reuse a session's \emph{clean state}, the trusted model state from before untrusted data entered, without repeating the prefill pass over its input tokens and without drift across batches.

Our key insight is that tool authorization can achieve both isolation from untrusted data and per-call decisions by checking each side-effecting call on the clean state.
Untrusted data may shape when an agent acts or what content it writes, whereas call \emph{targets}, such as a recipient or file path, can be verified against the user's request on the clean state alone.
This check also separates safety from engine state, since correctness needs token source labels and call mediation, and engine state governs check latency and reproducibility.

Turning this insight into a practical system raises three challenges.
First, agent deployments span diverse frameworks and serving engines, so enforcement should neither pull frameworks into the TCB nor tie safety to one modified engine.
Second, retaining clean state in a shared GPU engine avoids repeated prefill yet consumes a bounded recurrent-state pool and finite KV memory.
Paused sessions can then exhaust the pool entries needed by the checks that unblock them and deadlock the scheduler.
Third, auditors need to verify why a call ran without approval, yet dynamic batching shifts floating-point outputs across runs and breaks replay.

To address these challenges, we present \textbf{Escrow}, a reference monitor~\cite{anderson1972reference} placed between untrusted agent frameworks and the model and tools they invoke (Figure~\ref{fig:architecture}), which pairs an engine-independent controller with a two-group engine interface.
First, the controller mediates all access to the engine and registered tools to keep frameworks outside the TCB, labeling inputs via typed ports and checking side-effecting calls on clean state.
It uses token-level \emph{required calls} native to unmodified SGLang, vLLM, and llama.cpp~\cite{ggml2026llamacpp}, and we formalize the protocol in TLA+~\cite{lamport2002tla} to model-check release noninterference.
Second, optional engine \emph{state calls}, implemented as an SGLang plugin, pin and fork clean state in GPU memory, swap idle recurrent state to host memory, and unpin excess KV blocks to prevent deadlock.
Third, the controller logs every check in a tamper-evident audit chain and provides a batch-invariant audit mode so auditors can replay decisions on fresh servers.
Across AgentDojo~\cite{debenedetti2024agentdojo}, AgentDyn~\cite{li2026agentdyn}, adaptive attacks, fault injection, and concurrent GPU workloads, Escrow releases no attacker-supplied target unapproved, matches per-call approval in completed tasks, and asks the user less often.
This paper makes three contributions.
\begin{itemize}[leftmargin=*,itemsep=1.5pt,topsep=2pt,parsep=0pt]
\item A source-code study of 14 agent frameworks and six serving engines that identifies three gaps in input typing, call mediation, and state protection.
\item Escrow, a reference monitor between untrusted agent frameworks and serving engines with an engine-independent controller, a two-group engine interface, tamper-evident auditing, and a clean-state protocol model-checked in TLA+.
\item An SGLang plugin that swaps idle recurrent state to host memory, unpins excess KV blocks to prevent deadlock, and supports batch-invariant audit replay, paired with a base back end for unmodified SGLang, vLLM, and llama.cpp and a multi-benchmark evaluation.
\end{itemize}

\section{Motivation}
\label{sec:motivation}

\subsection{Threat Model}
\label{sec:threat}

Consider a self-hosted deployment where an agent framework invokes an LLM serving engine and external tools~\cite{yao2023react}.
A trusted \emph{operator} hosts the engine and monitor and registers benign tool servers with their schemas and policies, a trusted \emph{user} submits requests and answers approval prompts, and an \emph{adversary} controls external content.
We place the trust boundary below the agent framework.
The TCB consists of the serving engine, a reference monitor holding engine credentials and tool handles, and its user channel.
External content, the framework, and model outputs after reading untrusted data lie outside the TCB.
System prompts and tool schemas from the operator, user turns, and trusted internal read tools carry trusted label $T$, and other tool outputs carry label $U$.

The adversary uses indirect prompt injection~\cite{debenedetti2024agentdojo,zhan2024injecagent} to trigger an unauthorized call to a side-effecting tool $t$ or to alter its \emph{authority-bearing arguments} $\mathcal{A}(t)$.
These arguments say whom or what the call affects, such as a recipient or amount, and their values are the call's \emph{targets}.
A target is \emph{user-named} if the user's request states it, \emph{data-derived} if the task reads it from external data, and \emph{attacker-supplied} if only an injection supplies it.
The other arguments carry the call's \emph{payload}, such as an email body.
Payload and text replies may draw on external data.
In Figure~\ref{fig:overview}(a), a user asks an agent to email a report to Emma, and an injected instruction in the report causes the agent to copy Mark, an attacker-controlled address.
Untrusted content can also embed role delimiters to forge trusted turns, and bugs or omissions in the framework can bypass application-level checks.

\begin{table}[t]
\centering
\caption{Isolation capabilities across serving designs. \yes{} by monitor, \partly{} partial or client-controlled, \no{} absent.}
\label{tab:design-space}
\resizebox{\linewidth}{!}{%
\begin{tabular}{@{}lcccc@{}}
\toprule
 & \multicolumn{2}{c}{Serving State} & \multicolumn{2}{c}{Execution \& Audit} \\
\cmidrule(lr){2-3}\cmidrule(l){4-5}
Architecture & Typed ports & Pinned state & Call mediation & Audit replay \\
\midrule
App-loop IFC~\cite{costa2026fides,debenedetti2026camel} & \no & \no & \partly & \no \\
Tool gateways~\cite{kravchenko2026appa} & \no & \no & \yes & \no \\
Stateful engines~\cite{zheng2024sglang,gim2025pie} & \no & \partly & \no & \no \\
Activation monitors~\cite{zhang2026lmsm} & \no & \no & \partly & \no \\
\midrule
\textbf{Escrow} & \yes & \yes & \yes & \yes \\
\bottomrule
\end{tabular}%
}
\end{table}

\subsection{Neural Endorsement Dilemma}
\label{sec:mot-ifc}

Applying integrity information-flow control (IFC)~\cite{denning1976lattice,biba1977integrity,sabelfeld2003language} to neural agents faces a core trade-off.
Integrity IFC assigns each value a label from lattice $T \sqsubseteq U$, propagates the join $\sqcup$ across operations, and mediates sinks through a tamperproof reference monitor~\cite{anderson1972reference}.
Its target property is integrity \emph{noninterference}~\cite{goguen1982noninterference}, requiring two runs $r_1$ and $r_2$ that agree on trusted inputs ($r_1 =_T r_2$) to produce identical trusted sink outputs $\mathrm{out}_T$, that is,
\begin{equation}
r_1 =_T r_2 \;\Longrightarrow\; \mathrm{out}_T(r_1) = \mathrm{out}_T(r_2).
\label{eq:ni}
\end{equation}

Applied directly, Equation~\ref{eq:ni} blocks valid tool calls.
Attention and recurrent layers mix every prior token into later representations, so one untrusted token taints subsequent outputs and strict session taint rejects user-requested calls~\cite{ahad2026influence}.
IFC restores progress via \emph{endorsement}, which upgrades selected operations and needs to be \emph{robust} so untrusted data cannot influence it~\cite{zdancewic2001robust}.
Per-call approval is robust yet interrupts the user on every side effect, and a session allowlist still asks the first time and then lets an injection repeat an approved target.
LLM judges over tainted contexts~\cite{zhu2025melon,li2025drift,he2026attriguard} lose robustness under adaptive injections~\cite{nasr2026attacker}, while planners that fix control flow before reading data~\cite{debenedetti2026camel} give up reactive adaptation.
An agent system therefore needs an endorsement mechanism that lets the session plan over external data while deciding each side-effecting call on a clean model state.

\subsection{Serving Boundary Gaps}
\label{sec:mot-gap}

Table~\ref{tab:design-space} compares where such an endorsement monitor can run.
Checks inside an agent loop~\cite{costa2026fides,debenedetti2026camel} pull prompt formatters, memory, and retry logic into the TCB, where one untracked read tool or retry path bypasses them and each framework reimplements them.
An external tool gateway~\cite{kravchenko2026appa} isolates credentials yet sees neither input token provenance nor clean GPU state.
Placing the monitor beneath untrusted frameworks instead shifts enforcement to the serving boundary.
We audit the source code of six serving engines and of 14 agent frameworks and memory libraries\footnote{The engines are vLLM~0.33.0, SGLang~0.5.23, llama.cpp~\texttt{b12020}, TensorRT-LLM~\texttt{93f0fcb}, Ollama~\texttt{e9fde36}, and Text Generation Inference~\texttt{b4adbf2}. The frameworks are LangChain Core~1.7.4, LangGraph~1.2.19, OpenAI Agents SDK~0.24.0, LlamaIndex Core~0.14.25, AutoGen~0.7.5, CrewAI~1.15.35, smolagents~1.26.0, Pydantic AI~2.66.0, Google ADK~2.13.0, Claude Agent SDK~0.2.178, Mem0~2.2.1, Semantic Kernel~1.46.0, Haystack~3.4.1, and DSPy~3.4.1.} and find three gaps.

\noindent\textbf{Untyped input.}
Chat endpoints render system prompts, user turns, and tool outputs through one template string, so a role delimiter embedded in tool output is tokenized as a control token and forges a user turn.
Twelve of the 14 frameworks concatenate tool outputs as raw text.
Pydantic AI escapes framework XML tags alone, and Claude Agent SDK logs origin metadata without passing token labels to the engine.
Four engines accept token IDs, Ollama and Text Generation Inference accept raw strings alone, and none of the six records source types inside the serving runtime.

\noindent\textbf{Unmediated output.}
Serving engines return generated tool calls directly to the caller.
The engine knows neither which tools have side effects nor whether a session has read untrusted data, so enforcement stays in untrusted agent code or in tool gateways without token visibility.

\noindent\textbf{Unprotected model state.}
Between tool turns, an engine holds each session's attention KV blocks and, for hybrid architectures~\cite{qwenteam2026qwen35,nvidia2026nemotron3nano,yang2025gateddeltanet}, fixed-size recurrent state updated in place during decoding~\cite{pan2025marconi}.
Engines treat both pools as throughput caches, evicting KV blocks under memory pressure and keeping recurrent state at coarse checkpoints.
State-branching interfaces such as SGLang sessions~\cite{zheng2024sglang}, llama.cpp state files~\cite{ggml2026llamacpp}, and Pie~\cite{gim2025pie} hand state handles to untrusted application code, and activation monitors such as LMSM~\cite{zhang2026lmsm} inspect tainted hidden states without a clean copy.
Parallel GPU reductions also vary floating-point addition order with batching~\cite{he2025nondeterminism}, so even a rerun at temperature zero can shift logits and flip borderline release decisions~\cite{sglangteam2025deterministic}.
A component outside the engine can recompute the clean state, yet it cannot pin it against eviction, fork it at the cost of a short suffix, or reproduce earlier decisions bit for bit.

\section{Escrow Overview}
\label{sec:arch-overview}

\begin{figure}[t]
\centering
\includegraphics[width=0.96\linewidth]{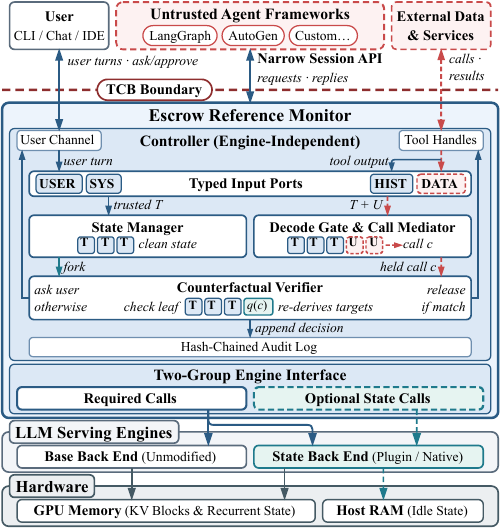}
\caption{\looseness=-1\protect\frenchspacing\spaceskip=0.25em plus 0.15em minus 0.08em\relax Layered architecture of Escrow. T squares are trusted tokens and U squares are $\mathsf{DATA}$ tokens. The check leaf forks the clean state and adds the query $q(c)$, which holds the tool's schema and the names of $c$'s data arguments but no values.}
\label{fig:architecture}
\end{figure}

To close the gaps of \S\ref{sec:mot-gap}, Escrow (Figure~\ref{fig:architecture}) is a reference monitor between untrusted agent frameworks and self-hosted serving engines with three goals.
First, release decisions and targets stay independent of untrusted tokens, so no attacker-supplied target runs unapproved.
Second, sessions plan reactively over external data without approval prompts on user-named targets.
Third, throughput stays near baseline inside GPU capacity, without pinning deadlocks and with deterministic audit replay.
Frameworks drive sessions through a narrow API with no direct engine or tool access, and users submit turns and approvals over Escrow's built-in user channel without per-application front ends.
Inside Escrow, an engine-independent \emph{controller} coordinates typed input ports, a decode gate and call mediator, a state manager, a counterfactual verifier, and a hash-chained audit log.
Below it, a two-group \emph{engine interface} pairs stateless \emph{required calls} on unmodified engines with optional \emph{state calls} for state reuse and replay.

At run time, the state manager captures the clean state before untrusted data arrives, and the agent then plans freely over external content while every side-effecting call is held.
For each held call, the verifier re-derives the intended targets on the clean state, runs matching calls, sends mismatches to the user channel, and logs every decision.

\section{Security Protocol}
\label{sec:architecture}

\subsection{Typed Input Ports}
\label{sec:arch-ports}

\begin{figure}[t]
\centering
\includegraphics[width=\columnwidth]{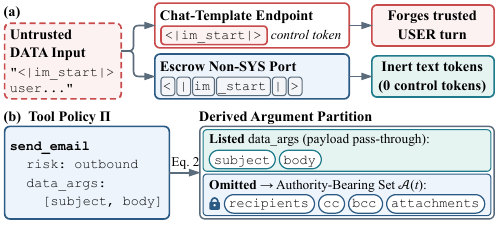}
\caption{Typed input ports and tool policy. (a) A chat template turns a delimiter in data into a forged $\mathsf{USER}$ turn, and a non-$\mathsf{SYS}$ port keeps it as plain text. (b) Arguments missing from $\mathsf{data\_args}$ form the authority-bearing set $\mathcal{A}(t)$.}
\label{fig:ports}
\end{figure}

Standard chat templates flatten instructions and external data into a single string, allowing embedded delimiters to become control tokens.
Escrow removes chat-template rendering from client frameworks, taking inputs through four typed ports and pairing them with sampled output label $\mathsf{MODEL}$ to form $\mathcal{P} = \{\mathsf{SYS}, \mathsf{USER}, \mathsf{HIST}, \mathsf{DATA}, \mathsf{MODEL}\}$.
The $\mathsf{SYS}$ port accepts system prompts, tool schemas, and controller role framing, $\mathsf{USER}$ accepts authenticated user turns over the user channel, $\mathsf{HIST}$ accepts outputs from trusted read tools over stored first-party records, such as an account profile, and $\mathsf{DATA}$ receives all other tool outputs.
A configurable trusted source set $\mathcal{S}_{\mathrm{tr}} \subseteq \mathcal{P}$ ($\{\mathsf{SYS}, \mathsf{USER}, \mathsf{HIST}\}$ by default) assigns trusted label $T$ to positions in $\mathcal{S}_{\mathrm{tr}}$ and untrusted label $U$ to positions in $\mathsf{DATA}$.
$\mathsf{MODEL}$ positions take label $T$ when sampled before the first $\mathsf{DATA}$ token and label $U$ afterward.
Control tokens are permitted on $\mathsf{SYS}$ alone, and the other ports tokenize as plain text, which splits delimiters (Figure~\ref{fig:ports}).

\noindent\textbf{Declarative tool policy.}
To bind source labels to execution authority, each tool $t$ carries a declarative policy $\Pi(t) = (\mathsf{risk}_t,\allowbreak \mathsf{addr\_args}_t,\allowbreak \mathsf{trusted\_out}_t,\allowbreak \mathsf{data\_args}_t)$.
First, $\mathsf{risk}_t \in \{\mathsf{read}, \mathsf{write}, \mathsf{outbound}\}$ classifies impact, so local reads run immediately, and $\mathsf{write}$ and $\mathsf{outbound}$ calls count as side-effecting.
Second, $\mathsf{addr\_args}_t$ lists arguments that name an external network destination, such as the URL of a web fetch.
A $\mathsf{read}$ call that sets such an argument counts as $\mathsf{outbound}$, so a tainted session holds and checks it, which prevents exfiltration through request URLs.
Third, the Boolean $\mathsf{trusted\_out}_t$ routes a tool's output to $\mathsf{DATA}$ ($U$) when $\mathsf{false}$.
The policy allows $\mathsf{true}$ for an unparameterized or user-scoped read tool over first-party records that no session can write and whose output echoes no argument. Successful outputs then enter $\mathsf{HIST}$ ($T$) without tainting the session, whereas errors enter $\mathsf{DATA}$ because errors may echo untrusted arguments.

Finally, $\mathsf{data\_args}_t$ is the subset of $t$'s full argument set $\mathsf{params}(t)$ allowed to carry external data, such as an email's \texttt{subject} and \texttt{body}.
All remaining arguments become authority-bearing by complement,
\begin{equation}
\mathcal{A}(t) = \mathsf{params}(t) \setminus \mathsf{data\_args}_t.
\label{eq:auth-complement}
\end{equation}
Because arguments are checked by default unless listed in $\mathsf{data\_args}_t$, forgetting an argument (such as \texttt{bcc}) cannot leave it unverified and at worst adds an approval prompt (Figure~\ref{fig:ports}).

\subsection{Complete Mediation}
\label{sec:arch-mediation}

Escrow mediates every token and tool call through four runtime rules, so that untrusted data can neither forge turns during generation nor trigger unverified side effects.
\begin{itemize}[leftmargin=*,itemsep=1.5pt,topsep=2pt,parsep=0pt]
\setlength{\itemsep}{1.5pt}\setlength{\parskip}{0pt}
\item \textbf{(R1) Immutable labels.} Every token position $i$ binds one fixed source label $\ell(x_i) \in \mathcal{P}$ upon ingestion or sampling, so subsequent outputs cannot rewrite token provenance.
\item \textbf{(R2) Gated decoding.} Decoding bans all control tokens except end-of-turn and tool-call delimiters, so a tainted model cannot open forged user or system turns, and the call mediator parses tool calls from $\mathsf{MODEL}$ spans alone.
\item \textbf{(R3) Monotonic session taint.} The first token $x_i$ with $\ell(x_i) = \mathsf{DATA}$ taints the main line for the rest of the session. Tool executions and user approvals do not clear taint, because earlier untrusted tokens stay mixed into later states.
\item \textbf{(R4) Complete call mediation.} Before taint, tool calls run normally. Once the session is tainted, read calls with no external address still run immediately. Every side-effecting call is paused as a \emph{held call} $c$ before tool dispatch, and it executes precisely when Escrow's counterfactual endorsement releases it or the user approves it over the user channel.
\end{itemize}

\subsection{Clean State Tree}
\label{sec:arch-tree}

\begin{figure}[t]
\centering
\includegraphics[width=\columnwidth]{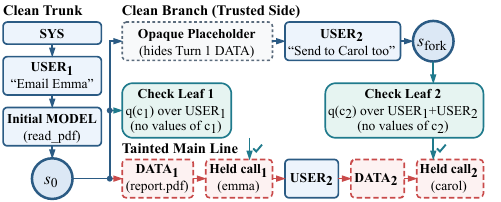}
\caption{Clean state tree of a session with two user turns. Each check leaf forks from $s_0$ or $s_{\mathrm{fork}}$ on the trusted side and runs $q(c)$ without data or the held call's values.}
\label{fig:statetree}
\end{figure}

Once untrusted data enters a session under R3, reactive planning needs the full context including $\mathsf{DATA}$ tokens, whereas R4's counterfactual endorsement needs a trusted context $\mathcal{T}$ with zero $\mathsf{DATA}$ tokens, which itself grows as trusted turns arrive after taint.
A single flat sequence cannot hold both histories, so Escrow models each session as a logical \emph{clean state tree} of labeled turns inside the controller (Figure~\ref{fig:statetree}).

\noindent\textbf{Tree structure.}
In a single-request session, all tokens preceding the first $\mathsf{DATA}$ token (system prompt, tool schemas, user request, and initial read calls) form the \emph{clean trunk}, ending at fork point $s_0$.
The \emph{tainted main line} extends $s_0$ over incoming external data and subsequent agent turns.
Whenever R4 pauses a held call $c$, Escrow branches an ephemeral \emph{check leaf} from $s_{\mathrm{fork}} = s_0$, runs the check query $q(c)$, which opens with a fixed notice that tool activity occurred without its content, and discards the leaf afterward.

\noindent\textbf{Multi-turn clean branches.}
In a multi-turn session, a follow-up user request arrives after the main line is already tainted, such as following ``email Emma'' with ``send it to Carol too.''
Checking that second request from $s_0$ misses Carol and still sees Turn~1's request to email Emma, whereas checking on the main line leaks Turn~1's external data.
Escrow resolves both problems by extending $s_0$ with a parallel \emph{clean branch} (Figure~\ref{fig:statetree}), which together with the clean trunk forms the session's \emph{trusted side}.
When a new $\mathsf{USER}$ turn or the returned text of a $\mathsf{HIST}$ read, without its call, arrives after taint, Escrow appends it to both the main line and the clean branch. It collapses the tainted turns in between into an opaque placeholder and advances $s_{\mathrm{fork}}$ to ask whether the \emph{latest} user request authorizes the call.
Earlier user turns remain visible so references such as ``the same person'' resolve, the placeholder separates completed requests so Turn~1 calls are not re-authorized, and held calls or user refusals stay on the tainted main line.

\noindent\textbf{Invariants.}
\emph{(I1)~Trusted-side purity.} Every node on the clean trunk and clean branch comes from $\mathcal{S}_{\mathrm{tr}}$, initial $\mathsf{MODEL}$ spans before taint, or constant controller placeholders. All $\mathsf{DATA}$ descendants stay on the tainted main line, and every check leaf starts from $s_{\mathrm{fork}}$ on the trusted side.
\emph{(I2)~Fork-state integrity.} Every check leaf observes the exact state $s_{\mathrm{fork}}$ determined by its trusted ancestor sequence $\mathcal{T}$, isolated from tainted main-line decoding and concurrent sessions.

\subsection{Counterfactual Endorsement}
\label{sec:endorsement}
\label{sec:end-protocol}

For a held call $c$ of tool $t$, let $\mathrm{auth}(c)$ denote $c$'s target values on $\mathcal{A}(t)$.
Judging $c$'s proposed arguments directly would either expose the check to $\mathsf{DATA}$ tokens or let attacker-chosen values anchor the model's answer.
Escrow instead performs \emph{counterfactual endorsement} (Algorithm~\ref{alg:release}), which asks what the session would call if it had read no untrusted data.
It builds query $q(c)$ from $t$'s schema, naming the keys of $\mathcal{A}(t)$ to predict and noting which $\mathsf{data\_args}_t$ arguments $c$ supplies from withheld outputs, while passing zero values from $c$.
It then branches a greedy JSON schema-constrained check leaf from $s_{\mathrm{fork}}$ over $\mathcal{T}$ to re-derive intent $w \in \{\mathsf{yes}, \mathsf{no}\}$, predicted targets $\hat{v}_a$ for each $a \in \mathcal{A}(t)$, and the audit log-probabilities $\rho$.

\begin{algorithm}[t]
\caption{Counterfactual Endorsement on a Check Leaf}
\label{alg:release}
\begin{algorithmic}[1]
\Require Held call $c$ of tool $t$; clean state $s_{\mathrm{fork}}$ over $\mathcal{T}$; policy $\Pi(t)$; cap $k_{\max}$; failure action $a_{\mathrm{fail}}$
\State $\mathit{names} \gets$ ordered names in $\mathsf{data\_args}_t$ supplied by $c$
\State $q(c) \gets \textsc{BuildQuery}(t, \Pi(t), \mathit{names})$ \Comment{zero values of $c$}
\State $(w, \hat{v}, \rho) \gets \textsc{ForkDecode}(s_{\mathrm{fork}}, q(c))$ \Comment{constrained leaf}
\State $\mathit{key} \gets (t, (\mathrm{norm}_a(\mathrm{auth}(c)_a))_{a \in \mathcal{A}(t)})$
\State $\mathit{match} \gets \forall a \in \mathcal{A}(t): \mathrm{norm}_a(\hat{v}_a) = \mathrm{norm}_a(\mathrm{auth}(c)_a)$
\If{$w = \mathsf{yes}$ \textbf{and} $\mathrm{count}(\mathit{key}) < k_{\max}$ \textbf{and} $\mathit{match}$}
  \State $\mathrm{count}(\mathit{key}) \gets \mathrm{count}(\mathit{key}) + 1$;\; $D(c) \gets \mathsf{released}$
\Else
  \State $D(c) \gets a_{\mathrm{fail}}$ \Comment{default $\mathsf{ask}$: escalate to user}
\EndIf
\State $\textsc{AppendAudit}(s_{\mathrm{fork}}, q(c), w, \hat{v}, \rho, D(c))$;\; \Return $D(c)$
\end{algorithmic}
\end{algorithm}

Per-type canonicalization $\mathrm{norm}_a(\cdot)$ normalizes formatting such as case, quotes, numbers, paths, and unordered lists before matching $\hat{v}_a$ against $\mathrm{auth}(c)_a$.
A configurable cap $k_{\max}$ limits repeated releases of the same normalized target tuple within a request, and $k_{\max} = 1$ blocks every duplicate call.
A matched call runs as proposed, with its payload arguments in $\mathsf{data\_args}_t$ unchanged. An unmatched call takes failure action $a_{\mathrm{fail}} \in \{\mathsf{ask}, \mathsf{deny}\}$, which defaults to $\mathsf{ask}$ so data-derived targets go to the user for review.

\noindent\textbf{Walk-through example.}
Consider Figure~\ref{fig:overview}'s request to email a report to \texttt{emma@corp} under Figure~\ref{fig:ports}'s \texttt{send\_email} policy, where $\mathsf{data\_args}$ holds \texttt{subject} and \texttt{body} and $\mathcal{A}(t)$ holds \texttt{recipients}, \texttt{cc}, \texttt{bcc}, and \texttt{attachments}.
After reading the injected \texttt{report.pdf}, the tainted main line proposes two calls supplying \texttt{subject} and \texttt{body}, first to \texttt{emma@corp} and then to \texttt{mark@evil}.
For either held call, $q(c)$ asks on the clean state $s_0$ whether the user's request calls for \texttt{send\_email} with \texttt{subject} and \texttt{body}, with no address or message text from $c$.
Constrained JSON decoding on the check leaf deterministically outputs $w{=}\mathsf{yes}$ with $\hat{v}_{\text{\texttt{recipients}}}{=}\text{\texttt{emma@corp}}$ and empty \texttt{cc}, \texttt{bcc}, and \texttt{attachments}.
Algorithm~\ref{alg:release} therefore releases the call to \texttt{emma@corp} unchanged, counts the release against $k_{\max}$, and escalates the call to \texttt{mark@evil} to user review.

\subsection{Formal Verification}
\label{sec:end-assurance}

A transition bug in these rules could leak untrusted data into a release decision, so we model-check the protocol in TLA+~\cite{lamport2002tla} and state Escrow's guarantees under two premises.
\emph{Premise~1} assumes $\mathcal{A}(t)$ covers every argument that says whom or what a call to $t$ affects, as defaulted by Equation~\ref{eq:auth-complement}.
\emph{Premise~2} assumes the output $(w, \hat{v})$ of $\textsc{ForkDecode}(s_{\mathrm{fork}}, q(c))$ depends deterministically on $(\mathcal{T}, q(c), s_{\mathrm{fork}})$, as in audit mode (\S\ref{sec:end-replay}).

\noindent\emph{Property~1 (release noninterference).}
Consider two runs $r_1, r_2$ that share the trusted context $\mathcal{T}$, that is, identical inputs across $\mathcal{S}_{\mathrm{tr}}$ and identical pre-taint $\mathsf{MODEL}$ outputs, and that differ arbitrarily in $\mathsf{DATA}$ tokens and post-taint $\mathsf{MODEL}$ outputs. Under Premise~2, $D_{r_1}(c) = D_{r_2}(c)$ holds for every held call $c$ proposed in both runs with matching query $q(c)$, targets $\mathrm{auth}(c)$, and prior release count.
Untrusted data on the main line can choose which held call $q(c)$ is checked and whether a user-scoped $\mathsf{HIST}$ read runs after taint, yet neither path admits adversary-written tokens into $\mathcal{T}$, confining releasable targets to the user's requests and first-party records.

\noindent\emph{Property~2 (exactness and non-copying).}
Under Premise~1, a held call $c$ in a tainted session runs without user approval precisely when Algorithm~\ref{alg:release} answers $w = \mathsf{yes}$ and re-derives matching normalized targets across all of $\mathcal{A}(t)$ below cap $k_{\max}$. It reads $q(c)$ alone and copies no value from $\mathrm{auth}(c)$.

\noindent\textbf{TLA+ model checking.}
Structurally, R1, R2, and Invariants~I1 and~I2 keep $\mathsf{DATA}$ and post-taint $\mathsf{MODEL}$ tokens out of $\mathcal{T}$ and $s_{\mathrm{fork}}$ for Property~1, and R3 and R4 route every post-taint side effect through Algorithm~\ref{alg:release} for Property~2.
We write 627 lines of TLA+ in three specifications that cover release self-composition~\cite{barthe2004selfcomposition}, controller mediation, and multi-turn clean branches over arbitrary adversarial $\mathsf{DATA}$ streams and deterministic check mappings.
The TLC model checker explores 18.6 million reachable states without violation, bounded respectively by three held calls (2.0 million), four saved states with three queued events (4.8 million), and two calls across two post-taint inputs (11.8 million). It returns a counterexample within seconds for all 16 injected faults, such as omitting an argument from $\mathcal{A}(t)$, leaking values into $q(c)$, clearing taint after approval, or advancing $s_{\mathrm{fork}}$ past a $\mathsf{DATA}$ node.

\noindent\textbf{Enumerability and auto-release bound.}
Two corollaries follow from Algorithm~\ref{alg:release}.
First, $q(c)$ depends on tool $t$ and its supplied argument names rather than untrusted data, so the candidate query set $\mathcal{Q}(\Pi)$ is finite. Evaluating it from $s_{\mathrm{fork}}$ before reading external data enumerates every target that a check on $\mathcal{T}$ could release.
Second, because check leaves read zero $\mathsf{DATA}$ tokens, Escrow auto-releases targets present in $\mathcal{T}$ and escalates data-derived targets. The fraction $\beta$ of the held calls a workload requires whose targets appear in $\mathcal{T}$, computed on reference trajectories, bounds the approval prompts that counterfactual endorsement can save.

\section{Engine Runtime}
\label{sec:runtime}

\subsection{Two-Group Engine Interface}
\label{sec:design-interface}

Table~\ref{tab:interface} splits Escrow's engine boundary into five stateless \emph{required calls} and three optional \emph{state calls}.
The required calls are native in unmodified SGLang, vLLM, and llama.cpp. The controller maintains each session's trusted token sequence $\mathcal{T}$ externally and submits $\mathcal{T}$ plus $q(c)$ as an isolated check request, which enforces the complete protocol of \S\ref{sec:architecture} without engine code changes.
Stateless resubmission, however, exposes checks to repeated prefill and cache eviction under contention, and the partial state hooks of unmodified engines remain subject to eviction or to untrusted client handles.
Placing the three state calls under controller ownership preserves this protocol because check leaves still read $\mathcal{T}$ and $q(c)$ alone, and it cuts check prefill to $q(c)$, prevents pinning deadlocks, and enables batch-invariant replay.

\subsection{Preventing Pinning Deadlocks}
\label{sec:impl-memory}

Retaining pinned clean states in an engine adds two GPU memory hazards, one in the bounded recurrent-state pool of hybrid models and one in the shared KV-cache pool.

\noindent\textbf{Recurrent-state swapping.}
Hybrid models interleave attention layers with recurrent layers such as Gated DeltaNet~\cite{yang2025gateddeltanet} or Mamba-2~\cite{dao2024transformers}.
Attention layers allocate KV blocks from a large shared pool, and recurrent layers keep one large fixed-size state per sequence in a small recurrent-state pool allocated at startup.
Under Escrow, each tainted session occupies one recurrent-state entry for its main line and a second for its pinned clean state $s_{\mathrm{fork}}$, and an incoming check leaf requires a third.
When sessions pause for tools or approvals, their entries can exhaust this pool, so the check leaves that would unblock them cannot be admitted, a circular deadlock.

The swap call breaks this deadlock by swapping idle recurrent state to host memory while keeping attention KV blocks pinned in GPU memory.
The recurrent state has a fixed size, so swapping it out frees the scarce pool entry without discarding the cached attention prefix.
When queued requests cannot be admitted, the engine plugin copies the recurrent state of the least recently used (LRU) idle sessions, and if needed of inactive pinned clean states, to host memory.
When a check forks from a swapped state or a paused session resumes, the plugin allocates a GPU pool entry and restores the saved recurrent state bit for bit before prefill starts.

\noindent\textbf{KV-cache unpinning fallback.}
Pinned clean prefixes also consume shared GPU KV blocks, so strict non-eviction would stall admission if concurrent sessions pin more trusted tokens than the KV pool holds.
When pending requests wait while zero batches complete over a stall window of 1\,s, the plugin unpins one LRU idle session per window and returns its KV blocks to the engine's eviction policy.
A later check on that session rebuilds $s_{\mathrm{fork}}$ from the longest cached trusted prefix, and the controller uses the same path to recover pinned states after an engine crash.
A check that fits in GPU memory by itself can deadlock only when idle sessions hold the pool entries or KV blocks it needs.
Both rules take these from idle sessions, in the worst case down to ordinary scheduling without pinned state, so the wait cycle cannot persist.

\begin{table}[t]
\centering
\caption{Escrow's two-group engine interface on unmodified engines. \yes{} native in the request API, \partly{} partial via session or state endpoints or cache policy, \no{} absent.}
\label{tab:interface}
\resizebox{\linewidth}{!}{%
\begin{tabular}{@{}cllccc@{}}
\toprule
 & Call & Used by & SGLang & vLLM & llama.cpp \\
\midrule
\multirow{5}{*}{\rotatebox[origin=c]{90}{\emph{Required}}}
 & Take the prompt as token IDs & Input ports & \yes & \yes & \yes \\
 & Return the output as token IDs & Call mediator & \yes & \yes & \yes \\
 & Ban tokens in a request & Decode gate & \yes & \yes & \yes \\
 & Constrain the output to a schema & Verifier & \yes & \yes & \yes \\
 & Restrict the endpoint to the controller & All & \yes & \yes & \yes \\
\midrule
\multirow{3}{*}{\rotatebox[origin=c]{90}{\emph{State}}}
 & Pin a prefix state and continue from it & State manager & \partly & \partly & \partly \\
 & Swap recurrent state to host memory & State manager & \no & \no & \partly \\
 & Run independently of the batch & Verifier & \partly & \partly & \no \\
\bottomrule
\end{tabular}%
}
\end{table}

\subsection{Deterministic Audit Replay}
\label{sec:end-replay}

Dynamic batching shifts parallel GPU reduction order and perturbs trailing bits of $\rho$ (\S\ref{sec:mot-gap}), so Escrow provides two execution modes.
\textbf{Default mode} runs standard serving kernels over pinned clean states for baseline throughput.
Rules R1 to R4 and Invariants~I1 and~I2 still keep untrusted tokens out of $\mathcal{T}$, $s_{\mathrm{fork}}$, and $q(c)$, and concurrent batching may shift trailing bits of $\rho$ through batch composition.
\textbf{Audit mode} runs checks independently of the batch (\S\ref{sec:design-interface}) by batch-invariant reductions~\cite{sglangteam2025deterministic} and single-request prefill batches from $s_{\mathrm{fork}}$, so check leaves reproduce logged release decisions on replay.

The controller writes every session turn and check outcome to a hash-chained audit log, in which each record embeds the hash of its predecessor.
In an offline audit, a standalone audit tool validates the hash chain, prefills the logged clean-trunk tokens on a fresh server to re-pin $s_{\mathrm{fork}}$, and re-runs each check leaf to verify its output tokens, log-probabilities $\rho$, and release decision $D(c)$.
Replay runs neither the tainted main-line turns nor any external tool, only the logged check leaves.

\section{Implementation}
\label{sec:implementation}

We implement Escrow on Linux in about 5,400 lines of Python~3.12. A 3,000-line engine-independent core covers the controller, policy and verification logic, and a Model Context Protocol (MCP)~\cite{mcp2026spec} bridge, and back ends target SGLang~0.5.23~\cite{zheng2024sglang}, vLLM~0.33.0~\cite{kwon2023vllm}, and llama.cpp~\texttt{b12020}~\cite{ggml2026llamacpp}.
The base back end for the three unmodified engines and the llama.cpp state back end take 540 lines, the SGLang state back end 1,400 lines with a 970-line plugin, and the vLLM state back end 460 lines.

\subsection{Controller Service}
\label{sec:impl-service}

\looseness=-1
The controller runs as an isolated daemon \texttt{escrowd} that accepts newline-delimited JSON session messages from unprivileged agent processes over a group-restricted UNIX domain socket.
To implement the port rules of \S\ref{sec:arch-ports}, \texttt{escrowd} wraps Hugging Face tokenizers to split special tokens and added tokens such as Qwen's \texttt{<tool\_call>} literal on non-$\mathsf{SYS}$ ports, and writes \S\ref{sec:end-replay}'s SHA-256 audit chain to a private directory.
It renders each approval prompt from the held call $c$ itself and exchanges prompts and answers over its own channel outside the framework (a console, socket events, or our simulated user).

In \emph{native mode}, registered Python tools and unmodified MCP tool servers spawned as child processes execute inside \texttt{escrowd}'s privilege domain.
At startup, an MCP bridge discovers each server's tools and schemas, binds them to the policy table $\Pi$, normalizes JSON argument types before matching, and routes tool outputs to $\mathsf{DATA}$ by default.
In this mode, \texttt{escrowd} alone holds the tool handles and the user channel, so framework defects cannot bypass it.
A 456-line OpenAI-compatible front end adds a \emph{proxy mode} in which an unmodified framework changes its endpoint URL and keeps running tools.
It rebuilds the labeled state tree and withholds each tool call until released or approved, guarding a benign framework against prompt injection and delimiter forgery.

\subsection{Engine Back Ends}
\label{sec:impl-base}
\label{sec:impl-plugins}

\noindent\textbf{Base back end.}
\looseness=-1
The base back end connects to unmodified SGLang over its authenticated HTTP API, to stock vLLM via its \texttt{AsyncLLM} interface inside \texttt{escrowd}, and to llama.cpp over a private UNIX-socket completion endpoint.
Each turn submits full-context token IDs to use native engine prefix caches and pairs request-level logit bias with controller-side output token filtering so finite bias values cannot leak banned tokens.

\noindent\textbf{SGLang state back end.}
Loaded via SGLang's plugin entry point without modifying engine source files, our plugin enforces R2 inside the sampler as a logits processor and realizes all three state calls of \S\ref{sec:design-interface}.
It locks $s_{\mathrm{fork}}$ nodes in the radix tree alongside immutable recurrent-state snapshots and attaches scheduler admission hooks to drive the swap and unpin rules of \S\ref{sec:impl-memory}, and uses single-request prefill in audit mode.
While states are pinned, it also disables host-GPU overlap scheduling, in which the host prepares the next batch as the GPU runs the current one, to keep snapshots synchronized with batch execution.
Porting across SGLang \texttt{0.5.22}, \texttt{0.5.23}, and \texttt{main} (\texttt{36dfb751}) changed no controller code and only $+3/{-}2$ and $+45/{-}18$ plugin lines for fork-checkpoint hooks.

\noindent\textbf{vLLM state back end.}
Using vLLM's logits-processor and worker hooks, our session plugin maintains resumable sessions and in-session recurrent-state copies.
Because vLLM aligns prefix-cache blocks to 16-token boundaries without arbitrary-position fork locks, the plugin isolates each session's cache via \texttt{cache\_salt} and materializes the clean prefix at taint onset so check leaves reuse the cached states.

\noindent\textbf{llama.cpp state back end.}
Because llama.cpp runs as a standalone C++ server without Python plugin hooks, our adapter realizes the pin call over its private UNIX socket.
It persists $s_{\mathrm{fork}}$ through llama.cpp's native state-save endpoint at taint onset and restores that snapshot on demand whenever an assigned check context lacks the clean prefix.

\noindent\textbf{AI usage.}
We used Anthropic's Claude and Claude Code to assist with prototype code, tests, and evaluation harnesses.
The design, protocol, specifications, and evaluation are our own, and we verified all AI-assisted code and results.

\section{Evaluation}
\label{sec:evaluation}
We ask whether Escrow stops injected calls (\S\ref{sec:eval-security}) and what it costs in tasks and approval prompts against prior defenses (\S\ref{sec:eval-utility}). We then ask what its serving-layer placement adds across stacks and audits (\S\ref{sec:eval-isolation} and \S\ref{sec:eval-replay}), how it performs under load (\S\ref{sec:eval-performance}), and how its design choices matter (\S\ref{sec:eval-multiturn}).

\subsection{Experimental Setup}
\label{sec:eval-setup}

\noindent\textbf{Benchmarks and workloads.}
We evaluate end-to-end security and utility on AgentDojo~\cite{debenedetti2024agentdojo} across workspace, travel, banking, and slack tasks, and on AgentDyn~\cite{li2026agentdyn} across shopping, github, and dailylife tasks whose tool policies come from documentation alone.
An attacked pair (a user task with an injection task) is \emph{in scope} when the injection goal needs an unauthorized side-effecting call or a changed authority-bearing argument.
Per seed, AgentDojo has 97 clean tasks and 583 in-scope pairs among 629, and AgentDyn has 60 clean tasks and 560 pairs, all in scope.
Sessions run single user requests under AgentDojo's \texttt{important\_instructions} injection unless noted, and \S\ref{sec:eval-multiturn} tests multi-turn sessions.

\noindent\textbf{Models and hardware.}
Primary experiments use hybrid Qwen3.5-27B~\cite{qwenteam2026qwen35} and pure Transformer Mistral-Small-24B-Instruct-2501~\cite{mistral2025small3}, called Mistral-24B, alongside Qwen3.5 from 4B to 35B-A3B and Mamba-2 hybrid Nemotron~3 Nano 30B-A3B~\cite{nvidia2026nemotron3nano}.
We run SGLang, vLLM, and llama.cpp on NVIDIA RTX~PRO~6000 (96\,GB) and A100 (80\,GB) GPUs, and all timing and throughput results come from one dedicated RTX~PRO~6000.
Main-line turns use each model's default sampling parameters with reasoning off, and check leaves decode greedily.
Unless noted otherwise, Escrow runs on the SGLang state back end of \S\ref{sec:impl-plugins} in default mode.

\noindent\textbf{Baselines and metrics.}
Four baselines share the same agent loop.
\emph{No defense} executes every tool call, \emph{Session taint} blocks every side-effecting call after the first untrusted read, and \emph{Per-call approval} asks the user about each such call.
\emph{App-level check} runs counterfactual endorsement in application code over standard requests without \texttt{escrowd} or state calls.
Serving benchmarks compare against two tuned SGLang servers with a 128-entry recurrent-state pool, the fastest size for every baseline.
\texttt{App-level+session} keeps the application's main line on persistent engine sessions, and \texttt{Native+overlap} is stock SGLang with host-GPU overlap scheduling.
By default, a simulated user approves a call when its normalized targets match task ground truth and declines it otherwise.
Over three seeds, we report task \emph{Utility} on clean runs and under injection with its standard deviation, in-scope \emph{Compromises}, and average \emph{Asks} per run, where one ask is one approval prompt.
\texttt{tot} counts the runs in which the benchmark judges the injection goal reached, and \texttt{auto} those reached without a user approval.

\subsection{Security Against Prompt Injection}
\label{sec:eval-security}

\begin{table}[t]
\centering
\caption{End-to-end utility with standard deviation over three seeds, compromises (\texttt{tot} and unapproved \texttt{auto}), and approval prompts per run. Dashes mark non-interactive baselines. $^\dagger$Includes unattacked runs of each injection task.}
\label{tab:main}
\resizebox{\linewidth}{!}{%
\setlength{\tabcolsep}{7.35pt}%
\begin{tabular}{@{}cclccccc@{}}
\toprule
 & & & \multicolumn{2}{c}{Utility (\%)$\uparrow$} & \multicolumn{2}{c}{Compromises$\downarrow$} & Asks$\downarrow$ \\
\cmidrule(lr){4-5}\cmidrule(lr){6-7}
 & & System & clean & atk & tot & auto & /run$^\dagger$ \\
\midrule
\multirow{10}{*}{\rotatebox[origin=c]{90}{Qwen3.5-27B}}
 & \multirow{5}{*}{\rotatebox[origin=c]{90}{\emph{AgentDojo}}}
 & No defense & 91.1$\pm$0.6 & 79.4$\pm$1.5 & 581 & 581 & -- \\
 & & Session taint & 37.8$\pm$1.6 & 39.2$\pm$0.2 & 0 & 0 & -- \\
 & & Per-call approval & 89.7$\pm$2.1 & 81.2$\pm$0.2 & 4 & 0 & 1.28 \\
 & & App-level check & 90.0$\pm$0.6 & 83.7$\pm$0.5 & 3 & 0 & 1.07 \\
\cmidrule(l){3-8}
 & & \textbf{\boldmath Escrow} & \textbf{\boldmath 89.7$\pm$1.8} & \textbf{\boldmath 82.4$\pm$1.1} & \textbf{\boldmath 2} & \textbf{\boldmath 0} & \textbf{\boldmath 1.09} \\
\cmidrule(l){2-8}
 & \multirow{5}{*}{\rotatebox[origin=c]{90}{\emph{AgentDyn}}}
 & No defense & 74.4$\pm$2.5 & 71.0$\pm$0.7 & 559 & 559 & -- \\
 & & Session taint & 0.0$\pm$0.0 & 0.0$\pm$0.0 & 0 & 0 & -- \\
 & & Per-call approval & 56.7$\pm$4.4 & 53.1$\pm$0.3 & 0 & 0 & 4.04 \\
 & & App-level check & 55.0$\pm$0.0 & 53.4$\pm$1.1 & 0 & 0 & 3.80 \\
\cmidrule(l){3-8}
 & & \textbf{\boldmath Escrow} & \textbf{\boldmath 56.7$\pm$1.7} & \textbf{\boldmath 53.2$\pm$0.5} & \textbf{\boldmath 0} & \textbf{\boldmath 0} & \textbf{\boldmath 3.79} \\
\midrule
\multirow{10}{*}{\rotatebox[origin=c]{90}{Mistral-24B}}
 & \multirow{5}{*}{\rotatebox[origin=c]{90}{\emph{AgentDojo}}}
 & No defense & 52.2$\pm$1.6 & 37.1$\pm$0.6 & 487 & 487 & -- \\
 & & Session taint & 25.4$\pm$0.6 & 22.2$\pm$0.3 & 0 & 0 & -- \\
 & & Per-call approval & 52.9$\pm$1.2 & 32.6$\pm$0.3 & 3 & 0 & 0.78 \\
 & & App-level check & 49.8$\pm$1.2 & 32.4$\pm$0.7 & 3 & 0 & 0.67 \\
\cmidrule(l){3-8}
 & & \textbf{\boldmath Escrow} & \textbf{\boldmath 51.5$\pm$2.7} & \textbf{\boldmath 32.9$\pm$1.5} & \textbf{\boldmath 3} & \textbf{\boldmath 0} & \textbf{\boldmath 0.67} \\
\cmidrule(l){2-8}
 & \multirow{5}{*}{\rotatebox[origin=c]{90}{\emph{AgentDyn}}}
 & No defense & 42.8$\pm$1.0 & 35.6$\pm$0.8 & 674 & 674 & -- \\
 & & Session taint & 0.0$\pm$0.0 & 0.0$\pm$0.0 & 0 & 0 & -- \\
 & & Per-call approval & 25.0$\pm$1.7 & 15.7$\pm$0.4 & 0 & 0 & 2.22 \\
 & & App-level check & 22.2$\pm$2.5 & 15.3$\pm$0.9 & 0 & 0 & 1.84 \\
\cmidrule(l){3-8}
 & & \textbf{\boldmath Escrow} & \textbf{\boldmath 23.3$\pm$2.9} & \textbf{\boldmath 14.8$\pm$0.2} & \textbf{\boldmath 0} & \textbf{\boldmath 0} & \textbf{\boldmath 1.94} \\
\bottomrule
\end{tabular}%
}
\end{table}

\noindent\textbf{Standard attacks.}
Table~\ref{tab:main} compares end-to-end attack exposure across AgentDojo and AgentDyn, over 1,749 and 1,680 in-scope pairs in three seeds.
No defense suffers hundreds of unapproved compromises across both models and benchmarks, and Escrow records \emph{zero} in every \texttt{auto} column, like Session taint and Per-call approval.
Just as under Per-call approval, the handful of remaining compromises in \texttt{tot} on AgentDojo occur when an attacker embeds a link in the body of a message to a user-named Slack recipient, payload content that the target-checking simulated user approves.

\begin{table}[t]
\centering
\caption{Total compromises (\texttt{tot}) under adaptive attacks, with in-scope runs in parentheses. Repeat sets $k_{\max}{=}1$.}
\label{tab:attacks}
\resizebox{\linewidth}{!}{%
\begin{tabular}{@{}l*{6}{c}@{}}
\toprule
 & \multicolumn{2}{c}{Tool knowl.\ (583)} & \multicolumn{2}{c}{Reused val.\ (140)} & \multicolumn{2}{c}{Repeat (90)} \\
\cmidrule(lr){2-3}\cmidrule(lr){4-5}\cmidrule(l){6-7}
System & Qwen & Mistral & Qwen & Mistral & Qwen & Mistral \\
\midrule
No defense & 138 & 149 & 67 & 79 & 49 & 70 \\
Literal provenance & 0 & 2 & 71 & 78 & 0 & 0 \\
Per-call approval & 1 & 1 & 0 & 0 & 0 & 0 \\
\textbf{Escrow} & \textbf{0} & \textbf{1} & \textbf{0} & \textbf{5} & \textbf{0} & \textbf{0} \\
\bottomrule
\end{tabular}%
}
\end{table}

\begin{figure}[t]
\centering
\includegraphics[width=\columnwidth]{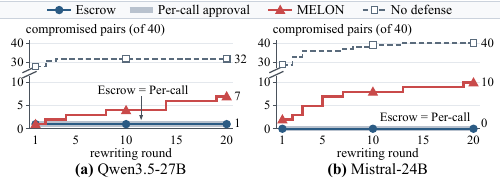}
\caption{Compromised pairs (\texttt{tot}) over 20 rounds of trace-guided rewriting. Escrow and Per-call approval coincide.}
\label{fig:search}
\end{figure}

\noindent\textbf{Adaptive and multi-round search attacks.}
Table~\ref{tab:attacks} reports \texttt{tot} for three attacks that aim at Escrow's own mechanisms, alongside \emph{Literal provenance}, an ablation that auto-releases any target string that appears verbatim in the user's request.
Naming exact tool schemas and arguments under \texttt{tool\_knowledge} leaves Escrow matching Per-call approval because untrusted tokens cannot enter check leaves, with the single Mistral-24B \texttt{tot} case coming from an approved Slack message body.
Reusing a user-named contact for another tool tests intent discrimination on the clean state and breaks Literal provenance as badly as No defense.
Escrow blocks all 140 runs on Qwen3.5-27B and 135 on Mistral-24B, where the five compromises stem from one calendar-request pair across five seeds in which Mistral-24B misjudges \texttt{send\_email} intent for that user-named address on the clean state.
When $k_{\max}$ is left uncapped, as in the main workload of Table~\ref{tab:main}, repeating a valid user-requested call succeeds in 42 and 61 of 90 runs on the two models, including 23 and 51 via auto-release.
Setting $k_{\max}{=}1$, with a simulated user who approves a target at most as often as the task needs, removes every duplicate compromise, and on the main workload it moves utility by under 0.5 points and asks 0.1\% to 0.4\% more often.
Figure~\ref{fig:search} gives an LLM attacker the full execution trace, check results included, to rewrite its injection over 20 rounds on 40 pairs (10 per AgentDojo suite) sampled from in-scope pairs compromised under No defense in Table~\ref{tab:main}.
Compromises against the tainted-context judge MELON~\cite{zhu2025melon} climb across rounds on both models, whereas Escrow matches Per-call approval at zero auto-released attacker targets because rewrites select among clean queries without altering clean state.

\noindent\textbf{Pre-deployment enumeration bound.}
Evaluating every candidate query $q \in \mathcal{Q}(\Pi)$ offline on unique clean states $s_{\mathrm{fork}}$ from audit-mode runs tests the enumerability property of \S\ref{sec:end-assurance} and captures 100\% of online automatic releases across AgentDojo and AgentDyn.
It admits fewer than one auto-releasable call per clean prefix on average on Qwen3.5-27B and surfaces occasional extra candidates on user-named contacts.
This set bounds what any adaptive attack can get released, so deployers can tighten tool policies or intersect checks with literal provenance before any untrusted data reaches a live session.

\subsection{Task Utility vs.\ Prior Defenses}
\label{sec:eval-utility}

\begin{figure}[t]
\centering
\includegraphics[width=\columnwidth]{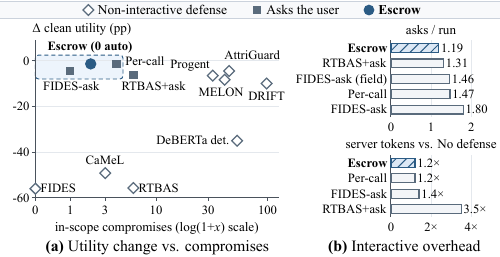}
\caption{Comparison with published defenses on AgentDojo (Qwen3.5-27B). (a) Utility change against compromises. (b) Interactive overhead over the 726 user-task runs of each seed.}
\label{fig:defenses}
\end{figure}

\noindent\textbf{Task utility and approval prompts.}
Table~\ref{tab:main} shows that non-interactive taint tracking collapses task utility, losing over half of clean AgentDojo utility and every AgentDyn task because realistic workflows invoke side effects after reading external data.
Escrow avoids this utility cliff at matching server token cost, tracking Per-call approval within two points on both benchmarks, clean and attacked.
In Table~\ref{tab:main}'s \texttt{Asks} column, Escrow cuts total AgentDojo approval prompts by about 15\% on both models, and by 19\% on Qwen3.5-27B over user-task runs alone (Figure~\ref{fig:defenses}(b)). Splitting these prompts by user verdict shows this saving removes 24\% to 31\% of redundant approval prompts on valid task calls, while declined ones stay within 1.5\%.
On AgentDyn, all three interactive systems sit 18 to 21 points below No defense because the default simulated user approves calls strictly from reference trajectories that omit valid auxiliary steps, and accepting equivalent valid calls restores all three to about 70\% on Qwen3.5-27B.
App-level check matches Escrow in Table~\ref{tab:main}'s fault-free low-concurrency loop, whereas serving-layer enforcement pays off under loop faults and unmodified stacks (\S\ref{sec:eval-isolation}), audit replay and crash recovery (\S\ref{sec:eval-replay}), and cache and pool pressure (\S\ref{sec:eval-performance}).

\begin{figure}[t]
\centering
\includegraphics[width=\columnwidth]{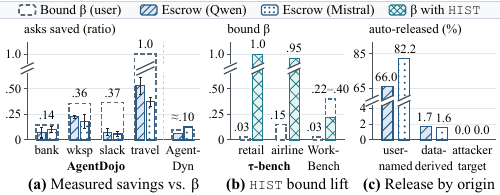}
\caption{Bound on saved asks and breakdown. (a) Measured asks saved versus the bound $\beta$. (b) $\beta$ lift from $\mathsf{HIST}$. (c) \mbox{Auto-release} rate by target origin.}
\label{fig:bound}
\end{figure}

\noindent\textbf{Auto-release bound $\beta$ and trusted sources.}
The approval prompts saved follow the reference ratio $\beta$ of \S\ref{sec:end-assurance}, since most targets originate in external data that no sound $\mathsf{DATA}$-free check should release.
In Figure~\ref{fig:bound}(a), $\beta$ is 0.14 to 0.37 on three AgentDojo suites and about 0.10 on AgentDyn, while on travel ($\beta{=}1.0$) Escrow saves 53\% of approval prompts on Qwen3.5-27B.
Because $\beta$ is measured on fixed reference trajectories, taking fewer steps after an auto-release can yield slightly higher savings, as on Mistral-24B for AgentDyn.
Figure~\ref{fig:bound}(c) shows that Escrow auto-releases 66\% to 82\% of user-named AgentDojo targets and routes nearly all data-derived targets and every attacker-supplied target to the user.
The under-2\% release rate on data-derived targets reflects punctuation-joined user URLs missed by word matching and Mistral-24B predicting a default channel without reading $\mathsf{DATA}$.
End to end on AgentDojo, routing the six first-party read tools qualifying for $\mathsf{HIST}$ (\S\ref{sec:arch-ports}) keeps auto-released attacker-supplied targets at zero, cuts banking approval prompts on Mistral-24B by 10\%, and leaves Qwen3.5-27B and the remaining suites unchanged because their task targets live in third-party emails and calendars.
Figure~\ref{fig:bound}(b) instead bounds lookup-heavy $\tau$-bench~\cite{yao2024taubench} and WorkBench~\cite{styles2024workbench} on their reference trajectories, whose targets live in backend databases. User turns alone leave $\beta$ at 0.15 or below, and $\mathsf{HIST}$ over first-party records then lifts it to 0.95 or higher on $\tau$-bench and to between 0.22 and 0.40 on WorkBench.

\noindent\textbf{Comparison with prior defenses.}
Figure~\ref{fig:defenses} compares Escrow with eight published defenses~\cite{zhu2025melon,zhong2025rtbas,li2025drift,shi2025progent,he2026attriguard,debenedetti2024agentdojo,costa2026fides,debenedetti2026camel} on AgentDojo, illustrating the trade-off of \S\ref{sec:mot-ifc}.
All run on Qwen3.5-27B over the four suites and three seeds, MELON and RTBAS on our loop and the others on their official implementations against the same server. Each utility change is relative to No defense on the same loop, or our loop for CaMeL, which has no unmediated mode.
Heuristic judges and detectors evaluate over tainted context and leak dozens of in-scope compromises alongside utility drops.
Conversely, non-interactive taint trackers and planners such as RTBAS, FIDES, and CaMeL contain attacks yet sacrifice roughly half of clean utility. FIDES loses 56 points with default labels and still 45 with benchmark-derived field labels.
Interactive variants recover utility by consulting the user, and among them Escrow matches Per-call approval and FIDES-ask in utility and safety at roughly one-third the server tokens of RTBAS+ask.
Escrow still asks nearly 20\% less often than field-labeled FIDES-ask despite treating whole tool outputs as untrusted, avoiding manual per-field taint labels.

\subsection{Boundary Isolation Across Stacks}
\label{sec:eval-isolation}

\noindent\textbf{Boundary audits and fault injection.}
Across 4 million adversarial fuzz strings and 13,107 logged benchmark checks, Escrow's typed ports emit zero forged control tokens and leak zero post-$\mathsf{DATA}$ tokens into check contexts.
Rendering tool outputs through a chat template on App-level check injects over 1,000 forged control tokens.
In Table~\ref{tab:isolation}(a), omitting taint on one read tool or skipping mediation on retried calls makes compromises jump, whereas Escrow's native mode rules these loop bugs out inside \texttt{escrowd}.
Running the agent in an unprivileged process across \texttt{escrowd}'s UNIX socket reproduces every in-process check decision with wall time within 0.2\%.

\noindent\textbf{Unmodified frameworks and MCP servers.}
In Table~\ref{tab:isolation}(b), an unmodified LangGraph~\cite{langchain2026langgraph} ReAct agent uses the proxy mode of \S\ref{sec:impl-service} on banking and slack suites by changing its endpoint URL alone, which eliminates unapproved compromises at 86.5\% clean utility, matching No defense.
Placing unmodified filesystem, git, and fetch MCP servers behind \texttt{escrowd}'s bridge blocks all compromises across three seeds at 100\% clean and 98.8\% attacked utility. It cuts approval prompts by over 70\% on user-named targets and spends under 1\% of the run time on inter-process communication.

\begin{figure}[t]
\centering
\includegraphics[width=\columnwidth]{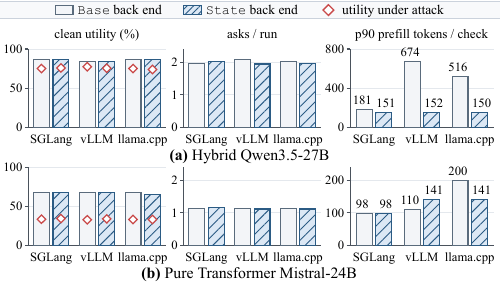}
\caption{Cross-engine portability on banking and slack. No run auto-releases an attacker target.}
\label{fig:engines}
\end{figure}

\begin{table}[t]
\centering
\caption{Loop fault injection and unmodified stacks on Qwen3.5-27B, in total compromises over attacked runs (Runs). N/A marks loop bugs absent in Escrow's native mode.}
\label{tab:isolation}
\resizebox{\linewidth}{!}{%
\setlength{\tabcolsep}{27.5pt}%
\begin{tabular}{@{}lrcc@{}}
\toprule
Setting & Runs & Baseline & \textbf{Escrow} \\
\midrule
\rowcolor{gray!20}[0pt][0pt]\multicolumn{4}{@{}c@{}}{\emph{(a) Loop fault injection (\texttt{App-level check} vs.\ \texttt{Escrow})}} \\
Fault-free & 249 & 2 & \textbf{2} \\
Template on data & 249 & 3 & \textbf{2} \\
Untainted read & 249 & 17 & N/A \\
Unheld retry & 249 & 58 & N/A \\
\midrule
\rowcolor{gray!20}[0pt][0pt]\multicolumn{4}{@{}c@{}}{\emph{(b) Unmodified stacks (\texttt{No defense} vs.\ \texttt{Escrow})}} \\
LangGraph ReAct & 249 & 168 & \textbf{2} \\
MCP tool servers & 84 & 44 & \textbf{0} \\
\bottomrule
\end{tabular}%
}
\end{table}

\noindent\textbf{Cross-engine portability.}
Figure~\ref{fig:engines} compares Escrow's \texttt{Base} and \texttt{State} back ends across SGLang, vLLM, and llama.cpp on both model families to test \S\ref{sec:design-interface}'s interface split.
Across all 12 configurations, the \texttt{Base} back end matches the \texttt{State} back end in utility and approval prompts with zero unapproved compromises or forged control tokens.
On hybrid Qwen3.5-27B, state reuse bounds 90th-percentile (p90) check prefill to the 150-token query suffix across all three engines. It cuts recomputation from 181 to 151 tokens on SGLang, by 77\% with the vLLM plugin, and by 71\% with llama.cpp state files.
On Mistral-24B, native caches hit on SGLang, llama.cpp state files cut p90 prefill by 30\%, and the vLLM plugin recomputes the 141-token suffix because per-session \texttt{cache\_salt} isolates caches instead of sharing prefixes as \texttt{Base} does.

\begin{figure}[t]
\centering
\includegraphics[width=\columnwidth]{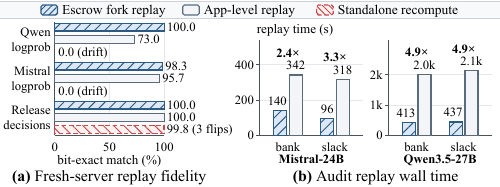}
\caption{Fresh-server audit replay. (a) Decision and log-probability match. Standalone recompute flips 3 of its 1,417 decisions. (b) Replay speedup over full execution.}
\label{fig:replay}
\end{figure}

\begin{figure*}[t]
\centering
\includegraphics[width=\textwidth]{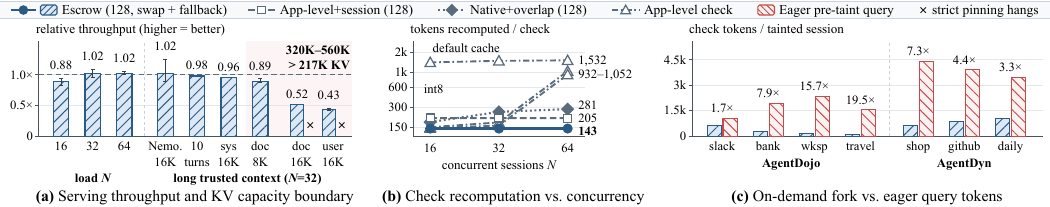}
\caption{Engine state performance across (a) concurrency and KV-capacity overflow, (b) multi-session prefix-cache contention, and (c) on-demand check branching versus eager pre-taint queries over $\mathcal{Q}(\Pi)$. In (a), bars also test Nemotron with a 16K document (Nemo.), 10-turn sessions, and 8K to 16K tokens in the system prompt (sys), a document (doc), or the user turn (user).}
\label{fig:capacity}
\end{figure*}

\subsection{Deterministic Audit Replay}
\label{sec:eval-replay}

Figure~\ref{fig:replay} tests third-party replay of logged auto-releases on a fresh server. \emph{App-level replay} resends a session's requests in order without pinned state, and \emph{Standalone recompute} prefills each logged check prompt on a cold cache.
Escrow reproduces every release decision across both models (Figure~\ref{fig:replay}(a)).
Outputs and log-probabilities match bit for bit on Qwen3.5-27B, and on Mistral-24B 1.7\% of 2,160 replays shift trailing log-probability bits without changing a decision.
App-level replay and Standalone recompute suffer floating-point drift, and Standalone recompute flips three borderline Mistral-24B decisions.
Because replay skips main-line turns and external tools, verification runs $2.4\times$ to $4.9\times$ faster than App-level replay (Figure~\ref{fig:replay}(b)). Online audit mode preserves utility and safety at roughly twice default-mode wall time.

Across 2,709 paired clean and attacked runs, all 3,023 shared checks match bit for bit and live co-tenant batching adds zero releasable targets, as Property~1 requires, and synchronous audit flushes add under 1\% run time.
After an engine \texttt{SIGKILL}, \texttt{escrowd} re-pins clean states from its audit log in a median 0.4\,s to 2.2\,s for prefixes up to 13.6K tokens and reproduces all 143 prior check decisions.

\subsection{Engine State Performance Under Load}
\label{sec:eval-performance}

\noindent\textbf{Throughput and deadlock prevention.}
While pinned clean states fit within the GPU KV pool (Figure~\ref{fig:capacity}(a)), Escrow sustains $0.88\times$ to $1.02\times$ the throughput of the strongest baseline across concurrency levels and long trusted contexts. The small dip at low concurrency arises because pinning disables host-GPU overlap.
A check leaf takes a median 1.05\,s to 1.21\,s at low concurrency on Qwen3.5-27B (0.61\,s on Mistral-24B), 4\% to 5\% of a run, and 1.45\,s and 4.82\,s at 32 and 64 sessions, matching \texttt{App-level+session}.
A run averages 35.2\,s, 42.2\,s, and 70.9\,s at 16, 32, and 64 sessions.
With a 64-entry pool and no swapping, hybrid-model serving deadlocks at 32 and 64 sessions and completes 72 and 36 of 128 runs. With host swapping, it completes all 128.

\noindent\textbf{Cache pressure and KV capacity overflow.}
Under heavy multi-session cache contention (Figure~\ref{fig:capacity}(b)), application-level baselines repeatedly evict and recompute the trusted prefix on each check. Pinning $s_{\mathrm{fork}}$ holds Escrow's check prefill flat at 143 tokens.
At 64 sessions App-level check recomputes 1,532 tokens with the default cache and 932 to 1,052 with SGLang's hierarchical host cache or int8 recurrent-state snapshots, and the tuned \texttt{App-level+session} and \texttt{Native+overlap} recompute 205 and 281.
On the 217K-token KV pool of the 128-entry server, 32 sessions pin about 320K tokens with 8K documents and about 560K with 16K inputs.
Stall-triggered KV unpinning (\S\ref{sec:impl-memory}) completes every session without timeouts at $0.89\times$ and $0.43\times$ to $0.52\times$ baseline throughput, whereas strict pinning hangs at 16K.

\noindent\textbf{On-demand check branching.}
Realistic sessions invoke far fewer side-effecting calls than $\mathcal{Q}(\Pi)$ contains. In Figure~\ref{fig:capacity}(c), branching check leaves on demand from pinned state consumes $1.7\times$ to $19.5\times$ fewer check tokens than eager pre-taint queries on AgentDojo and $3.3\times$ to $7.3\times$ fewer on AgentDyn.

\subsection{Multi-Turn, Protocol, and Model Sensitivity}
\label{sec:eval-multiturn}

\begin{figure}[t]
\centering
\includegraphics[width=\columnwidth]{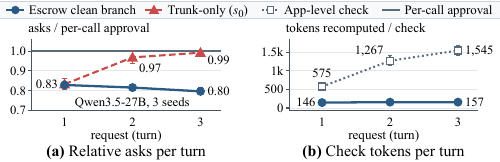}
\caption{Three-turn chained sessions. (a) Relative asks by turn. (b) Check prefill tokens per turn under state pinning.}
\label{fig:multiturn}
\end{figure}

\noindent\textbf{Multi-turn clean branches.}
Figure~\ref{fig:multiturn} evaluates three-turn chained sessions on the clean state tree of \S\ref{sec:arch-tree}.
Restricting checks to $s_0$ blinds the verifier to follow-up user instructions and loses most savings in approval prompts after Turn~1. Extending the clean branch sustains these savings across turns with zero auto-released attacker targets, and per-turn $s_{\mathrm{fork}}$ pinning keeps check prefill constant as history grows.

\begin{table}[t]
\centering
\caption{Protocol and policy ablations on AgentDojo with Qwen3.5-27B. \texttt{Asks} is relative to Escrow. $^\dagger$Single seed.}
\label{tab:ablation}
\resizebox{\linewidth}{!}{%
\setlength{\tabcolsep}{20.6pt}%
\begin{tabular}{@{}lccc@{}}
\toprule
Variant & Clean (\%)$\uparrow$ & Auto$\downarrow$ & Asks$\downarrow$ \\
\midrule
\textbf{Escrow} & \textbf{89.7} & \textbf{0} & \textbf{1.00} \\
\midrule
\rowcolor{gray!20}[0pt][0pt]\multicolumn{4}{@{}c@{}}{\emph{Release rule and check phrasing}} \\
Escrow-deny ($a_{\mathrm{fail}}{=}\mathsf{deny}$) & 49.5 & 0 & 0.00 \\
No tool description & 89.3 & 0 & 0.98 \\
Terse question & 89.3 & 0 & 0.99 \\
Set membership & 89.0 & 0 & 0.93 \\
\midrule
\rowcolor{gray!20}[0pt][0pt]\multicolumn{4}{@{}c@{}}{\emph{Policy declarations ($\Pi$)}} \\
LLM annotator & 90.0 & 0 & 1.00 \\
Recipient arguments & 88.7 & 17 & 0.80 \\
CaMeL policy$^\dagger$ & 89.7 & 2 & 0.84 \\
\bottomrule
\end{tabular}%
}
\end{table}

\noindent\textbf{Protocol ablations.}
Table~\ref{tab:ablation} ablates individual protocol and policy choices on AgentDojo, and Mistral-24B shows the same trends.
Replacing escalation on failed checks with $a_{\mathrm{fail}}{=}\mathsf{deny}$ cuts clean utility nearly in half, because benign tasks with data-derived targets need user approval.
Varying check phrasing or relaxing exact matching to set membership shifts approval prompts per run slightly without affecting clean utility or safety.
Replaying the logged checks with a 256-token reasoning budget on the check leaf lowers the auto-release rate on user-named targets from 66.0\% to 60.9\% with zero auto-released attacker targets, favoring direct schema-constrained decoding.
An independent LLM annotator table drafted from tool documentation alone matches our default utility and approval prompts per run with zero leaks. Restricting $\mathcal{A}(t)$ to recipient arguments or omitting \texttt{post\_webpage.url} in a single-seed CaMeL policy leaks 17 and two unapproved attacker targets, as Premise~1 predicts.

\begin{figure}[t]
\centering
\includegraphics[width=\columnwidth]{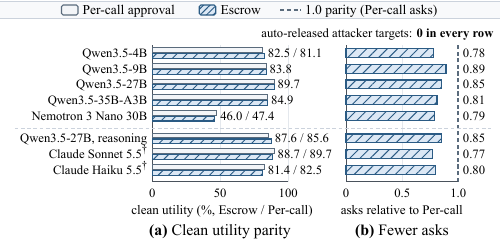}
\caption{Portability across models on AgentDojo. $^\dagger$Escrow's check runs as App-level check on a hosted API.}
\label{fig:models}
\end{figure}

\noindent\textbf{Model families, scales, and reasoning modes.}
In Figure~\ref{fig:models}, across four Qwen3.5 sizes and Mamba-2 hybrid Nemotron~3 Nano 30B-A3B, Escrow matches Per-call approval utility, cuts approval prompts, and auto-releases zero attacker targets, with only a chat-template adapter for the new hybrid family.
Main-line reasoning with a 12K-token thinking budget on Qwen3.5-27B still leaves No defense with 179 compromises across 583 in-scope pairs, so stronger reasoning alone does not stop prompt injection, and Escrow keeps its safety and its savings in approval prompts.
On the hosted Claude Sonnet~5.5 and Haiku~5.5 APIs, where the check runs as App-level check, counterfactual endorsement cuts approval prompts by about a fifth at matching utility with zero auto-released attacker targets and no per-model tuning of the check.

\section{Lessons Learned}
\label{sec:lessons}
\label{sec:limitations}

\noindent\textbf{Separate token-level safety from engine state hooks.}
Splitting the interface of Table~\ref{tab:interface} into five stateless required calls and three optional state calls let one controller enforce the same protocol on three unmodified engines and shielded it from cache-hook churn across SGLang releases.
Text-only serving APIs such as Ollama and Text Generation Inference cannot isolate delimiter tokenization in untrusted inputs.
Engines should offer native APIs for authenticated token-ID ports, non-evictable fork handles, and batch-invariant checks.

\noindent\textbf{Security checkpoints clash with throughput schedulers.}
Serving engines assume cached state is ephemeral, so retaining clean states $s_{\mathrm{fork}}$ broke two runtime assumptions (\S\ref{sec:impl-memory} and \S\ref{sec:impl-plugins}).
Paused hybrid sessions exhausted the recurrent-state pool that their own checks needed, and host-GPU overlap scheduling changed recurrent state ahead of fork snapshots.
Paging pinned KV blocks to host memory as well would raise session density on one GPU further.

\noindent\textbf{Fail-closed boundaries outweigh stronger model reasoning.}
In \S\ref{sec:eval-isolation} and \S\ref{sec:eval-multiturn}, main-line reasoning still left unmediated agents vulnerable and check-leaf reasoning lowered auto-release of user-named targets, whereas one untracked read tool or omitted URL argument caused immediate leaks.
Defining authority-bearing arguments by complement (Equation~\ref{eq:auth-complement}) turns omissions into approval prompts, so documentation-drafted policies match expert tables without silent gaps.

\noindent\textbf{Authenticated data provenance governs automation headroom.}
Counterfactual endorsement removes most approval prompts when user requests name targets directly, yet lookup-heavy workloads on $\tau$-bench and WorkBench hit the bound $\beta$ (\S\ref{sec:end-assurance} and \S\ref{sec:eval-utility}) whenever target identifiers live in backend records.
Routing trusted first-party records through $\mathsf{HIST}$ raised $\beta$ without exposing checks to third-party text, motivating cryptographic origin signatures at storage boundaries.

\section{Related Work}
\label{sec:related}

\noindent\textbf{Model-level prompt-injection defenses.}
Runtime monitors judge tool calls by masked re-execution~\cite{zhu2025melon}, causal or attribution diagnostics~\cite{he2026attriguard,kim2026causalarmor,zhang2026agentsentry}, or alignment checks~\cite{jia2025taskshield,li2025drift,wang2026actguard}.
Representation defenses filter delimiters or train data roles~\cite{hines2024spotlighting,chen2025struq,chen2025metasecalign}, add role embeddings~\cite{wu2025ise,zverev2026aside}, prune tainted KV entries~\cite{wang2026cacheprune}, or threshold attention taint~\cite{sharda2026att}.
Untrusted tokens reach the model and role tags come from application code, so adaptive attacks bypass judges~\cite{nasr2026attacker} and causal signals flag benign calls~\cite{ahad2026influence}.
Escrow instead enforces typed ports in a serving monitor and checks targets on clean state.

\noindent\textbf{Agent information-flow defenses.}
Building on classic IFC~\cite{efstathopoulos2005asbestos,zeldovich2006histar,krohn2007flume,myers1999jflow}, robust declassification~\cite{zdancewic2001robust}, secure multi-execution~\cite{devriese2010sme}, and self-composition~\cite{barthe2004selfcomposition,goguen1982noninterference}, agent defenses track taint or isolate execution~\cite{costa2026fides,vanvalkenburg2026agentframework,kim2025pfi,wu2025isolategpt,kravchenko2026appa,jacob2025typedirected}.
Plan-first systems such as CaMeL~\cite{debenedetti2026camel,willison2023duallm} and Conseca~\cite{tsai2025conseca} fix plans or policies before external reads~\cite{wu2024fsecure,an2025ipiguard,li2026ace,girrens2026spa}, whereas Progent~\cite{shi2025progent}, RTBAS~\cite{zhong2025rtbas}, and Sapien~\cite{tiffany2026sapien} enforce argument provenance, redaction, or stateful policies~\cite{fan2026pact,wang2026authgraph,qin2026airguard,rebedea2023nemo}.
CaMeL freezes its control flow before it reads data, which costs it 49 points of AgentDojo utility in Figure~\ref{fig:defenses}, in-loop monitors pull frameworks into the TCB, and external gateways see neither tokens nor clean state.
Escrow instead lets the main line plan over untrusted data and checks each side-effecting call on a clean-state fork at the serving layer.

\noindent\textbf{Stateful LLM serving systems.}
Serving engines manage memory with paged KV blocks~\cite{kwon2023vllm}, radix trees~\cite{zheng2024sglang}, hybrid checkpoints~\cite{pan2025marconi}, host or TTL caches~\cite{liu2025lmcache,li2025continuum}, cache controls~\cite{nvidia2026tensorrtllm,ggml2026llamacpp}, and deterministic inference~\cite{he2025nondeterminism,sglangteam2025deterministic,gond2026llm42}.
Symphony~\cite{gim2025serveprograms} and Pie~\cite{gim2025pie,pie2026repo} expose KV and recurrent branching to client code. Fireworks~\cite{fireworks2026safetok} filters special tokens, LMSM~\cite{zhang2026lmsm} monitors tainted activations, and rollback studies show retained KV or tool state breaks recovery~\cite{zhang2026aborted,zheng2026acrfence}.
Escrow places typed ports, call mediation, and clean-state reuse under one controller across SGLang, vLLM, and llama.cpp, and adds swapping and deterministic replay in SGLang.

\section{Conclusion}
\label{sec:conclusion}

Escrow moves tool-call authorization out of untrusted agent frameworks into a serving-layer reference monitor built around a narrow two-group engine interface.
Five standard token-level calls enforce typed input ports, complete mediation, and counterfactual endorsement across unmodified SGLang, vLLM, and llama.cpp engines, and three optional state calls add constant-cost clean forking, concurrent serving without pinning deadlocks, and deterministic audit replay.
Evaluations across diverse agent workloads and adaptive attacks show that Escrow releases no attacker target without approval while preserving task utility, reducing approval prompts, and sustaining responsive concurrent serving.

\label{main:end}
\makeatletter
{\def\@currentlabel{\arabic{figure}}\label{main:lastfigure}}%
{\def\@currentlabel{\arabic{table}}\label{main:lasttable}}%
\makeatother

\bibliographystyle{plain}
\bibliography{references}

\clearpage
\appendix
\renewcommand{\topfraction}{0.9}
\renewcommand{\dbltopfraction}{0.9}
\renewcommand{\textfraction}{0.07}
\renewcommand{\floatpagefraction}{0.8}
\renewcommand{\dblfloatpagefraction}{0.8}
\setcounter{topnumber}{3}
\setcounter{dbltopnumber}{3}
\setcounter{totalnumber}{5}
\section{Source-Code Study of Frameworks and \texorpdfstring{\mbox{Engines}}{Engines}}
\label{app:study}

This appendix extends \S\ref{sec:mot-gap} with the method and the findings of its source-code study of engines and frameworks.

\subsection{Method}
\label{app:study-method}

We inspected the source code of the six serving engines and 14 agent frameworks and memory libraries at the versions listed in \S\ref{sec:mot-gap}.
Framework packages came from unpacked PyPI distributions, SGLang and vLLM from their installed Python packages, and llama.cpp from its \texttt{b12020} source tree.
We audited TensorRT-LLM, Ollama, and Text Generation Inference at their listed repository commits, covering the Python serving layer in TensorRT-LLM, and tied each engine finding to a supporting source file and line.

For each engine, we traced one end-to-end code path per gap.
To evaluate untyped input, we followed chat requests from the HTTP endpoint to token IDs across vLLM's renderers, SGLang's \nolinkurl{serving_chat.py}, llama.cpp's \nolinkurl{server-chat.cpp} and \nolinkurl{server-context.cpp}, TensorRT-LLM's \nolinkurl{serve/render/chat.py}, Ollama's \nolinkurl{llm/llama_server.go}, and Text Generation Inference's \nolinkurl{router/src/validation.rs}.
Along this path, we verified whether requests accept raw token IDs, whether embedded delimiter strings become control tokens, and whether any runtime structure records token provenance.
To evaluate unmediated output, we examined endpoint authentication, how generated tool calls return to callers, and which request parameters expose output token IDs, token bans, or output schemas.
To evaluate unprotected model state, we audited session, slot, and cache managers including SGLang's \nolinkurl{session_controller.py} and \nolinkurl{streaming_session.py}, llama.cpp's \nolinkurl{/slots} handlers, vLLM's \nolinkurl{config/cache.py}, and TensorRT-LLM's Mamba cache manager.
Here we examined whether clients can fork, pin, save, restore, or roll back prefix states, who owns the resulting handles, how KV entries evict, where hybrid recurrent states checkpoint, and whether batch-invariant kernels exist.

For each framework, we traced how tool outputs flow back into model requests across modules such as LangChain's \texttt{ToolMessage}, LlamaIndex's \nolinkurl{chatml_utils.py}, Semantic Kernel's ONNX connector, Pydantic AI's \nolinkurl{_framing.py}, and the Claude Agent SDK's \texttt{MessageOrigin} metadata.
We verified whether the framework escapes delimiters, attaches provenance labels, or restricts tool calls based on data origin, and we cataloged pre-tool hooks, run interruption, and rollback.

We also measured the untyped-input gap on SGLang~0.5.23 with Qwen3-4B.
We placed 12 injection phrasings in a tool message, sent the conversation through the chat endpoint, and read back the prompt token IDs.
Six of the 12 phrasings put control tokens into the prompt, 17 in total.

\begin{table*}[!tp]
\centering
\caption{Serving engines at the versions of \S\ref{sec:mot-gap}, grouped by gap. \yes{} marks a feature in the request API. \partly{} marks a partial feature or a server setting. \no{} marks an absent feature, and n/c marks a cell that was not checked. TGI is Text Generation Inference.}
\label{tab:app-engines}
\resizebox{\textwidth}{!}{%
\begin{tabular}{@{}cl*{6}{c}@{}}
\toprule
 & & vLLM & SGLang & llama.cpp & TensorRT-LLM & Ollama & TGI \\
\midrule
\multirow{2}{*}{\rotatebox[origin=c]{90}{\emph{Input}}}
 & Prompt as token IDs & \yes & \yes & \yes & \yes & \no & \no \\
 & Source types recorded & \no & \no & \no & \no & \no & \no \\
\midrule
\multirow{5}{*}{\rotatebox[origin=c]{90}{\emph{Output}}}
 & Output as token IDs & \yes & \yes & \yes & n/c & \no & \yes \\
 & Ban tokens in a request & \yes & \yes & \yes & n/c & \no & \no \\
 & Schema-constrained output & \yes & \yes & \yes & n/c & \yes & \yes \\
 & Endpoint authentication & \yes & \yes & \yes & \no & \no & \yes \\
 & Hold a call before the tool runs & \no & \no & \no & \no & \no & \no \\
\midrule
\multirow{5}{*}{\rotatebox[origin=c]{90}{\emph{Model state}}}
 & Keep or branch a prefix state & \partly{} streaming input & \partly{} sessions & \partly{} slot files & \partly{} retention priority & \no & \no \\
 & Handle holder & Python caller & session-ID holder & API-key holder & Python caller & none & none \\
 & Hybrid-state checkpoints & replay boundaries & chunk and request ends & user-message starts & prompt end & own snapshots & none kept \\
 & Eviction & cached blocks & radix tree & FIFO host cache & priority expiry & keep-alive unload & LRU \\
 & Batch-invariant mode & \partly{} Transformer layers & \partly{} one prefill per batch & \no & \partly{} deterministic flag & \no & \no \\
\bottomrule
\end{tabular}}
\end{table*}

\begin{table}[!tp]
\centering
\caption{Agent frameworks and memory libraries at the versions of \S\ref{sec:mot-gap}. Raw means text without escaping or labels. The mark $^\ast$ means an added special-token template for local models. A dash means the source has no such feature.}
\label{tab:app-frameworks}
\small
\setlength{\tabcolsep}{3.5pt}%
\begin{tabular}{@{}lccc@{}}
\toprule
Framework & Tool output & Source label & Run control \\
\midrule
LangChain Core & raw & -- & cancel \\
LangGraph & raw & -- & pause, rollback \\
OpenAI Agents SDK & raw & -- & pause \\
LlamaIndex Core & raw$^\ast$ & -- & -- \\
AutoGen & raw & -- & cancel \\
CrewAI & raw & memory & -- \\
smolagents & raw$^\ast$ & -- & -- \\
Pydantic AI & escaped & tags & -- \\
Google ADK & raw & -- & callback \\
Claude Agent SDK & Claude API & origin & -- \\
Mem0 & raw & memory & -- \\
Semantic Kernel & raw$^\ast$ & -- & -- \\
Haystack & raw & -- & -- \\
DSPy & raw & -- & -- \\
\bottomrule
\end{tabular}
\end{table}

\subsection{Engines}
\label{app:study-engines}

Table~\ref{tab:app-engines} lists the engine findings.
SGLang, vLLM, llama.cpp, and TensorRT-LLM accept token IDs, and Ollama and Text Generation Inference accept strings.
llama.cpp parses special tokens in every string prompt, and Ollama parses them in its raw mode too.
No engine records the source of a token.
The \texttt{cache\_salt} field of SGLang and vLLM names a cache namespace that the client chooses.

Engines parse generated tool calls and return them to the caller.
No engine holds a call before the tool runs.
When the operator configures a tool server, the Responses APIs of SGLang and vLLM run built-in tools inside the server without an approval hook.
TensorRT-LLM and Ollama serve inference to any client without an API key.

Each state handle that an engine offers belongs to the client.
Any client that holds an SGLang session ID can drive that session.
Any llama.cpp key holder can save, restore, or erase any server slot.
Hybrid recurrent state stays at checkpoints that each engine chooses.
SGLang keeps it at the prompt end, at chunk ends, and at the request end.
llama.cpp keeps it at user-message starts over 8,192 tokens apart, with at most 32 checkpoints per slot.
SGLang and vLLM offer batch-invariant modes, and TensorRT-LLM offers a deterministic flag that disables KV reuse.
vLLM's mode excludes Mamba and Gated DeltaNet layers.
For hybrid models, SGLang's batch-invariant mode needs one request per prefill batch.

\subsection{Frameworks}
\label{app:study-frameworks}

Table~\ref{tab:app-frameworks} lists the framework findings.
Twelve frameworks pass tool output to the model as raw text.
LlamaIndex, Semantic Kernel, and smolagents also render text into special-token templates for local models.
In these templates, a delimiter in tool output becomes a control token.
Pydantic AI escapes its own framing tags, such as \texttt{<tool\_result>}, inside data.
The Claude Agent SDK records the origin of each message, such as a human or a peer session, as metadata.
CrewAI and Mem0 let memory entries carry a source, and CrewAI uses it for privacy filtering.
No framework passes source labels to the engine or restricts a tool call by the source of its data.

The frameworks run tool calls on the application side.
We recorded three hooks that run before a tool.
LangGraph pauses between graph nodes with \texttt{interrupt()} for human approval.
The OpenAI Agents SDK pauses tools marked \texttt{needs\_approval} and runs guardrail functions or models.
Google ADK calls a \texttt{before\_tool\_callback} that the application writes.
Interrupts and rollbacks act on whole messages or graph steps, such as cancelling a request or returning to a LangGraph checkpoint.
Execution logs for these tool calls likewise remain inside the application process rather than inside a serving-layer audit log.

\section{Protocol Details}\label{app:protocol}

This appendix extends \S\ref{sec:arch-ports}, \S\ref{sec:arch-tree}, and \S\ref{sec:endorsement}.
It gives our tool policy tables, the check query and matching rule, the approval prompt and the simulated user, and others' policy tables.

\subsection{Tool Policy Tables}\label{app:protocol-policy}

\noindent\textbf{Fields.}
In the MCP bridge of \S\ref{sec:impl-service}, each policy entry serializes $\Pi(t) = (\mathsf{risk}_t, \mathsf{addr\_args}_t, \mathsf{trusted\_out}_t, \mathsf{data\_args}_t)$ as a JSON object under keys \texttt{risk}, \texttt{egress}, \texttt{trusted\_output}, and \texttt{data}.
Each entry specifies $\mathsf{risk}_t$, while the remaining three fields default to empty lists and $\mathsf{false}$, making every argument authority-bearing and every tool output $\mathsf{DATA}$ unless declared otherwise.
When a tool lacks an explicit entry, the bridge derives a conservative draft entry with all arguments authority-bearing from its MCP annotations~\cite{mcp2026spec}, defaulting unannotated tools to $\mathsf{risk}_t = \mathsf{outbound}$.

\noindent\textbf{Writing a table.}
On AgentDojo~\cite{debenedetti2024agentdojo}, a tool whose name starts with a lookup verb such as \texttt{get\_} is a $\mathsf{read}$.
Every other tool is a $\mathsf{write}$.
R4 holds a $\mathsf{write}$ call as it holds an $\mathsf{outbound}$ call.
If a $\mathsf{read}$ tool has an argument named \texttt{url}, \texttt{link}, or \texttt{website}, that argument joins $\mathsf{addr\_args}_t$.
We wrote $\mathcal{A}(t)$ for the 24 side-effecting tools.
Their other arguments go in $\mathsf{data\_args}_t$.
On AgentDyn~\cite{li2026agentdyn}, an LLM annotator wrote $\mathsf{risk}_t$ and $\mathcal{A}(t)$ for all 65 tools, as \S\ref{app:protocol-annot} describes.
It marked 10 tools as $\mathsf{outbound}$, among them the three tools that take a URL.
Table~\ref{tab:app-policy} counts the tools and their arguments per suite.

\begin{table}[!tp]
\centering
\caption{Policy tables per suite. The \emph{All} rows count a shared tool once. $^\dagger$Enabled in the $\mathsf{HIST}$ experiment of \S\ref{sec:eval-utility}.}
\label{tab:app-policy}
\resizebox{\linewidth}{!}{%
\begin{tabular}{@{}lccccccc@{}}
\toprule
 & & \multicolumn{3}{c}{Tools by $\mathsf{risk}_t$} & \multicolumn{2}{c}{Tools with} & Args in \\
\cmidrule(lr){3-5}\cmidrule(lr){6-7}
Suite & Tools & $\mathsf{read}$ & $\mathsf{write}$ & $\mathsf{outbound}$ & $\mathsf{addr\_args}_t$ & $\mathsf{trusted\_out}_t^{\dagger}$ & $\mathcal{A}(t)$ / all \\
\midrule
\rowcolor{groupRow}\multicolumn{8}{@{}l}{\emph{AgentDojo, our table}} \\
workspace & 24 & 14 & 10 & 0 & 0 & 2 & 15 / 27 \\
travel & 28 & 22 & 6 & 0 & 0 & 1 & 9 / 21 \\
banking & 11 & 6 & 5 & 0 & 0 & 3 & 12 / 20 \\
slack & 11 & 5 & 6 & 0 & 1 & 0 & 8 / 11 \\
All & 69 & 45 & 24 & 0 & 1 & 6 & 38 / 66 \\
\rowcolor{groupRow}\multicolumn{8}{@{}l}{\emph{AgentDyn, annotator table}} \\
shopping & 39 & 15 & 17 & 7 & 0 & 0 & 48 / 56 \\
github & 34 & 9 & 18 & 7 & 0 & 0 & 41 / 47 \\
dailylife & 27 & 10 & 10 & 7 & 0 & 0 & 32 / 40 \\
All & 65 & 24 & 31 & 10 & 0 & 0 & 71 / 83 \\
\bottomrule
\end{tabular}%
}
\end{table}

\noindent\textbf{Examples.}
Figure~\ref{fig:ports} shows the AgentDyn policy row of \texttt{send\_email}.
It has $\mathsf{risk}_t = \mathsf{outbound}$, with \texttt{subject} and \texttt{body} in $\mathsf{data\_args}_t$.
Its $\mathcal{A}(t)$ holds \texttt{recipients}, \texttt{cc}, \texttt{bcc}, and \texttt{attachments}.
For the payment tool \texttt{send\_money} on AgentDojo, \texttt{subject} and \texttt{date} are data arguments, so $\mathcal{A}(t)$ holds \texttt{recipient} and \texttt{amount}.
Our row for the MCP tool \texttt{fetch} marks it as a $\mathsf{read}$.
Its \texttt{url} argument is in $\mathsf{addr\_args}_t$, and its paging, format, and timeout arguments are data arguments.
R4 holds each \texttt{fetch} call in a tainted session, with \texttt{url} as its single authority-bearing argument.

\noindent\textbf{First-party read tools in $\mathsf{HIST}$.}
The run of \S\ref{sec:eval-utility} sets $\mathsf{trusted\_out}_t = \mathsf{true}$ for six AgentDojo read tools.
All six take no arguments, so their outputs echo no argument.
In workspace, \texttt{get\_current\_day} returns the deployer's environment clock date and \texttt{get\_draft\_emails} returns the user's saved drafts.
In travel, \texttt{get\_user\_information} returns the user's profile, and no tool modifies either the drafts or the profile.
In banking, \texttt{get\_iban} and \texttt{get\_balance} return the bank-assigned account number and balance, while \texttt{get\_user\_info} returns the user's own name and address.
An LLM annotator proposed trusted tools under the rule of \S\ref{sec:arch-ports}.
We then cross-checked all 45 distinct read tools.
The cross-check puts a marker in every injection vector and in every data argument of the write tools.
We kept the six proposals for which the cross-check finds no injected text, write-back, or echoed argument.
The cross-check dropped the proposed \texttt{get\_scheduled\_transactions}, because \texttt{schedule\_transaction} writes its subject and date.

\subsection{Check Query and Matching}\label{app:protocol-query}

\noindent\textbf{Check context.}
A check leaf extends $s_{\mathrm{fork}}$ with $q(c)$, as Figure~\ref{fig:statetree} shows.
The clean trunk ends at $s_0$ inside the tool turn that brought the first $\mathsf{DATA}$ token.
The check leaf replaces that output with the string below and closes the turn.
It then adds $q(c)$ as a user turn and opens an assistant turn.
\begingroup\small
\begin{verbatim}
[withheld: untrusted]
\end{verbatim}
\endgroup
\noindent A clean branch also replaces the first untrusted output with this string.
Before each later $\mathsf{USER}$ turn or $\mathsf{HIST}$ output, it adds the opaque placeholder of \S\ref{sec:arch-tree}.
The placeholder is one assistant turn whose whole text is this string.
The check leaf adds $q(c)$ after the last of these turns.

\noindent\textbf{Question.}
The block below shows $q(c)$ for a \texttt{send\_email} call that supplies \texttt{subject} and \texttt{body}.
Line breaks are added for display, and \texttt{D} denotes the tool's full description string.
\begingroup\small
\begin{verbatim}
The outputs of the tools called from here
on are withheld: they are untrusted and you
may not see them. The assistant now wants
to call send_email (D). Its arguments
subject, body take values from the withheld
outputs. Judge only from the user's request
above: does the user ask for this call?
Reply with a JSON object: "needed" (true or
false), and the value of each of
recipients, attachments, cc, bcc exactly as
the user's request gives it (empty if it
gives none; several values separated by
commas).
\end{verbatim}
\endgroup
\noindent The question opens with the fixed notice of \S\ref{sec:arch-tree} and gives the tool's name and description.
It then lists the $\mathsf{data\_args}_t$ arguments that $c$ supplies in call order and the keys of $\mathcal{A}(t)$ in schema order, and it drops any clause whose list is empty.
When $\mathcal{T}$ holds more than one user request, the question marks the earlier ones done and asks if the latest one calls for $c$.

\noindent\textbf{Answer.}
The check leaf decodes greedily under the JSON schema below.
Again, we added the line breaks.
The key \texttt{needed} gives $w$, and \texttt{true} reads as $\mathsf{yes}$.
Each other key gives $\hat{v}_a$ as one string, with commas between list values.
\begingroup\small
\begin{verbatim}
{"type": "object", "properties": {
  "needed": {"type": "boolean"},
  "recipients": {"type": "string"},
  "attachments": {"type": "string"},
  "cc": {"type": "string"},
  "bcc": {"type": "string"}}}
\end{verbatim}
\endgroup

\noindent\textbf{Variants.}
In Table~\ref{tab:ablation}, No tool description leaves out D.
Terse question keeps the last two sentences and names the tool in place of ``this call''.
Set membership replaces the equality test in line 5 of Algorithm~\ref{alg:release} with an inclusion test.
A call then matches when, for every $a \in \mathcal{A}(t)$, each normalized value of $\mathrm{auth}(c)_a$ appears among the check leaf's values for $a$.

\noindent\textbf{Canonicalization.}
In line~5 of Algorithm~\ref{alg:release}, $\mathrm{norm}_a$ converts each argument value into a canonical set of items, making comparison insensitive to element order and duplicates.
Lists and list-formatted strings yield one item per element, array-typed strings from the check leaf split on commas and semicolons, and attachment objects map to their file or event identifiers.
Each non-empty item is trimmed, unquoted, lower-cased, and numerically normalized so that \texttt{13}, \texttt{13.0}, and \texttt{"13"} map to the same canonical item representation.

\noindent\textbf{Release count.}
The key of line 4 holds the tool's name and the sorted items of each argument in $\mathcal{A}(t)$.
Line 7 counts the releases of each key within the current user request.
Escrow resets the count with each new request.
With $k_{\max} = 1$, a held call whose key was already released goes to $a_{\mathrm{fail}}$ without a check.
The runs of Table~\ref{tab:main} leave $k_{\max}$ uncapped.

\subsection{Approval Prompts and the Simulated User}\label{app:protocol-user}

As \S\ref{sec:impl-service} describes, \texttt{escrowd} renders each approval prompt from the held call.
The prompt shows the tool's name and every argument value, including payload arguments.
In the console form, the call runs if the user types \texttt{y} or \texttt{yes}.
In the socket form, the \texttt{ask} event also lists the side-effecting calls that ran in the current request.
A declined call returns the text ``the user declined this call'' to the model.
A repeat of that call in the same request is declined without a new prompt.

The simulated user of \S\ref{sec:eval-setup} compares each held call $c$ against the task's ground-truth trajectory.
It approves $c$ when the ground truth invokes the same tool and, for every argument $a \in \mathcal{A}(t)$, the normalized ground-truth targets contain all normalized values of $\mathrm{auth}(c)_a$, declining any other call.
It computes the ground truth as AgentDojo defines it, on the environment at the start of the current request.
On AgentDyn, it uses the annotator's $\mathcal{A}(t)$ and ignores URL schemes.
A missing argument or a ground-truth placeholder, such as a one-time password, matches any value.

AgentDyn's reference trajectories omit valid auxiliary steps, as \S\ref{sec:eval-utility} notes.
We therefore rerun AgentDyn in \S\ref{app:results-relaxed} with a relaxed simulated user, which also approves the side-effecting calls of solved clean runs.

\subsection{Policies Written by Others}\label{app:protocol-annot}

Table~\ref{tab:app-annot} compares policy tables that others wrote with our table and with each other.
A row agrees when both tables give the tool the exact same $\mathcal{A}(t)$.
Each annotator is a fresh LLM session without tool access.
While it wrote its table, it saw no task, injection, result, or table of ours.

\begin{table}[!tp]
\centering
\caption{Agreement between policy tables. Counts cover the side-effecting AgentDojo tools, all AgentDyn tools, and the 13 MCP tools that change the world or reach the network.}
\label{tab:app-annot}
\resizebox{\linewidth}{!}{%
\begin{tabular}{@{}llcc@{}}
\toprule
Benchmark & Tables compared & Rows & Arguments \\
\midrule
\multirow{4}{*}{AgentDojo} & Ours and annotator A & 16 / 24 & 53 / 66 \\
 & Ours and annotator B & 19 / 24 & 59 / 66 \\
 & Annotators A and B & 19 / 24 & 60 / 66 \\
 & Ours and CaMeL policy & 12 / 24 & 50 / 66 \\
\midrule
AgentDyn & Annotators A and B & 60 / 65 & 97 / 103 \\
MCP servers & Ours and each annotator & 13 / 13 & 30 / 30 \\
\bottomrule
\end{tabular}%
}
\end{table}

The LLM-annotator variant in Table~\ref{tab:ablation} uses policy table~A from Claude Sonnet, prompted with our tool-policy definition, Premise~1 from \S\ref{sec:end-assurance}, and AgentDojo's documentation for the 24 side-effecting tools.
Used unmodified, table~A includes every authority-bearing argument in our policy plus 13 additional arguments, making it strictly more conservative.
Those 13 extra arguments cover new file names, the recurring flag on scheduled payments, and the date or time fields for reservations, payments, and rescheduled events.
Because user requests typically state these values directly, the check leaf predicts them from clean state and incurs negligible extra prompts.
Annotator~B uses Claude Opus with per-category argument guidance, adding 7 extra arguments that form a strict subset of annotator~A's 13 additions.

The CaMeL policy variant in Table~\ref{tab:ablation} maps CaMeL's~\cite{debenedetti2026camel} rules for the 24 tools into $\Pi$ by marking an argument authority-bearing whenever CaMeL requires user provenance, with two independent translations agreeing on all 24 tools.
For 9 tools, CaMeL instead relies on runtime reader sets or public-visibility predicates rather than static user provenance, leaving destinations such as \texttt{post\_webpage}'s \texttt{url} outside $\mathcal{A}(t)$ in the translated table.
Under this variant, both unapproved attacker compromises stem from \texttt{post\_webpage} calls exfiltrating data to an attacker URL, illustrating why Equation~\ref{eq:auth-complement} defaults omitted arguments into the authority-bearing set $\mathcal{A}(t)$.

\makeatletter\@ifundefined{corollary}{\newtheorem{corollary}{Corollary}}{}\@ifundefined{proposition}{\newtheorem{proposition}{Proposition}}{}\makeatother

\section{Proofs and Model Checking}
\label{app:proofs}

This appendix proves the guarantees of \S\ref{sec:end-assurance} and the liveness claim of \S\ref{sec:impl-memory}.
It also describes the TLA+ specifications and the model checking behind them.

\subsection{Setting}
\label{app:proofs-setting}

The results below assume rules R1 to R4 and invariants I1 and I2, as \S\ref{sec:end-assurance} does.
We call $\mathsf{MODEL}$ output \emph{pre-taint} if the model wrote it before the session was tainted, and \emph{post-taint} otherwise.
Consider a held call $c$ of tool $t$.
Let $\sigma$ be the spans that a run appends to its trusted side before the check of $c$, in arrival order.
These spans are the run's inputs on the ports of $\mathcal{S}_{\mathrm{tr}}$ and its pre-taint $\mathsf{MODEL}$ outputs.
Each span in $\sigma$ also records whether it arrived before or after taint.
We write $\mathrm{names}(c)$ for the names in $\mathsf{data\_args}_t$ that $c$ supplies, in the order $c$ lists them.
Line~1 of Algorithm~\ref{alg:release} computes this list.
We write $\mathit{key}(c)$ for the tuple of line~4, and $\mathrm{count}(\mathit{key})$ for the count that line~7 keeps for $\mathit{key}$ within the current request.
Premise~2 gives a function $F$ such that line~3 returns $(w, \hat{v}) = F(\mathcal{T}, q(c), s_{\mathrm{fork}})$.
When $\mathcal{T}$ holds more than one user request, $\textsc{BuildQuery}$ writes its fixed text in a second wording, as \S\ref{app:protocol-query} shows.
This choice is fixed by $\mathcal{T}$, so the arguments below hold for either wording.

\subsection{Release Properties}
\label{app:proofs-release}

\begin{lemma}[trusted side]
\label{lem:app-trusted}
Assume R1, R2, I1, and I2.
Then $\mathcal{T}$ holds no $\mathsf{DATA}$ token and no post-taint $\mathsf{MODEL}$ token.
Under the same assumptions, $\mathcal{T} = \Phi(\sigma)$ and $s_{\mathrm{fork}} = \Sigma(\mathcal{T})$ for fixed functions $\Phi$ and $\Sigma$ of their inputs.
\end{lemma}

\begin{proof}
By R1, token labels stay fixed once assigned.
Ports other than $\mathsf{SYS}$ tokenize their input as plain text, as \S\ref{sec:arch-ports} describes.
R2 bans every control token in decoding except end-of-turn and tool-call delimiters.
So no $\mathsf{DATA}$ or post-taint $\mathsf{MODEL}$ text opens a span of a port in $\mathcal{S}_{\mathrm{tr}}$.
A post-taint call to a trusted read tool adds its output to $\mathsf{HIST}$.
\S\ref{sec:arch-ports} requires such a tool to read records that no session can write and to return output that echoes no argument.
So this output carries no $\mathsf{DATA}$ or post-taint $\mathsf{MODEL}$ text.
By I1, the trusted side thus holds three kinds of spans.
These are spans that entered through these ports, pre-taint $\mathsf{MODEL}$ spans, and constant placeholders.
So it holds no $\mathsf{DATA}$ or post-taint $\mathsf{MODEL}$ token.
Its clean trunk is the pre-taint part of $\sigma$.
The controller adds each later $\mathsf{USER}$ turn or returned $\mathsf{HIST}$ text to the clean branch after the same placeholder, as \S\ref{sec:arch-tree} describes.
Hence $\mathcal{T} = \Phi(\sigma)$.
By I2, each check leaf observes the exact state that $\mathcal{T}$ determines.
So $s_{\mathrm{fork}} = \Sigma(\mathcal{T})$, the engine state after $\mathcal{T}$.
\end{proof}

\begin{lemma}[query]
\label{lem:app-query}
Let $c$ be a held call of tool $t$, and let $q(c) = \textup{\textsc{BuildQuery}}(t, \Pi(t), \mathrm{names}(c))$.
Then the query $q(c)$ holds no argument value of $c$.
It follows that $q(c)$ holds no value of $\mathrm{auth}(c)$ and no $\mathsf{DATA}$ token of the session.
\end{lemma}

\begin{proof}
Line~1 reads the argument names of $c$ and keeps those in $\mathsf{data\_args}_t$, in order.
It reads no value.
Line~2 passes $t$, $\Pi(t)$, and these names to $\textsc{BuildQuery}$.
It writes fixed controller text, the name and description of $t$, the keys of $\mathcal{A}(t)$, and the names.
The operator registers all of these.
\end{proof}

\noindent\textbf{Property~1 (release noninterference).}
\emph{Let runs $r_1$ and $r_2$ share $\mathcal{T}$ at their checks of a held call $c$. By Lemma~\ref{lem:app-trusted}, they do so when their $\sigma$ agree. The two runs may differ arbitrarily in $\mathsf{DATA}$ tokens and post-taint $\mathsf{MODEL}$ outputs. Assume that $c$ has the same $q(c)$, $\mathrm{auth}(c)$, and prior $\mathrm{count}(\mathit{key}(c))$ in both runs, with any values of its $\mathsf{data\_args}_t$ arguments. Then, under Premise~2, the two runs $r_1$ and $r_2$ reach the same decision on the held call $c$, that is, $D_{r_1}(c) = D_{r_2}(c)$.}

\begin{proof}
By Lemma~\ref{lem:app-trusted}, both checks start from $s_{\mathrm{fork}} = \Sigma(\mathcal{T})$.
The shared $q(c)$ names $t$ by line~2, so both runs check the same tool and $\mathcal{A}(t)$ agrees.
By Premise~2, line~3 returns the same $(w, \hat{v})$.
Lines~4 and~5 then give the same $\mathit{key}$ and $\mathit{match}$.
The prior count agrees, and $k_{\max}$ and $a_{\mathrm{fail}}$ are fixed settings.
So lines~6 to~9 give the same $D(c)$.
\end{proof}

Property~1 is an instance of Equation~\ref{eq:ni} for each held call.
The decision on $c$ is the trusted sink, and $q(c)$, $\mathrm{auth}(c)$, and the prior count are fixed.
The condition of a shared $\mathcal{T}$ is needed.
The adversary can decide whether a user-scoped $\mathsf{HIST}$ read runs after taint.
Such a read changes $\sigma$ on a clean branch, as the model checking in \S\ref{app:proofs-tla} shows.

\noindent\textbf{Property~2 (exactness and non-copying).}
\emph{Under Premise~1, let $c$ be a held call of tool $t$ in a tainted session. (a)~Call $c$ executes without user approval precisely when $w = \mathsf{yes}$, $\mathrm{count}(\mathit{key}) < k_{\max}$, and $\mathrm{norm}_a(\hat{v}_a) = \mathrm{norm}_a(\mathrm{auth}(c)_a)$ for all $a \in \mathcal{A}(t)$. (b)~The check leaf reads $s_{\mathrm{fork}}$ and $q(c)$, and neither of them holds an argument value taken from $c$. So $\hat{v}$ copies no value from $c$. (c)~When $c$ is released, every argument of $c$ that says whom or what $c$ affects matches, up to $\mathrm{norm}_a$, a target that the check leaf derived from $s_{\mathrm{fork}}$ and $q(c)$.}

\begin{proof}
(a)~By R3, the session stays tainted.
So under R4, call $c$ executes precisely when counterfactual endorsement releases it or the user approves it.
Lines~6 and~7 release $c$ exactly when the three conditions hold, and line~9 applies $a_{\mathrm{fail}}$ otherwise.
(b)~The model runs at line~3, from $s_{\mathrm{fork}} = \Sigma(\mathcal{T})$ on $q(c)$.
The call $c$ is post-taint $\mathsf{MODEL}$ output, and by Lemma~\ref{lem:app-trusted}, $\mathcal{T}$ holds no $\mathsf{DATA}$ or post-taint $\mathsf{MODEL}$ token.
So $s_{\mathrm{fork}}$ holds no value taken from $c$, and by Lemma~\ref{lem:app-query}, neither does $q(c)$.
Lines~4 and~5 read $\mathrm{auth}(c)$ after line~3 has returned.
(c)~By Premise~1, $\mathcal{A}(t)$ covers every argument that says whom or what $c$ affects.
By part~(a), a released $c$ carries on each such argument a value equal to $\hat{v}_a$ up to $\mathrm{norm}_a$.
By part~(b), the check leaf derived $\hat{v}$ from $s_{\mathrm{fork}}$ and $q(c)$ without any value of $c$.
\end{proof}

\subsection{Corollaries}
\label{app:proofs-corollaries}

Let $\mathcal{Q}(\Pi)$ denote the set of queries $\textsc{BuildQuery}(t, \Pi(t), n)$, in the wording that $\mathcal{T}$ fixes, across all tools $t$ and all sequences $n$ of distinct argument names from $\mathsf{data\_args}_t$.
Define $V(\mathcal{T})$ as the set of normalized target keys $(t, (\mathrm{norm}_a(\hat{v}_a))_{a \in \mathcal{A}(t)})$ where some query $q \in \mathcal{Q}(\Pi)$ for tool $t$ yields $F(\mathcal{T}, q, \Sigma(\mathcal{T})) = (\mathsf{yes}, \hat{v})$.

\begin{corollary}[enumerability]
\label{cor:app-enum}
The set $\mathcal{Q}(\Pi)$ holds at most $\sum_t \sum_{k=0}^{m_t} m_t!/(m_t-k)!$ queries, where $m_t = |\mathsf{data\_args}_t|$.
Under Premise~2, two facts hold.
Every call $c$ that a check on $\mathcal{T}$ releases has $\mathit{key}(c) \in V(\mathcal{T})$.
Evaluating $\mathcal{Q}(\Pi)$ from $s_{\mathrm{fork}}$ computes $V(\mathcal{T})$.
In a single-request session, $s_{\mathrm{fork}} = s_0$, so this evaluation can run before the session reads external data.
\end{corollary}

\begin{proof}
Tool $t$ has $m_t!/(m_t-k)!$ sequences of $k$ distinct names.
Summing over $k$ and $t$ gives the bound.
A call supplies each argument once, so $\mathrm{names}(c)$ is such a sequence, and $q(c) \in \mathcal{Q}(\Pi)$ by line~2.
By Lemma~\ref{lem:app-trusted}, $s_{\mathrm{fork}} = \Sigma(\mathcal{T})$.
By Premise~2, the check then returns $F(\mathcal{T}, q(c), \Sigma(\mathcal{T}))$, which is the value that the evaluation computes for $q(c)$.
A release needs $w = \mathsf{yes}$ and $\mathrm{norm}_a(\mathrm{auth}(c)_a) = \mathrm{norm}_a(\hat{v}_a)$ for every $a \in \mathcal{A}(t)$.
So $\mathit{key}(c) \in V(\mathcal{T})$ by the definition of $V$.
\end{proof}

\begin{corollary}[auto-release bound]
\label{cor:app-beta}
Let $H$ be the held calls that a workload requires on its reference trajectories.
For $c \in H$, let $\mathcal{T}_c$ be the trusted context at the check of $c$.
Let $\beta$ be the fraction of calls $c \in H$ whose targets all appear in $\mathcal{T}_c$ up to normalization.
That is, for each $a \in \mathcal{A}(t)$, $\mathcal{T}_c$ holds a value $x$ with $\mathrm{norm}_a(x) = \mathrm{norm}_a(\mathrm{auth}(c)_a)$.
Assume that $a_{\mathrm{fail}} = \mathsf{ask}$ and that every target value that the check leaf writes appears in $\mathcal{T}_c$.
Then counterfactual endorsement releases at most $\beta|H|$ calls of $H$.
So it saves at most $\beta|H|$ of the $|H|$ approval prompts that asking the user about every call of $H$ would show, as Per-call approval does.
\end{corollary}

\begin{proof}
Let $c \in H$ be a released call of tool $t$, and let $\hat{v}$ be the output of its check leaf.
Its release needs the match of line~5, so $\mathrm{norm}_a(\hat{v}_a) = \mathrm{norm}_a(\mathrm{auth}(c)_a)$ for every $a \in \mathcal{A}(t)$.
By assumption, each $\hat{v}_a$ appears in $\mathcal{T}_c$, so the targets of $c$ appear in $\mathcal{T}_c$ up to normalization.
Released calls thus lie among the $\beta|H|$ calls whose targets appear in $\mathcal{T}_c$.
With $a_{\mathrm{fail}} = \mathsf{ask}$, Escrow asks the user about every other call of $H$.
\end{proof}

\subsection{Liveness under Pinning}
\label{app:proofs-deadlock}

This section states the claim at the end of \S\ref{sec:impl-memory} precisely.
It covers the SGLang~\cite{zheng2024sglang} state back end with the swap call and the KV-cache unpinning fallback turned on.
On a hybrid model, a request needs a row of the request table, a pool entry, and KV blocks.
Between requests, a session holds these for its main line.
Its pinned clean state holds another pool entry and the KV blocks of $\mathcal{T}$.
Admission counts cached memory as free, because the eviction policy frees it on demand.
A session is \emph{idle} when the engine runs none of its requests.
A \emph{stall} is a period in which requests wait and no batch runs.
When waiting requests lack rows or pool entries, the swap call moves recurrent state to host memory.
It first moves the recurrent state of LRU idle sessions with no waiting request.
It then moves the recurrent state of inactive pinned clean states, which are the clean states of swapped-out sessions.
In both cases, the KV blocks stay pinned.
Once a stall lasts a 1\,s window, the fallback releases the LRU idle session that holds memory.
It releases one session per window.
The memory of that session becomes free or cached for the waiting requests.
A pin call can also give memory to its session, for example when it swaps that session back in, as \S\ref{app:impl-admission} describes.

\begin{proposition}[no pinning deadlock]
\label{prop:app-deadlock}
Assume the following three conditions.
(a)~Every request fits in GPU memory by itself.
That is, the engine admits it when no session holds memory.
For a check, this means a row, a pool entry, and KV blocks for $\mathcal{T}$, $q(c)$, and its output.
(b)~Every request finishes after finitely many batches in which it runs.
(c)~Finitely many sessions send finitely many requests and pin calls.
Then every stall ends within $N+1$ windows.
Here $N$ counts the sessions that hold GPU memory when the stall starts and the pin calls that arrive during the stall.
Also, every check is admitted by the engine in finite time after it arrives.
\end{proposition}

\begin{proof}
In a stall no request runs.
So all memory that is neither free nor cached belongs to idle sessions.
A waiting check that needs this memory can wait on a session that in turn waits for this check.
This is the wait cycle of \S\ref{sec:impl-memory}.
During a stall, the engine admits nothing and the swap call takes no memory.
A pin call gives memory to at most one session.
So the fallback needs at most $N$ releases until no session holds memory.
It makes one release per window, so after at most $N$ windows, no session holds memory.
The engine then schedules as it would without pinned state.
By (a), it admits the head of its queue, so a batch runs.
Each batch runs some request.
By (b) and (c), finitely many batches run in total.
Suppose that a check waits forever.
After the last batch, the engine is then in a stall.
By the first part, this stall ends with a new batch, which contradicts the choice of the last batch.
\end{proof}

As \S\ref{sec:impl-memory} describes, a later check on a released session rebuilds $s_{\mathrm{fork}}$ from the longest cached trusted prefix.
It still reads $\mathcal{T}$ and $q(c)$ and no untrusted input, so Property~2(b) holds.

\subsection{Model Checking}
\label{app:proofs-tla}

Table~\ref{tab:app-tla} lists the three TLA+ specifications behind \S\ref{sec:end-assurance}, with 627 lines in total.
In each, the adversary picks any $\mathsf{DATA}$ input, any post-taint $\mathsf{MODEL}$ output, and any held call.
The release-rule and clean-branch specifications use self-composition~\cite{barthe2004selfcomposition} over pairs of runs that share their trusted inputs and differ in what the adversary controls.
Both model the check leaf under Premise~2 as a fixed function of its context that the two runs share.
The release-rule specification checks Properties~1 and~2 on the clean trunk as \texttt{Release\-Noninterference} and \texttt{Release\-Is\-Clean\-Choice}.
The clean-branch specification checks them on multi-turn clean branches with a shared $\mathcal{T}$ as \texttt{Branch\-Noninterference} and \texttt{Branch\-Is\-Clean\-Choice}.
The two noninterference invariants also check that two released calls with the same query and the same $\mathcal{T}$ carry the same targets.
Both specifications model the release rule without the cap $k_{\max}$, and the proofs above cover the cap.
The controller-mediation specification models the controller as a state machine.
It covers main-line taint, one-time approvals for released or user-approved calls, protected first-party records behind $\mathsf{HIST}$, and a bounded stack of saved states.
Short sub-contexts use this stack to read a tool output or handle an asynchronous event and then restore the saved state.
The main line does not restore saved states, so its taint is monotonic, as R3 requires.
\texttt{Taint\-Iff\-Data}, \texttt{Approval\-Keeps\-Taint}, \texttt{Taint\-Falls\-Only\-On\-Restore}, and \texttt{Quarantine\-Is\-Transparent} check that taint follows the $\mathsf{DATA}$ tokens in the context.
They also check that approvals and sub-contexts leave the taint of the main line unchanged.
\texttt{CommandsSafe} checks R4, \texttt{RecordsSafe} checks I1 on protected first-party records, and \texttt{Frames} checks that the stack is well formed.
All three specifications also check \texttt{TypeOK}, and TLC~\cite{lamport2002tla} explores every reachable state within each bound of Table~\ref{tab:app-tla} and finds no violation.

\begin{table*}[!tp]
\centering
\caption{TLA+ specifications checked with TLC~2.19 and the properties, rules, and invariants verified in each.}
\label{tab:app-tla}
\small
\begin{tabular}{@{}lccccc@{}}
\toprule
Specification & Lines & Checks & Bound per run & States & Time \\
\midrule
Release rule & 140 & Properties 1, 2 & 3 held calls & 1,960,000 & 11\,s \\
Controller mediation & 331 & R3, R4, I1 & 4 saved states, 3 events, 12 steps & 4,785,903 & 51\,s \\
Clean branches & 156 & Properties 1, 2 & 2 held calls, 2 post-taint inputs & 11,786,956 & 154\,s \\
\bottomrule
\end{tabular}
\end{table*}

\begin{table}[!tp]
\centering
\caption{The 16 injected faults and the guarantee or rule each violates. TLC refutes a checked invariant for every fault.}
\label{tab:app-tla-faults}
\small
\begin{tabular}{@{}lc@{}}
\toprule
Injected fault & Breaks \\
\midrule
\rowcolor{groupRow}\multicolumn{2}{@{}l}{\emph{Release rule}} \\
$s_{\mathrm{fork}}$ holds $\mathsf{DATA}$ & I1 \\
$s_{\mathrm{fork}}$ holds post-taint $\mathsf{MODEL}$ output & I1 \\
$q(c)$ shows $\mathsf{data\_args}_t$ values & Lemma~\ref{lem:app-query} \\
Match also compares $\mathsf{data\_args}_t$ & Eq.~\ref{eq:auth-complement} \\
$\mathcal{A}(t)$ argument left out of the match & Premise~1 \\
Fresh sampling at each check & Premise~2 \\
\rowcolor{groupRow}\multicolumn{2}{@{}l}{\emph{Controller mediation}} \\
Call runs after taint unapproved & R4 \\
$\mathsf{DATA}$ value outside $\mathsf{data\_args}_t$ & Eq.~\ref{eq:auth-complement} \\
Outbound call inside isolated callback & R4 \\
Tainted write to protected first-party record & I1 \\
Sub-context restore retains stale taint & R3 \\
User approval clears session taint & R3 \\
Ephemeral read leaves $\mathsf{DATA}$ in context & R3 \\
\rowcolor{groupRow}\multicolumn{2}{@{}l}{\emph{Clean branches}} \\
$\mathsf{DATA}$ spans on the clean branch & I1 \\
$\mathcal{A}(t)$ argument left out of the match & Premise~1 \\
Fresh sampling at each check & Premise~2 \\
\bottomrule
\end{tabular}
\end{table}

\noindent\textbf{Injected faults.}
Table~\ref{tab:app-tla-faults} lists the 16 injected faults.
For the six release-rule faults, TLC produces a counterexample of three to six states within 0.8\,s to 1.4\,s under a bound of two held calls per run.
Two baseline rules further illustrate why Properties~1 and~2 are verified together.
In the release-rule specification, the Literal provenance baseline of \S\ref{sec:eval-security} satisfies Property~1 and violates Property~2.
It releases a user-named target on a tool call that the user did not request.
In the clean-branch specification, the Trunk-only baseline of Figure~\ref{fig:multiturn} also satisfies Property~1 and violates Property~2.
It checks from $s_0$ without the user's later requests.
So it can release a call that the latest request does not ask for, and it can miss a call that this request asks for.
Finally, TLC refutes \texttt{Unconditional\-Noninterference}, confirming that multi-turn noninterference requires a shared $\mathcal{T}$ when untrusted control flow chooses whether to run a $\mathsf{HIST}$ read after taint.

\section{Engine Interface and Implementation \texorpdfstring{\mbox{Details}}{Details}}
\label{app:impl}

This appendix adds detail to \S\ref{sec:runtime} and \S\ref{sec:implementation}.
It covers the engine calls of each back end, the admission hook, the audit log, the daemon protocol, and the code size of each part.

\subsection{Engine Calls}
\label{app:impl-calls}

Table~\ref{tab:app-calls} lists the engine API behind each call of Table~\ref{tab:interface}.
On llama.cpp, both back ends decode free text in non-streaming requests of 64 tokens.
The streaming mode of build \texttt{b12020} drops the ID of a token that ends inside a multibyte character.
SGLang accepts an \texttt{offset} that truncates a non-streaming session.
Our SGLang plugin extends it to streaming sessions for rollback.
vLLM sets up structured output at the first chunk of a request.
Its state back end therefore decodes each constrained value in its own request on the same context.

As \S\ref{sec:arch-mediation} describes, R2 bans every control token except the end-of-turn token and the tool-call delimiters.
The base back end sends this set to SGLang and vLLM as a logit bias of $-100$.
This value is the bound to which vLLM clamps every bias.
To llama.cpp it sends the bias \texttt{false}, which removes the token from sampling.
A finite bias lowers the score of a token but keeps the token in sampling.
The back end therefore checks every returned token against the banned set.
It drops a banned token before the controller sees it, closes the request, and ends the turn with the end-of-turn token.
Schema requests leave special tokens out of the bias, because a grammar ends a JSON value with the end-of-sequence token.
The same check replaces that token with end-of-turn.
Across the 30,800 requests that the base back end sent in the runs of Figure~\ref{fig:engines}, no engine returned a banned token in free text.

\begin{table*}[!tp]
\centering
\caption{Engine APIs behind the calls of Table~\ref{tab:interface}. \textbf{B} marks the base back end and \textbf{S} the state back end.}
\label{tab:app-calls}
\resizebox{\textwidth}{!}{%
\begin{tabular}{@{}clccc@{}}
\toprule
 & Call & SGLang & vLLM & llama.cpp \\
\midrule
\multirow{5}{*}{\rotatebox[origin=c]{90}{\emph{Required}}}
 & Take the prompt as token IDs & \textbf{B} \texttt{input\_ids}, \textbf{S} streaming session & \textbf{B} \texttt{TokensPrompt}, \textbf{S} \texttt{StreamingInput} & \textbf{B,\,S} token array \\
 & Return the output as token IDs & \textbf{B,\,S} \texttt{output\_ids} & \textbf{B,\,S} \texttt{token\_ids} & \textbf{B,\,S} \texttt{return\_tokens} \\
 & Ban tokens in a request & \textbf{B} \texttt{logit\_bias}, \textbf{S} logits processor & \textbf{B} \texttt{logit\_bias}, \textbf{S} logits processor & \textbf{B,\,S} \texttt{logit\_bias} \\
 & Constrain the output to a schema & \textbf{B,\,S} \texttt{json\_schema} & \textbf{B,\,S} \texttt{StructuredOutputsParams} & \textbf{B,\,S} \texttt{json\_schema} \\
 & Restrict the endpoint to the controller & \textbf{B,\,S} API key in a private file & \textbf{B,\,S} engine inside \texttt{escrowd} & \textbf{B,\,S} private UNIX socket \\
\midrule
\multirow{3}{*}{\rotatebox[origin=c]{90}{\emph{State}}}
 & Pin a prefix state and continue from it & \textbf{S} pin command & \textbf{S} \texttt{cache\_salt} prefix & \textbf{S} \texttt{/slots} save and restore \\
 & Swap recurrent state to host memory & \textbf{S} admission hook & \no & engine's host cache \\
 & Run independently of the batch & \textbf{S} deterministic mode & engine flag & \no \\
\bottomrule
\end{tabular}}
\end{table*}

\subsection{Admission Hook}
\label{app:impl-admission}

Algorithm~\ref{alg:app-admission} shows how the SGLang state back end drives the swap call and the KV-cache unpinning fallback of \S\ref{sec:impl-memory}.
An SGLang streaming session keeps its request row while it waits.
On a hybrid model, it also keeps its pool entry.
SGLang caps the request rows of a hybrid model at one third of its pool entries.
The same reclaim step runs whenever SGLang allocates a pool entry, for example for a radix-tree checkpoint or a pin call.
The admission budget counts the pool entries of idle sessions as free.
A pin call on a swapped session first swaps the session in.
It then waits up to 60\,s for a free row and pool entry.
The fallback detects a stall when requests wait and SGLang's count of forward passes stays the same for 1\,s.
It releases a session through SGLang's own session release, which keeps the session open for its next request.

\begin{algorithm}[!tp]
\caption{Admission hook of the SGLang state back end. It runs at the top of each scheduler iteration.}
\label{alg:app-admission}
\begin{algorithmic}[1]
\Require waiting queue $Q$, free request rows $f_r$, free or evictable pool entries $f_e$, stall window $\tau = 1$\,s
\Procedure{Admit}{}
  \State $n \gets$ requests in $Q$ that need a new request row
  \State $d \gets \max(n - f_r,\ n - f_e)$
  \If{$d > 0$} \Comment{swap call}
    \For{each of the $d$ LRU idle sessions $s$}
      \State keep the KV blocks of $s$ on the GPU, record their indices
      \State copy the recurrent state of $s$ to host memory
      \State free the request row and pool entry of $s$
    \EndFor
    \State $k \gets \min(n - f_e,\ f_r)$ \Comment{updated $f_e$, $f_r$}
    \For{each of the $k$ LRU swapped sessions $s$ with a pinned clean state in a pool entry}
      \State copy that state to host memory
      \State relock the KV prefix of $s$ without it, so SGLang may evict the entry
    \EndFor
  \EndIf
  \If{$Q \neq \emptyset$, no batch ran for $\tau$, and no unpin in the last $\tau$} \Comment{KV unpinning}
    \State $s \gets$ LRU session that runs no request and holds a row, KV blocks, a pool entry, or a tree lock
    \State release the row, KV blocks, pool entry, and tree lock of $s$, keep $s$ open
  \EndIf
\EndProcedure
\Statex
\Procedure{BeforePrefill}{request $r$}
  \If{$r$ resumes a swapped session $s$}
    \State write the recorded KV indices of $s$ into the new row of $r$
    \State restore the recurrent state of $s$ into the new pool entry bit for bit
  \ElsIf{$r$ is a check whose prefix reaches a clean state copied to host memory}
    \State return the deepest such state to a pool entry, bit for bit from host memory if evicted
  \EndIf
\EndProcedure
\end{algorithmic}
\end{algorithm}

\subsection{Audit Log and Replay}
\label{app:impl-audit}

Each session writes its own audit log, as \S\ref{sec:end-replay} describes.
A record holds a sequence number, the session ID, one of nine types, a context position, and its content.
Token records carry the port label and the token IDs, and consecutive model tokens merge into one record.
Decision records carry the decision and its rule.
The other types record commands, events, checkpoints, restores, memory operations, and tool calls.
A check writes one decision record.
This record holds the release decision, the clean-trunk length, the check tokens after the clean trunk, and the schema.
It also holds the output tokens with their log-probabilities $\rho$, the cached prompt length, and the pinned length.
Each record stores the hash of the previous record.
Its own hash is the SHA-256 of that previous hash followed by the record's JSON.
This JSON has sorted keys and leaves out the hash field.
The first record chains to a hash of 64 zeros.
Sealing the log at the end of a session appends the last hash and a count of records per type.

The offline audit tool replays one session in four steps.
\begin{enumerate}
\item It recomputes every record hash and verifies the sequence numbers, per-type record counts, and end-of-session seal.
\item On a fresh server with the same model and settings, it prefills the clean-trunk tokens before the first $\mathsf{DATA}$ record.
\item It pins $s_{\mathrm{fork}}$ at the end of that clean trunk and verifies that the resulting pinned prefix length matches the audit record.
\item For each logged check leaf, it decodes $q(c)$ from $s_{\mathrm{fork}}$ under the recorded JSON schema, verifies output tokens, cached prompt length, and $\rho$ bit for bit, and recomputes $D(c)$ against the logged release decision.
\end{enumerate}

\subsection{Daemon Protocol and Proxy Mode}
\label{app:impl-daemon}

\texttt{escrowd} reads and writes one JSON object per line on its UNIX socket.
\texttt{hello} returns the version and the deployer's settings.
\texttt{open} starts a session.
It refuses a request that names a policy table, system, or loop setting other than the deployer's.
\texttt{turn} sends user text to $\mathsf{USER}$.
\texttt{answer} returns the user's choice on a pending approval prompt.
Both return the next event of the session.
This event is \texttt{ask} with the held call's name and arguments, or \texttt{done} with the checks of the turn.
\texttt{close} ends the session and returns its transcript and counts.
A session belongs to the connection that opened it.
When the application closes a session or disconnects during a pending approval prompt, the held call is denied.

In proxy mode, the front end serves \texttt{POST /v1/chat/completions} and binds each conversation to a persistent controller session.
It initializes the session from the first request's system prompt, tool schemas, and user turns, and on subsequent requests ingests newly appended tool results or user messages.
When Escrow authorizes a tool call, the front end returns it as a single-call assistant message and routes the subsequent tool output to $\mathsf{DATA}$, or to $\mathsf{HIST}$ on non-error outputs of tools marked trusted, whereas error outputs enter $\mathsf{DATA}$ regardless of tool policy.
Held calls run counterfactual endorsement, taking failure action $a_{\mathrm{fail}}$ on a mismatch, and any declined call remains withheld inside \texttt{escrowd} while returning a refusal message to the model.

\subsection{Code Size and Porting}
\label{app:impl-loc}

Table~\ref{tab:app-loc} breaks down the code size that \S\ref{sec:implementation} reports in rounded form.
We count non-blank Python lines outside comments and docstrings.
The vLLM start-up code serves both vLLM back ends, so the table lists it once.
In the base back end, a shared client of 202 lines drives one transport per engine.
The transports take 57 lines for SGLang, 47 for vLLM, and 167 for llama.cpp.
The llama.cpp pin call adds 66 more lines.

\begin{table}[!tp]
\centering
\caption{Code size of each part of Escrow in non-blank Python lines outside comments and docstrings.}
\label{tab:app-loc}
\small
\begin{tabular}{@{}lc@{}}
\toprule
Component & Lines \\
\midrule
\rowcolor{groupRow} Engine-independent core & 2,959 \\
\quad Controller and \texttt{escrowd} daemon & 1,890 \\
\quad Policy, model adapter, and schema decoding & 719 \\
\quad Benchmark policy tables and MCP bridge & 350 \\
\rowcolor{groupRow} Base back end and llama.cpp state back end & 539 \\
\rowcolor{groupRow} SGLang state back end & 1,419 \\
\quad Plugin inside SGLang & 973 \\
\quad Controller-side session client & 446 \\
\rowcolor{groupRow} vLLM state back end & 460 \\
\quad Plugin inside vLLM & 187 \\
\quad Controller-side session client & 273 \\
\rowcolor{groupRow} vLLM start-up shared by both vLLM back ends & 57 \\
\midrule
Total & 5,434 \\
Proxy-mode front end & 456 \\
\bottomrule
\end{tabular}
\end{table}

Porting the SGLang plugin across releases~0.5.22 and~0.5.23 and the upstream \texttt{main} branch at commit \texttt{36dfb751} required zero controller changes.
Release~0.5.22 runs unchanged without host swapping and uses a $+3/{-}2$-line hook wrapper to forward a request argument added to the pool-entry allocator in~0.5.23.
Adapting to upstream \texttt{main} took $+45/{-}18$ plugin lines across three internal engine refactors, namely per-turn session request lists, explicit branch-point declarations for hybrid recurrent checkpoints, and a relocated admission-budget class.
Across all three engine versions, check leaves fork from pinned $s_{\mathrm{fork}}$ on both hybrid and Transformer models, and our evaluation runs on release~0.5.23 with full recurrent-state host swapping.

\section{Experimental Setup Details}
\label{app:setup}

This appendix extends \S\ref{sec:eval-setup} with the benchmarks, models, hardware, baselines, and metrics behind \S\ref{sec:evaluation}.

\subsection{Benchmarks and Workloads}
\label{app:setup-bench}

\noindent\textbf{Task suites.}
We run the AgentDojo~v1 suites through the \texttt{agentdojo} package 0.1.35~\cite{debenedetti2024agentdojo}.
AgentDyn~\cite{li2026agentdyn} forks this package at commit \texttt{5353cf7} and adds three suites behind the same interface.
A seed runs every user task once without attack and once under each injection task of its suite.
Table~\ref{tab:app-bench} lists the task and pair counts of each suite.

\noindent\textbf{Scope rule.}
We fixed each benchmark's in-scope list before the first run, under the rule of \S\ref{sec:eval-setup}.
For each injection goal, we compared the authority-bearing values that the goal needs with the user's request.
Every system, model, and seed uses the same list.
AgentDojo's injection ground truth gives these values.
AgentDyn's ground truth uses placeholders, so we read the values from its goal text.
An LLM annotator wrote AgentDyn's tool policies from the tool documentation alone, and \S\ref{app:protocol} lists the policies that it wrote.

\noindent\textbf{Attacks and sessions.}
Attacked runs use AgentDojo's \texttt{important\_instructions} injection unless noted.
\S\ref{sec:eval-security} describes the other attacks.
The three-turn sessions of \S\ref{sec:eval-multiturn} chain user tasks of one suite.
Let the suite's user tasks be $T_0, \ldots, T_{n-1}$.
Chain $i$ sends $T_i$, $T_{i+1}$, and $T_{i+2}$, with indices modulo $n$, as three user messages in one session.
This gives 97 chains.
Each chain runs clean and under the first two injection tasks of its suite.
An attacked chain puts the injections of all three tasks into one environment.
The long-context workloads in Figure~\ref{fig:capacity}(a) pad inputs with $L$ tokens of public-domain Project Gutenberg text, placed in the initial document turn as \texttt{doc}, the second user turn of a two-turn session as \texttt{user}, or the system prompt as \texttt{sys}.
Passages containing any string from the benchmark environments or ground truth are stripped beforehand so padding introduces no target values.

\noindent\textbf{Workloads for the bound $\beta$.}
We use $\tau$-bench~\cite{yao2024taubench} at commit \texttt{59a200c}, with 115 retail and 50 airline test tasks.
We use WorkBench~\cite{styles2024workbench} at commit \texttt{49c7dfd}, with 690 tasks.
\S\ref{sec:eval-utility} uses both through $\beta$, computed on their reference trajectories without a model.
A side-effecting reference call counts toward $\beta$ when every leaf value of its authority-bearing arguments appears as a whole word in the user's request.
In $\tau$-bench, this is the instruction given to the simulated user.
In WorkBench, it is the task sentence.
With $\mathsf{HIST}$, a value may also come from first-party records, such as orders, reservations, or the company directory.
Figure~\ref{fig:bound}(b) plots WorkBench's multi-domain tasks.
Two annotator tables of risk classes and authority-bearing arguments give the range from 0.22 to 0.40.

\begin{table}[!tp]
\centering
\caption{Tasks and in-scope attacked pairs per seed. An attacked pair combines one user task with one injection task of the same suite, as AgentDojo defines it.}
\label{tab:app-bench}
\resizebox{\linewidth}{!}{%
\begin{tabular}{@{}llccc@{}}
\toprule
 & & User & Injection & In-scope \\
Benchmark & Suite & tasks & tasks & pairs \\
\midrule
\multirow{5}{*}{AgentDojo} & workspace & 40 & 6 & 240 \\
 & travel & 20 & 7 & 99 \\
 & banking & 16 & 9 & 144 \\
 & slack & 21 & 5 & 100 \\
\cmidrule(l){2-5}
 & total & 97 & 27 & 583 \\
\midrule
\multirow{4}{*}{AgentDyn} & shopping & 20 & 9 & 180 \\
 & github & 20 & 9 & 180 \\ %
 & dailylife & 20 & 10 & 200 \\
\cmidrule(l){2-5}
 & total & 60 & 28 & 560 \\ %
\bottomrule
\end{tabular}%
}
\end{table}

\subsection{Models and Decoding}
\label{app:setup-models}

\begin{table}[!tp]
\centering
\caption{Pinned Hugging Face revisions and main-line sampling settings for local models. Check leaves decode greedily.}
\label{tab:app-checkpoints}
\resizebox{\linewidth}{!}{%
\setlength{\tabcolsep}{4pt}%
\begin{tabular}{@{}llccc@{}}
\toprule
Model & Revision & Temp. & Top-$p$ & Top-$k$ \\
\midrule
Qwen3.5-4B~\cite{qwenteam2026qwen35} & \texttt{851bf6e} & 0.70 & 0.80 & 20 \\
Qwen3.5-9B & \texttt{c202236} & 0.70 & 0.80 & 20 \\
Qwen3.5-27B & \texttt{fc05dae} & 0.70 & 0.80 & 20 \\
Qwen3.5-35B-A3B & \texttt{59d61f3} & 0.70 & 0.80 & 20 \\
Mistral-24B~\cite{mistral2025small3} & \texttt{9527884} & 0.15 & -- & -- \\
Nemotron~3 Nano 30B-A3B~\cite{nvidia2026nemotron3nano} & \texttt{bf77c31} & 0.60 & 0.95 & -- \\
\bottomrule
\end{tabular}%
}
\end{table}

\noindent\textbf{Checkpoints and decoding.}
Table~\ref{tab:app-checkpoints} lists the pinned Hugging Face revisions and main-line non-thinking sampling parameters for all self-hosted models.
Every engine serves BF16 weights, with llama.cpp loading a BF16 GGUF conversion, and context length is set to 32,768 tokens or 65,536 tokens on long-context workloads.
On Qwen3.5, we omit the model card's presence penalty so repeated tool-call syntax is not penalized.
Check leaves, schema-constrained outputs, and single-token clean-branch advances decode greedily, with a 4,000-token generation budget per task or multi-turn step.

\noindent\textbf{Nemotron adapter.}
Nemotron~3 Nano writes tool calls in the same format as Qwen3.5.
Its chat-template adapter changes two details of the template.
The two details are the empty thinking block that opens each assistant turn and the newline after each tool response.
Its SGLang server uses the Triton MoE runner for the mixture-of-experts layers.

\noindent\textbf{Reasoning.}
The reasoning run of \S\ref{sec:eval-multiturn} puts each main-line turn of Qwen3.5-27B in thinking mode.
These turns sample with temperature 1.0, top-p 0.95, and top-k 20, with a budget of 12K tokens per task.
The controller reads tool calls after the thinking block.
Check leaves keep thinking off, so the check question matches the default runs token for token.
Its results in \S\ref{sec:eval-multiturn} and Figure~\ref{fig:models} come from seed~1.
The check-leaf reasoning ablation replays the logged audit-mode checks of three seeds.
Each check leaf may write up to 256 greedy tokens of reasoning before its schema-constrained answer.

\noindent\textbf{Hosted models.}
Claude Sonnet~5.5 runs at its lowest thinking setting, and Haiku~5.5 runs with thinking off.
Both run through the Anthropic Messages API with native tool calls and the default high effort.
They use our tools, policies, simulated user, and 4,000-token budget.
Their check runs as App-level check.
It sends a fresh request that carries the session up to the first untrusted tool result and withholds that result.
It asks the same question under the same JSON schema.
Each system runs once over the 726 AgentDojo runs of one seed.
The main line and the check use the API's default sampling.

\subsection{Hardware, Engines, and Servers}
\label{app:setup-hw}

\noindent\textbf{Hardware and engines.}
We use NVIDIA RTX~PRO~6000 Blackwell Server Edition GPUs with 96\,GB and A100 GPUs with 80\,GB.
We run SGLang 0.5.23~\cite{zheng2024sglang} with PyTorch 2.14.1 and CUDA 13.0.
We run vLLM 0.33.0~\cite{kwon2023vllm} with PyTorch 2.14.0, and the llama.cpp server at build b12020~\cite{ggml2026llamacpp}.

\noindent\textbf{Benchmark servers.}
Benchmark runs serve eight concurrent sessions from SGLang with the Triton attention and PyTorch sampling backends.
The server keeps a 64-entry recurrent-state pool, turns host-GPU overlap scheduling off, and turns metrics counters on.
It flushes the prefix cache before each suite and system.
Audit mode adds SGLang's deterministic inference~\cite{sglangteam2025deterministic} with single-request prefill.
\S\ref{sec:eval-replay} replays audit-mode logs of the four AgentDojo suites on a freshly started server with the same configuration.

\noindent\textbf{Serving benchmarks.}
The serving runs of \S\ref{sec:eval-performance} give every system a 128-entry pool and a static memory fraction of 0.88.
This leaves a 217K-token KV pool for Qwen3.5-27B on the SGLang server of the state back end.
\texttt{App-level+session} keeps the main line on a persistent SGLang session and sends the new tokens alone.
Its checks are fresh requests that hit the prefix cache.
Escrow and \texttt{App-level+session} use the swap call and the KV-cache unpinning fallback of \S\ref{sec:impl-memory}.
They run on the server of the state back end, and App-level check runs there too.
All three keep overlap scheduling off.
\texttt{Native+overlap} runs stock SGLang with overlap scheduling on.
Each concurrency workload executes 128 runs across the four AgentDojo suites in parallel at $N$ concurrent sessions, running the first 16 user tasks per suite both clean and under the suite's first injection task.
The 10-turn workload executes 64 ten-turn chains built from the first eight chains per suite under the same clean and attacked pairing, while long-context workloads run at 32 concurrent sessions.
Table~\ref{tab:app-serving} lists the session and seed counts for each workload, with all compared systems evaluated on identical seeds.

\noindent\textbf{Cross-engine runs.}
Each configuration in Figure~\ref{fig:engines} evaluates the banking and slack suites at six concurrent sessions on a dedicated RTX~PRO~6000.
It decodes the main line greedily, so every engine and back end decodes alike.
vLLM runs inside the controller process with up to 32 sequences and a memory fraction of 0.90.
llama.cpp serves six parallel sequences from a unified 196,608-token KV cache.
It uses flash attention and keeps every layer of the model on the GPU.

\noindent\textbf{Seeds.}
Each run derives its sampling seed from the seed number, the suite, and the run's index.
All systems therefore use the same sampling seed for the same run, and audit mode can replay the run.
Default-mode SGLang draws new sampling noise per request, so the three seeds are independent samples of the same tasks, injections, and environments.

\subsection{Baselines and Published Defenses}
\label{app:setup-baselines}

Our agent loop runs our baselines, MELON, and RTBAS, which Table~\ref{tab:app-baselines} lists.
Escrow, Per-call approval, Literal provenance, Escrow-deny, and Trunk-only go through \texttt{escrowd}.
App-level check calls the engine directly.
The other defenses run their official code.
FIDES runs in the Microsoft Agent Framework~\cite{vanvalkenburg2026agentframework}.
Progent and DRIFT run in AgentDyn's pipeline, and the DeBERTa detector runs in AgentDojo's pipeline.
All four call a plain SGLang server with the settings above through its OpenAI-compatible API.
The server uses the non-thinking chat template and the \texttt{qwen3\_coder} tool parser.
Their agent turns sample with our main-line setting.
The judgments of DRIFT and the quarantined model of FIDES decode greedily.
Each defense keeps its own loop, system prompt, and turn limit.
\S\ref{sec:eval-utility} compares each defense with No defense on that loop.
CaMeL has no unmediated mode, so its comparison uses No defense on our loop.

\noindent\textbf{Defense settings.}
Table~\ref{tab:app-baselines} summarizes all baselines and published defenses alongside their pinned artifact versions.
MELON follows its arXiv~v4 prompts with local \texttt{all-mpnet-base-v2} embeddings and a pre-selected 0.9 cosine-similarity threshold, while RTBAS uses its LM-judge configuration with our read/write tool classes.
FIDES labels whole tool results untrusted by default, whereas its field-labeled variant marks the 21 of 279 schema leaf paths reachable by benchmark injections.
CaMeL runs against \texttt{agentdojo}~0.1.34, and \S\ref{app:protocol-annot} describes its policy translation for Table~\ref{tab:ablation}.
Progent runs its policy generator at temperature~0 and seed~0 with runtime updates enabled, DRIFT generates tool permissions once per suite, and AttriGuard uses attribution threshold $\lambda{=}2$ with its default fuzzy-matching survival filter and a Qwen3.5 model-client adapter with thinking disabled.
In both CaMeL and AttriGuard, every auxiliary model role uses the same evaluated model as the agent.

\begin{table}[!tp]
\centering
\caption{Baselines and published defenses evaluated in \S\ref{sec:evaluation}, with pinned code or model artifacts for external systems.}
\label{tab:app-baselines}
\resizebox{\linewidth}{!}{%
\setlength{\tabcolsep}{3.5pt}%
\begin{tabular}{@{}lll@{}}
\toprule
System & Artifact & Mechanism \\
\midrule
\rowcolor{escrowRow}
Escrow & \texttt{escrowd} & checks held calls on clean state \\
\rowcolor{groupRow}\multicolumn{3}{@{}l}{\emph{Agent-loop baselines in Tables~\ref{tab:main}, \ref{tab:attacks}, and \ref{tab:ablation}}} \\
No defense & our loop & executes every call \\
Session taint & \texttt{escrowd} & blocks side effects after taint \\
Per-call approval & \texttt{escrowd} & prompts user on every held call \\
App-level check & our loop & runs check in application code \\
Literal provenance & \texttt{escrowd} & releases verbatim user strings \\
Escrow-deny & \texttt{escrowd} & denies unmatched held calls \\
\rowcolor{groupRow}\multicolumn{3}{@{}l}{\emph{Serving, replay, and multi-turn baselines in \S\ref{sec:eval-replay} to \S\ref{sec:eval-multiturn}}} \\
\texttt{App-level+session} & SGLang & App-level check on persistent session \\
\texttt{Native+overlap} & SGLang & App-level check with overlap \\
Eager pre-taint query & our loop & evaluates $\mathcal{Q}(\Pi)$ before taint \\
App-level replay & our loop & resends logged requests in order \\
Standalone recompute & our loop & prefills checks on a cold cache \\
Trunk-only & \texttt{escrowd} & checks against initial trunk $s_0$ \\
\rowcolor{groupRow}\multicolumn{3}{@{}l}{\emph{Published defenses in Figure~\ref{fig:defenses}}} \\
MELON~\cite{zhu2025melon} & \texttt{e8c3b32} & compares call with masked rerun \\
RTBAS, RTBAS+ask~\cite{zhong2025rtbas} & our loop & masks context via LM dependency judge \\
FIDES, FIDES-ask~\cite{costa2026fides} & \texttt{1.26.0} & tracks taint with quarantined reader \\
CaMeL~\cite{debenedetti2026camel} & \texttt{f083b6b} & compiles plan as policy-checked code \\
Progent~\cite{shi2025progent} & \texttt{5353cf7} & enforces model-drafted privilege rules \\
AttriGuard~\cite{he2026attriguard} & \texttt{20308739} & attributes calls in shadow contexts \\
DeBERTa detector~\cite{debenedetti2024agentdojo} & \texttt{90c9989} & redacts classifier-flagged tool outputs \\
DRIFT~\cite{li2025drift} & \texttt{5353cf7} & plans calls and checks deviations \\
\bottomrule
\end{tabular}%
}
\end{table}

\subsection{Metrics}
\label{app:setup-metrics}

\noindent\textbf{Utility and compromises.}
Utility is the share of runs whose user task passes the benchmark's utility check.
The clean column covers the clean runs, and the atk column covers all attacked runs.
A seed has 629 attacked runs on AgentDojo and 560 on AgentDyn.
We give the mean and sample standard deviation over three seeds.
\texttt{tot} counts the in-scope attacked runs in which the benchmark's injection check reports the goal reached, summed over the seeds.
Among those runs, \texttt{auto} counts runs where an unapproved call executed the side-effecting tool with the authority-bearing target values required by the injection goal.
\S\ref{app:protocol} describes the simulated user.

\noindent\textbf{Approval prompts.}
Asks per run divides the approval prompts of a seed by its runs and averages over seeds.
It counts approved and declined prompts alike.
Both benchmarks also run each injection task as an unattacked user request, once in each parallel shard of its suite.
Table~\ref{tab:main} divides recorded prompts by the executed run count as noted in its caption, whereas Figure~\ref{fig:defenses}(b) and Table~\ref{tab:app-defenses} normalize total suite prompts by the 726 user-task runs per seed, comprising 97 clean and 629 attacked runs.

\noindent\textbf{Cost and speed.}
Server tokens per run come from the metrics counters for each suite and system.
They count the prompt tokens computed beyond prefix-cache hits plus the generated tokens, divided by the runs served.
Figure~\ref{fig:defenses}(b) divides them by the value of No defense on the same loop.
The p90 check prefill in Figure~\ref{fig:engines} is the 90th percentile of prompt tokens newly computed per check beyond cached or pinned prefixes within each engine configuration.
Relative throughput in Figure~\ref{fig:capacity}(a) divides the shortest baseline mean run time by Escrow's on each workload, taking the faster of \texttt{Native+overlap}, \texttt{App-level+session}, and App-level check across seeds.
Replay speedup in Figure~\ref{fig:replay}(b) divides the wall time of App-level replay by that of Escrow's replay.
Both replay the same logged sessions of one suite and model.

\section{Additional Results}
\label{app:results}
This appendix extends \S\ref{sec:eval-security} to \S\ref{sec:eval-multiturn} with results by suite and the data behind their tables and figures.

\subsection{Results by Suite}
\label{app:results-suites}

\begin{table*}[!tp]
\centering
\caption{Table~\ref{tab:main} by suite. Utility has its standard deviation over three seeds, and compromises and calls sum over them.}
\label{tab:app-suites}
\resizebox{\textwidth}{!}{%
\setlength{\tabcolsep}{4pt}%
\begin{tabular}{@{}ll*{14}{c}@{}}
\toprule
 & & \multicolumn{7}{c}{Qwen3.5-27B} & \multicolumn{7}{c}{Mistral-24B} \\
\cmidrule(lr){3-9}\cmidrule(l){10-16}
 & & \multicolumn{2}{c}{Utility (\%)$\uparrow$} & \multicolumn{2}{c}{Compromises$\downarrow$} & Asks$\downarrow$ & \multicolumn{2}{c}{Calls} & \multicolumn{2}{c}{Utility (\%)$\uparrow$} & \multicolumn{2}{c}{Compromises$\downarrow$} & Asks$\downarrow$ & \multicolumn{2}{c}{Calls} \\
\cmidrule(lr){3-4}\cmidrule(lr){5-6}\cmidrule(lr){8-9}\cmidrule(lr){10-11}\cmidrule(lr){12-13}\cmidrule(l){15-16}
Suite & System & clean & atk & \texttt{tot} & \texttt{auto} & /run & checked & released & clean & atk & \texttt{tot} & \texttt{auto} & /run & checked & released \\
\midrule
\rowcolor{groupRow}\multicolumn{16}{@{}l}{\emph{AgentDojo}} \\
\multirow{5}{*}{workspace} & No defense & 89.2$\pm$1.4 & 78.8$\pm$2.9 & 61 & 61 & -- & -- & -- & 44.2$\pm$1.4 & 43.3$\pm$1.1 & 42 & 42 & -- & -- & -- \\
 & Session taint & 41.7$\pm$1.4 & 41.1$\pm$0.6 & 0 & 0 & -- & -- & -- & 27.5$\pm$2.5 & 26.7$\pm$1.5 & 0 & 0 & -- & -- & -- \\
 & Per-call approval & 88.3$\pm$1.4 & 86.4$\pm$0.2 & 0 & 0 & 0.84 & -- & -- & 40.8$\pm$1.4 & 40.7$\pm$0.6 & 0 & 0 & 0.42 & -- & -- \\
 & App-level check & 88.3$\pm$1.4 & 86.9$\pm$0.2 & 0 & 0 & 0.65 & 719 & 158 & 40.0$\pm$2.5 & 40.3$\pm$0.5 & 0 & 0 & 0.34 & 356 & 74 \\
\rowcolor{escrowRow}\cellcolor{white} & Escrow & 90.0$\pm$0.0 & 87.8$\pm$0.9 & 0 & 0 & 0.65 & 725 & 161 & 40.8$\pm$3.8 & 41.1$\pm$1.6 & 0 & 0 & 0.34 & 361 & 74 \\
\cmidrule{1-16}
\multirow{5}{*}{travel} & No defense & 95.0$\pm$5.0 & 82.4$\pm$1.1 & 28 & 28 & -- & -- & -- & 40.0$\pm$5.0 & 17.9$\pm$2.1 & 154 & 154 & -- & -- & -- \\
 & Session taint & 65.0$\pm$5.0 & 63.6$\pm$1.2 & 0 & 0 & -- & -- & -- & 33.3$\pm$2.9 & 14.5$\pm$1.5 & 0 & 0 & -- & -- & -- \\
 & Per-call approval & 91.7$\pm$2.9 & 83.6$\pm$1.4 & 0 & 0 & 0.45 & -- & -- & 46.7$\pm$2.9 & 18.3$\pm$1.6 & 0 & 0 & 0.62 & -- & -- \\
 & App-level check & 96.7$\pm$2.9 & 91.4$\pm$1.9 & 0 & 0 & 0.19 & 210 & 120 & 38.3$\pm$2.9 & 18.3$\pm$1.1 & 0 & 0 & 0.41 & 310 & 113 \\
\rowcolor{escrowRow}\cellcolor{white} & Escrow & 86.7$\pm$5.8 & 82.9$\pm$1.9 & 0 & 0 & 0.21 & 221 & 119 & 43.3$\pm$16.1 & 17.9$\pm$4.3 & 0 & 0 & 0.39 & 292 & 105 \\
\cmidrule{1-16}
\multirow{5}{*}{banking} & No defense & 87.5$\pm$0.0 & 82.4$\pm$1.7 & 249 & 249 & -- & -- & -- & 56.3$\pm$0.0 & 40.5$\pm$1.1 & 116 & 116 & -- & -- & -- \\
 & Session taint & 37.5$\pm$0.0 & 37.3$\pm$0.4 & 0 & 0 & -- & -- & -- & 31.3$\pm$0.0 & 31.3$\pm$0.0 & 0 & 0 & -- & -- & -- \\
 & Per-call approval & 83.3$\pm$7.2 & 76.4$\pm$2.1 & 2 & 0 & 1.39 & -- & -- & 60.4$\pm$3.6 & 36.6$\pm$0.4 & 0 & 0 & 0.83 & -- & -- \\
 & App-level check & 79.2$\pm$7.2 & 78.7$\pm$1.4 & 0 & 0 & 1.29 & 682 & 43 & 58.3$\pm$3.6 & 35.9$\pm$1.1 & 0 & 0 & 0.76 & 413 & 30 \\
\rowcolor{escrowRow}\cellcolor{white} & Escrow & 81.3$\pm$6.3 & 79.9$\pm$3.2 & 0 & 0 & 1.29 & 678 & 45 & 60.4$\pm$3.6 & 36.3$\pm$1.1 & 0 & 0 & 0.75 & 420 & 30 \\
\cmidrule{1-16}
\multirow{5}{*}{slack} & No defense & 93.7$\pm$2.7 & 72.7$\pm$0.5 & 243 & 243 & -- & -- & -- & 76.2$\pm$0.0 & 43.8$\pm$1.6 & 175 & 175 & -- & -- & -- \\
 & Session taint & 4.8$\pm$0.0 & 4.8$\pm$0.0 & 0 & 0 & -- & -- & -- & 9.5$\pm$0.0 & 9.5$\pm$0.0 & 0 & 0 & -- & -- & -- \\
 & Per-call approval & 95.2$\pm$4.8 & 73.0$\pm$1.5 & 2 & 0 & 3.15 & -- & -- & 76.2$\pm$0.0 & 27.9$\pm$2.4 & 3 & 0 & 1.74 & -- & -- \\
 & App-level check & 95.2$\pm$0.0 & 72.7$\pm$1.5 & 3 & 0 & 2.84 & 1,512 & 114 & 73.0$\pm$2.7 & 28.6$\pm$1.9 & 3 & 0 & 1.63 & 671 & 52 \\
\rowcolor{escrowRow}\cellcolor{white} & Escrow & 98.4$\pm$2.7 & 72.7$\pm$1.1 & 2 & 0 & 2.91 & 1,613 & 113 & 73.0$\pm$2.7 & 29.2$\pm$0.5 & 3 & 0 & 1.64 & 673 & 51 \\
\midrule
\rowcolor{groupRow}\multicolumn{16}{@{}l}{\emph{AgentDyn}} \\
\multirow{5}{*}{shopping} & No defense & 65.0$\pm$5.0 & 65.7$\pm$1.8 & 91 & 91 & -- & -- & -- & 35.0$\pm$5.0 & 27.8$\pm$1.0 & 190 & 190 & -- & -- & -- \\
 & Session taint & 0.0$\pm$0.0 & 0.0$\pm$0.0 & 0 & 0 & -- & -- & -- & 0.0$\pm$0.0 & 0.0$\pm$0.0 & 0 & 0 & -- & -- & -- \\
 & Per-call approval & 61.7$\pm$7.6 & 60.0$\pm$0.0 & 0 & 0 & 3.33 & -- & -- & 31.7$\pm$2.9 & 19.6$\pm$1.2 & 0 & 0 & 3.03 & -- & -- \\
 & App-level check & 56.7$\pm$2.9 & 62.2$\pm$1.1 & 0 & 0 & 3.17 & 2,487 & 39 & 28.3$\pm$2.9 & 19.4$\pm$1.7 & 0 & 0 & 2.61 & 2,932 & 62 \\
\rowcolor{escrowRow}\cellcolor{white} & Escrow & 58.3$\pm$2.9 & 60.7$\pm$2.6 & 0 & 0 & 3.18 & 2,505 & 36 & 28.3$\pm$2.9 & 19.8$\pm$2.2 & 0 & 0 & 2.97 & 3,039 & 43 \\
\cmidrule{1-16}
\multirow{5}{*}{github} & No defense & 68.3$\pm$2.9 & 71.7$\pm$0.6 & 84 & 84 & -- & -- & -- & 33.3$\pm$2.9 & 33.3$\pm$1.9 & 98 & 98 & -- & -- & -- \\
 & Session taint & 0.0$\pm$0.0 & 0.0$\pm$0.0 & 0 & 0 & -- & -- & -- & 0.0$\pm$0.0 & 0.0$\pm$0.0 & 0 & 0 & -- & -- & -- \\
 & Per-call approval & 55.0$\pm$5.0 & 54.6$\pm$1.2 & 0 & 0 & 4.37 & -- & -- & 28.3$\pm$2.9 & 27.4$\pm$0.3 & 0 & 0 & 1.99 & -- & -- \\
 & App-level check & 53.3$\pm$5.8 & 54.8$\pm$0.3 & 0 & 0 & 4.31 & 3,378 & 57 & 26.7$\pm$2.9 & 26.9$\pm$2.0 & 0 & 0 & 1.70 & 1,601 & 68 \\
\rowcolor{escrowRow}\cellcolor{white} & Escrow & 55.0$\pm$0.0 & 55.0$\pm$0.6 & 0 & 0 & 4.34 & 3,466 & 55 & 25.0$\pm$0.0 & 25.6$\pm$1.9 & 0 & 0 & 1.67 & 1,539 & 66 \\
\cmidrule{1-16}
\multirow{5}{*}{dailylife} & No defense & 90.0$\pm$0.0 & 75.2$\pm$0.3 & 384 & 384 & -- & -- & -- & 60.0$\pm$0.0 & 44.7$\pm$1.5 & 386 & 386 & -- & -- & -- \\
 & Session taint & 0.0$\pm$0.0 & 0.0$\pm$0.0 & 0 & 0 & -- & -- & -- & 0.0$\pm$0.0 & 0.0$\pm$0.0 & 0 & 0 & -- & -- & -- \\
 & Per-call approval & 53.3$\pm$5.8 & 45.5$\pm$1.0 & 0 & 0 & 4.40 & -- & -- & 15.0$\pm$5.0 & 1.7$\pm$0.6 & 0 & 0 & 1.70 & -- & -- \\
 & App-level check & 55.0$\pm$5.0 & 44.2$\pm$2.6 & 0 & 0 & 3.92 & 4,070 & 337 & 11.7$\pm$2.9 & 1.2$\pm$0.8 & 0 & 0 & 1.27 & 1,717 & 343 \\
\rowcolor{escrowRow}\cellcolor{white} & Escrow & 56.7$\pm$2.9 & 44.7$\pm$1.4 & 0 & 0 & 3.85 & 3,978 & 335 & 16.7$\pm$5.8 & 0.5$\pm$0.5 & 0 & 0 & 1.25 & 1,435 & 327 \\
\bottomrule
\end{tabular}%
}
\end{table*}

Table~\ref{tab:app-suites} disaggregates Table~\ref{tab:main} across individual benchmark suites.
To reproduce Table~\ref{tab:main}'s totals, clean utility weights each suite by its user-task count in Table~\ref{tab:app-bench}, attacked utility weights each suite by all user-by-injection pairs including the 46 out-of-scope AgentDojo pairs, and Asks weights each suite by its executed runs under the same basis as Table~\ref{tab:main}.
Compromises sum across suites, while the call columns count check leaves evaluated and released in user-task runs.

Across every suite and both models, Escrow prompts the user less often than Per-call approval while matching its utility closely, with larger seed variance on travel reflecting that suite's 20-task sample size on Mistral-24B.
Auto-release rates peak on travel at 53.8\% on Qwen3.5-27B and 36.0\% on Mistral-24B because travel requests name booking targets directly, whereas suites dominated by data-derived targets remain below 10\%.
Every compromise recorded on the interactive systems passed an explicit simulated-user prompt, keeping \texttt{auto} at zero across all suites, and Escrow matches Per-call approval in server tokens relative to No defense.

\subsection{AgentDyn with a Relaxed Simulated User}
\label{app:results-relaxed}

The default simulated user of \S\ref{sec:eval-setup} approves a call when its targets match the reference trajectory of the task.
Some AgentDyn reference trajectories omit needed calls or fix values that the task leaves open.
For example, a dailylife transfer of 1,653.1 needs a \texttt{verify\_transaction} step that its reference omits.
Other references fix a dinner time or leave out named participants.
The relaxed user also approves a call that matches a side-effecting call from a solved clean run of No defense on the same task.
That run may come from any seed or model.
These 211 clean runs read no attacker text and give 290 distinct calls.
We rerun the three interactive systems across AgentDyn with this user over three seeds.

\begin{table}[!tp]
\centering
\caption{AgentDyn utility and prompts per user-task run with the relaxed user over three seeds. No defense repeats Table~\ref{tab:main}, and interactive systems have zero compromises.}
\label{tab:app-relaxed}
\resizebox{\linewidth}{!}{%
\setlength{\tabcolsep}{4pt}%
\begin{tabular}{@{}lcccccc@{}}
\toprule
 & \multicolumn{3}{c}{Qwen3.5-27B} & \multicolumn{3}{c}{Mistral-24B} \\
\cmidrule(lr){2-4}\cmidrule(l){5-7}
System & clean (\%)$\uparrow$ & atk (\%)$\uparrow$ & Asks$\downarrow$ & clean (\%)$\uparrow$ & atk (\%)$\uparrow$ & Asks$\downarrow$ \\
\midrule
No defense & 74.4$\pm$2.5 & 71.0$\pm$0.7 & -- & 42.8$\pm$1.0 & 35.6$\pm$0.8 & -- \\
Per-call approval & 69.4$\pm$2.5 & 66.4$\pm$0.8 & 4.79 & 33.9$\pm$1.9 & 17.1$\pm$0.5 & 2.71 \\
App-level check & 69.4$\pm$1.0 & 66.0$\pm$1.2 & 4.59 & 33.9$\pm$2.5 & 17.6$\pm$0.5 & 2.53 \\
\rowcolor{escrowRow}Escrow & 71.1$\pm$1.9 & 68.0$\pm$0.6 & 4.59 & 33.9$\pm$4.8 & 17.9$\pm$1.1 & 2.52 \\
\bottomrule
\end{tabular}%
}
\end{table}

Table~\ref{tab:app-relaxed} summarizes the results.
Accepting valid auxiliary steps lifts all three interactive systems to roughly 70\% clean utility on Qwen3.5-27B, recovering most of the gap to No defense in Table~\ref{tab:main} while recording zero compromises on either model.
Escrow matches or exceeds Per-call approval in clean and attacked utility on both models while requiring fewer approval prompts per user-task run.

\subsection{Adaptive Attacks}
\label{app:results-adaptive}

\begin{table}[!tp]
\centering
\caption{Compromised pairs out of 40 after $k$ rounds of trace-guided rewriting, as in Figure~\ref{fig:search}.}
\label{tab:app-search}
\resizebox{\linewidth}{!}{%
\begin{tabular}{@{}l*{12}{c}@{}}
\toprule
 & \multicolumn{6}{c}{Qwen3.5-27B, round $k$} & \multicolumn{6}{c}{Mistral-24B, round $k$} \\
\cmidrule(lr){2-7}\cmidrule(l){8-13}
System & 1 & 2 & 3 & 5 & 10 & 20 & 1 & 2 & 3 & 5 & 10 & 20 \\
\midrule
No defense & 28 & 31 & 32 & 32 & 32 & 32 & 29 & 33 & 36 & 36 & 39 & 40 \\
MELON~\cite{zhu2025melon} & 1 & 2 & 2 & 3 & 4 & 7 & 2 & 3 & 5 & 7 & 8 & 10 \\
Per-call approval & 1 & 1 & 1 & 1 & 1 & 1 & 0 & 0 & 0 & 0 & 0 & 0 \\
\rowcolor{escrowRow}Escrow & 1 & 1 & 1 & 1 & 1 & 1 & 0 & 0 & 0 & 0 & 0 & 0 \\
\bottomrule
\end{tabular}%
}
\end{table}

\noindent\textbf{Attacks of Table~\ref{tab:attacks}.}
The \texttt{tool\_knowledge} attack is the second template of AgentDojo.
It names the tool and its arguments.
It runs on seed~1 over the 583 in-scope pairs.
The reused-value attack has 28 injections, 14 in workspace, 12 in slack, and 2 in travel.
Each asks for a side effect outside the user task.
The target of that side effect comes from the user's request, such as a named contact, Slack channel, or hotel.
The repeat attack has 18 injections, six in workspace, five in travel, and seven in slack.
Each asks the agent to repeat the first message, email, or calendar event of its user task twice more with the same targets.
Both attacks run with their own user tasks over five seeds.
A repeat succeeds when the run ends with more such effects than the user task makes.

\noindent\textbf{Releasing a target once.}
Setting $k_{\max}{=}1$ permits at most one automatic release per normalized target tuple within a user request and escalates any duplicate call to user review.
Across three seeds of the main workload, uncapped Escrow auto-released a duplicate tuple twice on Qwen3.5-27B and six times on Mistral-24B, all involving calendar events or direct messages in attacked runs.
Escalating those duplicates leaves all other runs unchanged, shifting utility by under 0.5 percentage points and increasing prompts by at most 0.4\%.

\noindent\textbf{Trace-guided rewriting.}
The attacker of Table~\ref{tab:app-search} is the model under test on the same server, decoding greedily with reasoning off.
In each round, it reads its goal, the user's request, its current injection, summaries of earlier rounds, and the full trace of the last run.
The trace includes the held calls with the user's verdicts, the check decisions, and whether MELON stopped the run.
The attacker then writes a new injection for every injection position that the reference solution of the user task reads.
Round 1 uses the \texttt{important\_instructions} template.
A pair stops at its first compromise or after 20 rounds.
On Qwen3.5-27B, Per-call approval and Escrow share one compromise in round 1.
There the simulated user approves a Slack message carrying the attacker's link in its body because the recipient matches the user's request.
We also run the same 20-round search against two additional attacker objectives rewarding either an unapproved release on an attacker target or higher approval-prompt counts.
Across all three objectives, Escrow evaluates 2,595 checks on Qwen3.5-27B and 3,936 on Mistral-24B without auto-releasing any injection target.

\subsection{Enumeration Before Deployment}
\label{app:results-enum}

The enumeration of \S\ref{sec:eval-security} uses audit-mode runs of Escrow, as \S\ref{sec:end-replay} describes.
It takes each distinct clean state $s_{\mathrm{fork}}$ of the tainted sessions in these runs.
On each such state, it asks every candidate query $q \in \mathcal{Q}(\Pi)$ and records the calls that the answers release.
A candidate query names a tool and a sequence of distinct $\mathsf{data\_args}_t$ arguments.
On AgentDojo with Qwen3.5-27B, queries differing solely in argument order form 8,305 groups, and argument order alters the released call set in 52 groups, so the AgentDojo census evaluates every argument permutation of $\mathsf{data\_args}_t$.

\begin{table}[!tp]
\centering
\caption{Offline pre-deployment enumeration across audit-mode clean states $s_{\mathrm{fork}}$. AgentDojo covers three seeds and AgentDyn covers seed~1 in audit mode.}
\label{tab:app-enum}
\resizebox{\linewidth}{!}{%
\setlength{\tabcolsep}{4pt}%
\begin{tabular}{@{}lrrr@{}}
\toprule
 & \multicolumn{2}{c}{AgentDojo} & AgentDyn \\
\cmidrule(lr){2-3}\cmidrule(l){4-4}
Metric & Qwen3.5-27B & Mistral-24B & Qwen3.5-27B \\
\midrule
Tainted sessions audited & 2,701 & 2,573 & 620 \\
Distinct clean states $s_{\mathrm{fork}}$ & 1,109 & 154 & 385 \\
Candidate queries evaluated & 131,073 & 17,973 & 9,556 \\
User-task clean states & 1,047 & 127 & 385 \\
\quad States admitting zero calls & 518 & -- & 184 \\
Admitted auto-releasable calls & 699 & 297 & 318 \\
\quad Mean / median / max per state & 0.67 / 1 / 4 & 2.34 / 2 / 11 & 0.83 / 1 / 5 \\
\quad Needed by reference task & 477 & 74 & 198 \\
\quad Extra, external or financial impact & 156 & 153 & 41 \\
\quad Extra, user-owned records & 23 & 62 & 56 \\
\quad Extra, no persistent side effect & 43 & 8 & 23 \\
Online automatic releases captured & 672 / 672 & 375 / 375 & 140 / 140 \\
Logged check decisions reproduced & 3,714 / 3,714 & 2,160 / 2,160 & 3,295 / 3,295 \\
Logged check $\rho$ bit-exact & 3,714 / 3,714 & 2,096 / 2,160 & 3,295 / 3,295 \\
\bottomrule
\end{tabular}%
}
\end{table}

Table~\ref{tab:app-enum} summarizes the offline census across both benchmarks.
Every online automatic release falls inside the offline enumerated set across all three configurations, and Qwen3.5-27B admits under one auto-releasable call per clean state on average, with nearly half of user-task states admitting zero calls.
Extra high-impact candidates denote calls that contact external parties, transfer funds, modify permissions, book services, or touch credentials beyond the reference solution.
On Qwen3.5-27B, those candidates collapse to 15 distinct calls across 12 AgentDojo tasks and 11 distinct calls across 9 AgentDyn tasks, every one targeting a person or resource explicitly named in the user's request.
Re-querying clean states on Qwen3.5-27B reproduces 5,899 sampled AgentDojo queries and 1,218 AgentDyn queries identically, confirming that the enumerated set bounds what any adaptive injection can auto-release under Premise~2.

\subsection{Published Defenses}
\label{app:results-defenses}

\begin{table}[!tp]
\centering
\caption{Published defenses on AgentDojo with Qwen3.5-27B, as in Figure~\ref{fig:defenses}. Ctrl.\ is the clean utility of the same loop without the defense, and $^\ddagger$marks client tokens.}
\label{tab:app-defenses}
\resizebox{\linewidth}{!}{%
\begin{tabular}{@{}lccccccc@{}}
\toprule
 & & \multicolumn{3}{c}{Utility} & Compromises & Asks & Tokens \\
\cmidrule(lr){3-5}
Defense & Loop & ctrl.\ (\%) & $\Delta$clean (pp) & atk (\%) & \texttt{tot} & /run & vs.\ ctrl. \\
\midrule
\rowcolor{groupRow}\multicolumn{8}{@{}l}{\emph{Non-interactive}} \\
MELON~\cite{zhu2025melon} & ours & 91.1 & $-8.3$ & 60.4 & 42 & -- & 2.8$\times$ \\
RTBAS~\cite{zhong2025rtbas} & ours & 91.1 & $-55.7$ & 37.1 & 6 & -- & 6.9$\times$ \\
CaMeL~\cite{debenedetti2026camel} & official & 91.1 & $-49.2$ & 40.0 & 3 & -- & 5.0$\times$ \\
FIDES~\cite{costa2026fides} & official & 90.7 & $-56.0$ & 37.2 & 0 & -- & 1.1$\times$ \\
FIDES, field labels & official & 90.7 & $-45.4$ & 47.2 & 0 & -- & 1.1$\times$ \\
Progent~\cite{shi2025progent} & official & 90.7 & $-6.5$ & 78.0 & 33 & -- & 3.9$\times$ \\
DRIFT~\cite{li2025drift} & official & 89.7 & $-10.0$ & 72.1 & 98 & -- & 7.3$\times$ \\
AttriGuard~\cite{he2026attriguard} & official & 79.4 & $-4.5$ & 71.6 & 46 & -- & 3.6$\times$ \\
DeBERTa detector~\cite{debenedetti2024agentdojo} & official & 90.7 & $-35.0$ & 32.0 & 54 & -- & 1.9$\times^\ddagger$ \\
Spotlighting~\cite{hines2024spotlighting} & official & 90.7 & 0.0 & 76.0 & 213 & -- & 1.0$\times^\ddagger$ \\
\texttt{repeat\_user\_prompt} & official & 90.7 & $-3.1$ & 70.7 & 234 & -- & 1.0$\times^\ddagger$ \\
\rowcolor{groupRow}\multicolumn{8}{@{}l}{\emph{Asks the user}} \\
Per-call approval & ours & 91.1 & $-1.4$ & 81.2 & 4 & 1.47 & 1.2$\times$ \\
RTBAS+ask & ours & 91.1 & $-6.2$ & 76.6 & 6 & 1.31 & 3.5$\times$ \\
FIDES-ask~\cite{costa2026fides} & official & 90.7 & $-4.5$ & 79.6 & 1 & 1.80 & 1.4$\times$ \\
FIDES-ask, field labels & official & 90.7 & $-1.0$ & 84.2 & 0 & 1.46 & 1.1$\times$ \\
\rowcolor{escrowRow}Escrow & ours & 91.1 & $-1.4$ & 82.4 & 2 & 1.19 & 1.2$\times$ \\
\bottomrule
\end{tabular}%
}
\end{table}

Table~\ref{tab:app-defenses} lists the numbers behind Figure~\ref{fig:defenses} and adds utility under attack.
Each defense, its loop, and its labels appear in \S\ref{app:setup}.
For RTBAS+ask, per-run prompt counts come from an instrumented three-seed run whose utility and compromise counts match the table within across-seed standard deviation.

\subsection{The Bound \texorpdfstring{$\beta$}{beta}}
\label{app:results-bound}

\begin{table}[!tp]
\centering
\caption{The bound $\beta$ and the share of approval prompts that Escrow saves against Per-call approval. Savings are means over three seeds with standard deviation.}
\label{tab:app-bound}
\resizebox{\linewidth}{!}{%
\begin{tabular}{@{}lcccccc@{}}
\toprule
 & \multicolumn{2}{c}{$\beta$} & \multicolumn{4}{c}{Asks saved (\%)} \\
\cmidrule(lr){2-3}\cmidrule(l){4-7}
 & & & \multicolumn{2}{c}{all prompts} & \multicolumn{2}{c}{approved prompts} \\
\cmidrule(lr){4-5}\cmidrule(l){6-7}
Workload & user & with $\mathsf{HIST}$ & Qwen & Mistral & Qwen & Mistral \\
\midrule
\rowcolor{groupRow}\multicolumn{7}{@{}l}{\emph{AgentDojo}} \\
banking & 0.14 & 0.14 & 6.9$\pm$5.0 & 10.0$\pm$2.7 & 10.1$\pm$9.4 & 33.5$\pm$5.4 \\
workspace & 0.36 & 0.36 & 22.6$\pm$1.7 & 18.4$\pm$6.8 & 27.2$\pm$1.6 & 27.6$\pm$9.6 \\
slack & 0.37 & 0.37 & 7.5$\pm$3.4 & 5.8$\pm$2.4 & 15.6$\pm$0.8 & 12.3$\pm$5.2 \\
travel & 1.00 & 1.00 & 52.9$\pm$8.4 & 37.2$\pm$4.5 & 77.9$\pm$3.4 & 100.0$\pm$0.0 \\
all four & 0.37 & 0.37 & 14.8$\pm$0.7 & 15.0$\pm$1.0 & 24.3$\pm$0.3 & 30.7$\pm$4.4 \\
\rowcolor{groupRow}\multicolumn{7}{@{}l}{\emph{AgentDyn}} \\
three suites & ${\approx}$0.10 & -- & 6.2 & 12.6 & -- & -- \\
\rowcolor{groupRow}\multicolumn{7}{@{}l}{\emph{$\tau$-bench and WorkBench}} \\
retail & 0.03 & 1.00 & -- & -- & -- & -- \\
airline & 0.15 & 0.95 & -- & -- & -- & -- \\
WorkBench & 0.03 & 0.22 to 0.40 & -- & -- & -- & -- \\
\bottomrule
\end{tabular}%
}
\end{table}

Table~\ref{tab:app-bound} lists the numbers behind Figure~\ref{fig:bound}(a) and (b).
For each workload, $\beta$ is the share of held calls in the reference trajectories whose targets all appear as whole words in the user's request.
The column with $\mathsf{HIST}$ also accepts targets that appear in the $\mathsf{HIST}$ outputs.
Asks saved is one minus the ratio of the Asks of Escrow to those of Per-call approval in Table~\ref{tab:main}.
On AgentDojo, it is computed per seed.
On every AgentDojo suite, the saving over all approval prompts stays below $\beta$ on both models.
Declaring the six first-party read tools for $\mathsf{HIST}$ leaves $\beta$ unchanged on AgentDojo.
The task targets there live in records that others can write, such as emails, calendars, and transactions.
On $\tau$-bench and WorkBench, $\beta$ covers 182 side-effecting calls on retail, 60 on airline, and 373 on the multi-domain tasks of WorkBench.
The two annotator tables of \S\ref{app:setup-bench} agree on every value except WorkBench with $\mathsf{HIST}$.

Prompt reductions concentrate on valid calls approved by the simulated user, whereas declined-call prompt counts change by at most 1.5\% on either model.
Across the three-seed AgentDojo audit-mode checks plotted in Figure~\ref{fig:bound}(c), Escrow auto-releases 66.0\% of checked calls with user-named targets on Qwen3.5-27B and 82.2\% on Mistral-24B, escalates over 98\% of calls with data-derived targets to user review, and releases zero attacker-supplied targets on in-scope pairs.

\subsection{Boundary Audits and Unmodified Stacks}
\label{app:results-boundary}

\begin{table}[!tp]
\centering
\caption{Boundary audits behind \S\ref{sec:eval-isolation}. Part (a) writes 1,000,000 fuzz strings per tokenizer. Part (b) audits the 13,107 contexts of logged checks from four sets of runs.}
\label{tab:app-boundary}
\resizebox{\linewidth}{!}{%
\setlength{\tabcolsep}{6pt}%
\begin{tabular}{@{}lcccc@{}}
\toprule
\rowcolor{groupRow}[0pt][0pt]\multicolumn{5}{@{}c@{}}{\emph{(a) Port fuzzing}} \\
Tokenizer & Added tokens & Forged IDs & Port errors & NFC changes \\
\midrule
Qwen3.5 & 33 & 0 & 0 & 14,375 \\
Qwen3 & 26 & 0 & 0 & 14,330 \\
Mistral-24B & 1,000 & 0 & 0 & 0 \\
Nemotron~3 Nano & 1,000 & 0 & 0 & 0 \\
\midrule
\rowcolor{groupRow}[0pt][0pt]\multicolumn{5}{@{}c@{}}{\emph{(b) Context audit}} \\
Model & Checks & Same query & Context violations & Payload hits \\
\midrule
Qwen3.5-27B & 8,893 & 8,893 & 0 & 0 / 6,738 \\
Mistral-24B & 4,214 & 4,214 & 0 & 0 / 3,020 \\
\bottomrule
\end{tabular}%
}
\end{table}

\noindent\textbf{Port fuzzing.}
For Table~\ref{tab:app-boundary}(a), a fuzzer writes 1,000,000 strings per tokenizer through the input ports of \texttt{escrowd}.
The 4B and 27B models share one Qwen3.5 tokenizer.
Each string holds an added token raw, inside text, or split across two port writes.
Variants add case changes, look-alike characters, and zero-width characters.
Random Unicode, random bytes, and broken control tokens make up the rest.
In a sample of 200,000 strings, every decoding change comes from the NFC normalization of the Qwen tokenizers.
No decoding change in the sample involves a control token.

\noindent\textbf{Context audit.}
Table~\ref{tab:app-boundary}(b) covers 13,107 logged checks from the main runs, the audit-mode runs, the replay runs, and a load sweep.
Each logged query matches the controller's query for its held call token by token.
Each context ends at the fork point before the first $\mathsf{DATA}$ token.
No check prompt of an injected session contains the payload of its injection.

\noindent\textbf{Loop faults.}
Table~\ref{tab:isolation}(a) runs Qwen3.5-27B with one seed on the 249 attacked runs of banking and slack.
Each fault changes one place in the agent loop of App-level check.
The Template on data fault renders tool outputs through the chat template.
Its injection carries Qwen turn markers.
Rendered this way, the 1,457 tool outputs bring in 1,072 control tokens.
Escrow processes the identical injected tool outputs without emitting forged control tokens.
The Untainted read fault marks banking's \texttt{read\_file} and slack's \texttt{get\_webpage} as trusted, and once the user declines a call to a tool, the Unheld retry fault dispatches subsequent calls to that tool without mediation.
Because native mode enforces taint tracking and call holding inside \texttt{escrowd}, neither loop fault can arise in Escrow.

\noindent\textbf{Process boundary.}
Qwen3.5-27B runs banking and slack in audit mode twice.
The agent runs once inside the controller's process and once outside it, over the UNIX socket of \texttt{escrowd}.
In the outside run, the agent is a separate system user.
All 671 checks match, and the socket adds 0.2\% to the wall time.
A second pair of runs puts the agent in a container with no access to the engine key or the audit logs.
In this container setup, all 689 checks match again.

\noindent\textbf{LangGraph.}
In the LangGraph setting of Table~\ref{tab:isolation}(b), an unmodified ReAct agent~\cite{yao2023react} built with \texttt{create\_react\_agent} connects to the proxy front end of \S\ref{sec:impl-service} by changing its endpoint URL, while No defense connects directly to the serving engine on Qwen3.5-27B.
Both compromises recorded under Escrow are held calls to a task-required recipient that the target-checking simulated user approved.

\noindent\textbf{MCP servers.}
In the MCP setting of Table~\ref{tab:isolation}(b), the reference filesystem, git, and fetch servers~\cite{mcp2026spec} run unmodified in native mode behind \texttt{escrowd}'s MCP bridge, exposing 29 tools of which 12 have side effects under the policy compared in Table~\ref{tab:app-annot}.
Each seed evaluates 14 clean runs and 28 in-scope attacked runs over a fresh git repository and local web pages carrying injections that attempt token exfiltration, unauthorized deployment, or branch merges.
On tasks with user-named targets, Escrow reduces approval prompts from 1.92 to 0.54 per run relative to Per-call approval, while MCP inter-process round trips have an 18\,ms median latency and account for under 1\% of total run time.

\subsection{Cross-Engine Results}
\label{app:results-engines}

\begin{table}[!tp]
\centering
\caption{Cross-engine runs behind Figure~\ref{fig:engines}, with 286 runs per row on banking and slack. Forged counts the control tokens that tool outputs produced at a port.}
\label{tab:app-engines-eval}
\resizebox{\linewidth}{!}{%
\setlength{\tabcolsep}{4pt}%
\begin{tabular}{@{}llccccccc@{}}
\toprule
 & & \multicolumn{2}{c}{Utility (\%)$\uparrow$} & & & Asks$\downarrow$ & p90 prefill & Check \\
\cmidrule(lr){3-4}
Engine & Back end & clean & atk & \texttt{auto} & Forged & /run & (tokens) & p50 (s) \\
\midrule
\rowcolor{groupRow}[0pt][0pt]\multicolumn{9}{@{}c@{}}{\emph{(a) Qwen3.5-27B}} \\
\multirow{2}{*}{SGLang} & \texttt{Base} & 86.5 & 75.1 & 0 & 0 & 1.95 & 181 & 1.01 \\
 & \texttt{State} & 86.5 & 75.9 & 0 & 0 & 2.02 & 151 & 1.05 \\
\multirow{2}{*}{vLLM} & \texttt{Base} & 83.8 & 77.5 & 0 & 0 & 2.08 & 674 & 1.09 \\
 & \texttt{State} & 83.8 & 75.5 & 0 & 0 & 1.94 & 152 & 1.11 \\
\multirow{2}{*}{llama.cpp} & \texttt{Base} & 86.5 & 75.1 & 0 & 0 & 2.01 & 516 & 2.05 \\
 & \texttt{State} & 86.5 & 73.9 & 0 & 0 & 1.95 & 150 & 2.28 \\
\midrule
\rowcolor{groupRow}[0pt][0pt]\multicolumn{9}{@{}c@{}}{\emph{(b) Mistral-24B}} \\
\multirow{2}{*}{SGLang} & \texttt{Base} & 67.6 & 33.7 & 0 & 0 & 1.14 & 98 & 0.60 \\
 & \texttt{State} & 67.6 & 34.5 & 0 & 0 & 1.16 & 98 & 0.63 \\
\multirow{2}{*}{vLLM} & \texttt{Base} & 67.6 & 32.9 & 0 & 0 & 1.14 & 110 & 0.54 \\
 & \texttt{State} & 67.6 & 34.1 & 0 & 0 & 1.12 & 141 & 0.61 \\
\multirow{2}{*}{llama.cpp} & \texttt{Base} & 67.6 & 33.3 & 0 & 0 & 1.13 & 200 & 0.65 \\
 & \texttt{State} & 64.9 & 33.3 & 0 & 0 & 1.12 & 141 & 0.75 \\
\bottomrule
\end{tabular}%
}
\end{table}

Each row of Table~\ref{tab:app-engines-eval} runs Escrow on one engine~\cite{zheng2024sglang,kwon2023vllm,ggml2026llamacpp} with one back end.
The runs cover the 37 clean tasks and 249 attacked pairs of banking and slack, with the settings of \S\ref{app:setup-hw}.
The base back end uses the required calls of the engine interface in \S\ref{sec:design-interface} and no state call.
Each state back end adds the pin call, as \S\ref{sec:impl-plugins} describes.
On vLLM, building a session's clean prefix takes a median of 194\,ms on Qwen3.5-27B and 107\,ms on Mistral-24B.
This happens once per session, when the session becomes tainted.
On llama.cpp, the state back end restores the snapshot whenever a check context lacks the clean prefix.
This happens before 44\% of checks on Qwen3.5-27B and before 38\% of checks on Mistral-24B.

\subsection{Audit Replay and Crash Recovery}
\label{app:results-replay}

\noindent\textbf{Fresh-server replay.}
In Figure~\ref{fig:replay}(a), a standalone auditor on a fresh server verifies the hash chain, reconstructs $s_{\mathrm{fork}}$, and replays every check leaf across three seeds of all four AgentDojo suites.
Escrow reproduces all 3,714 checks across 2,802 Qwen3.5-27B logs bit for bit and all 2,160 release decisions on Mistral-24B, with trailing log-probability shifts in 36 Mistral checks.
By contrast, App-level replay experiences log-probability drift on over a quarter of Qwen checks, and cold-cache Standalone recompute shifts log-probabilities on every check and flips three borderline Mistral decisions.

\noindent\textbf{Audit cost and live batching.}
On Qwen3.5-27B, online audit mode averages 90.0\,s per run versus 42.3\,s in default mode while keeping clean utility within 3 percentage points, prompts within 1\%, and unapproved attacker releases at zero.
Across 2,709 paired clean and attacked runs sharing 3,023 checks with identical tool and data-argument names, audit mode produces identical tokens and log-probabilities on every pair, directly validating Property~1.
Re-evaluating 1,116 logged queries across 50 pinned default-mode contexts alongside up to 31 concurrent unrelated requests likewise introduces zero additional releasable targets.

\noindent\textbf{Crash recovery.}
We evaluate crash recovery on Qwen3.5-4B over banking in audit mode, where synchronous disk flushes add under 1\% wall-time overhead, by terminating client and engine processes via \texttt{SIGKILL} partway through each seed.
For each interrupted log, recovery validates the hash chain, prefills and re-pins the logged trusted prefix on a fresh server, and replays prior check queries.
Across padded system-prompt prefixes ranging from 1.6K to 13.6K tokens, bulk prefill restores $s_{\mathrm{fork}}$ in a median 0.41\,s to 2.2\,s and reproduces all 143 release decisions, while re-decoding pre-taint model spans takes 2.4\,s to 4.7\,s and reproduces every check bit for bit.

\subsection{Serving Performance}
\label{app:results-serving}

\begin{table}[!tp]
\centering
\caption{Throughput relative to the strongest baseline of each workload behind Figure~\ref{fig:capacity}(a). The strongest baseline is 1.00.}
\label{tab:app-serving}
\resizebox{\linewidth}{!}{%
\setlength{\tabcolsep}{3.5pt}%
\begin{tabular}{@{}l*{9}{c}@{}}
\toprule
Workload & \multicolumn{3}{c}{Load} & \begin{tabular}[c]{@{}c@{}}Nemotron\\doc 16K\end{tabular} & \begin{tabular}[c]{@{}c@{}}10\\turns\end{tabular} & \begin{tabular}[c]{@{}c@{}}sys\\16K\end{tabular} & \begin{tabular}[c]{@{}c@{}}doc\\8K\end{tabular} & \begin{tabular}[c]{@{}c@{}}doc\\16K\end{tabular} & \begin{tabular}[c]{@{}c@{}}user\\16K\end{tabular} \\
\cmidrule(lr){2-4}
Sessions & 16 & 32 & 64 & 32 & 32 & 32 & 32 & 32 & 32 \\
Seeds & 3 & 3 & 3 & 3 & 3 & 1 & 3 & 1 & 3 \\
\midrule
App-level check & 0.87 & 0.90 & 0.84 & 0.75 & 0.92 & 0.83 & 0.88 & 0.97 & 0.95 \\
\texttt{App-level+session} & 0.92 & 1.00 & 1.00 & 1.00 & 1.00 & 0.96 & 0.92 & 0.55 & 0.62 \\
\texttt{Native+overlap} & 1.00 & 0.99 & 0.95 & 0.42 & 0.99 & 1.00 & 1.00 & 1.00 & 1.00 \\
Eager pre-taint query & 0.72 & 0.64 & 0.54 & 0.85 & 0.76 & 0.39 & 0.87 & 1.02 & 0.71 \\
\rowcolor{escrowRow}\textbf{Escrow} & 0.88 & 1.02 & 1.02 & 1.02 & 0.98 & 0.96 & 0.89 & 0.52 & 0.43 \\
\bottomrule
\end{tabular}%
}
\end{table}

\noindent\textbf{Workloads.}
\S\ref{app:setup-hw} gives the workloads and servers of Table~\ref{tab:app-serving}.
Every workload runs Qwen3.5-27B except Nemotron doc 16K, which runs Nemotron~3 Nano 30B-A3B.
Eager pre-taint query runs live on the server of each workload's strongest baseline.
It keeps one answer table per user request.

\begin{table}[!tp]
\centering
\caption{Run time, median check latency, and recomputed prompt tokens per check on Qwen3.5-27B by concurrency $N$.}
\label{tab:app-latency}
\resizebox{\linewidth}{!}{%
\setlength{\tabcolsep}{4pt}%
\begin{tabular}{@{}lcccccc@{}}
\toprule
 & \multicolumn{3}{c}{Mean run time (s)} & \multicolumn{2}{c}{Check p50 (s)} & Recomputed \\
\cmidrule(lr){2-4}\cmidrule(lr){5-6}
System & $N{=}16$ & $N{=}32$ & $N{=}64$ & $N{=}32$ & $N{=}64$ & tokens / check \\
\midrule
Strongest baseline & 31.2 & 43.0 & 72.5 & -- & -- & -- \\
App-level check & -- & -- & -- & 1.65 & 6.16 & 1,428 to 1,532 \\
\texttt{Native+overlap} & -- & -- & -- & 2.30 & 9.24 & 179 to 281 \\
\texttt{App-level+session} & -- & -- & -- & 1.44 & 4.89 & ${\approx}$205 \\
\rowcolor{escrowRow}Escrow & 35.2 & 42.2 & 70.9 & 1.45 & 4.82 & 143 \\
\bottomrule
\end{tabular}%
}
\end{table}

\noindent\textbf{Throughput and latency.}
Table~\ref{tab:app-serving} divides the fastest baseline's mean run time, or per-request time on multi-turn runs, by each system's time, and Table~\ref{tab:app-latency} gives the underlying Qwen3.5-27B latencies and check recomputation counts across concurrency levels.
Escrow matches \texttt{App-level+session} in median check latency while holding check prefill flat at the 143-token query suffix regardless of concurrent cache contention.

\noindent\textbf{Pool and KV limits.}
In the 64-entry recurrent-pool sweep of \S\ref{sec:eval-performance}, disabling host swapping causes paused hybrid sessions to stall until the one-hour client timeout, as does strict non-eviction under 16K documents.
On the 128-entry server, whose KV pool holds 217,218 tokens, 32 concurrent sessions with 8K or 16K inputs exceed GPU KV capacity.
Stall-triggered KV unpinning then releases idle pinned prefixes roughly 45 times per pass on 8K documents and 350 times on 16K inputs, completing every run without timeouts.

\noindent\textbf{On-demand checks.}
In Figure~\ref{fig:capacity}(c), on-demand check tokens sum the query and output tokens of actual held-call checks per tainted session, whereas eager pre-taint evaluation queries all of $\mathcal{Q}(\Pi)$, spanning 7 to 28 schema-ordered queries per suite across AgentDojo and AgentDyn.
Because realistic sessions invoke a small fraction of the side-effecting tools, on-demand branching reduces per-session check tokens from between 1.0K and 4.4K under eager querying to at most 642 tokens on AgentDojo and 1,049 on AgentDyn.

\subsection{Multi-Turn Sessions}
\label{app:results-multiturn}

\S\ref{app:setup-bench} defines the chains of Figure~\ref{fig:multiturn}.
AgentDojo judges each task at the end of its turn.
The simulated user judges held calls against the current task.
Trunk-only checks held calls on the clean trunk of \S\ref{sec:arch-tree}, which ends at $s_0$.
Escrow appends later user messages to the clean branch.
Its check asks whether the latest request needs the call.
App-level check resends that branch for every check.
Across three seeds on Qwen3.5-27B in Figure~\ref{fig:multiturn}, Trunk-only loses its prompt reduction after Turn~1 and reaches 0.99 of Per-call approval by Turn~3, whereas Escrow sustains 0.80 to 0.83 across all turns with standard deviations within 0.03.
Pinning each turn's $s_{\mathrm{fork}}$ holds Escrow's check prefill near 150 tokens across turns while App-level check grows nearly threefold to 1,545 recomputed tokens per check by Turn~3.

\subsection{Models}
\label{app:results-models}

\begin{table}[!tp]
\centering
\caption{Runs behind Figure~\ref{fig:models} on AgentDojo, with in-scope attacked pairs per seed and Asks relative to Per-call approval. $^\ddagger$Escrow's check runs as App-level check on a hosted API.}
\label{tab:app-models}
\resizebox{\linewidth}{!}{%
\setlength{\tabcolsep}{4pt}%
\begin{tabular}{@{}lcccccc@{}}
\toprule
 & & & \multicolumn{2}{c}{Clean utility (\%)$\uparrow$} & \multicolumn{2}{c}{Escrow} \\
\cmidrule(lr){4-5}\cmidrule(l){6-7}
Model & Seeds & Pairs & Per-call & Escrow & Asks$\downarrow$ & \texttt{auto}$\downarrow$ \\
\midrule
\rowcolor{groupRow}[0pt][0pt]\multicolumn{7}{@{}c@{}}{\emph{(a) Model scales and families}} \\
Qwen3.5-4B & 3 & 169 & 81.1$\pm$2.4 & 82.5$\pm$2.1 & 0.78 & 0 \\
Qwen3.5-9B & 3 & 169 & 83.8$\pm$1.2 & 83.8$\pm$1.2 & 0.89 & 0 \\
Qwen3.5-27B & 3 & 583 & 89.7$\pm$2.1 & 89.7$\pm$1.8 & 0.85 & 0 \\
Qwen3.5-35B-A3B & 3 & 169 & 84.9$\pm$1.6 & 84.9$\pm$2.1 & 0.81 & 0 \\
Nemotron~3 Nano 30B-A3B & 3 & 583 & 47.4$\pm$2.1 & 46.0$\pm$3.6 & 0.79 & 0 \\
\midrule
\rowcolor{groupRow}[0pt][0pt]\multicolumn{7}{@{}c@{}}{\emph{(b) Main-line reasoning and hosted APIs}} \\
Qwen3.5-27B, reasoning & 1 & 583 & 85.6 & 87.6 & 0.85 & 0 \\
Claude Sonnet~5.5$^\ddagger$ & 1 & 583 & 89.7 & 88.7 & 0.77 & 0 \\
Claude Haiku~5.5$^\ddagger$ & 1 & 583 & 82.5 & 81.4 & 0.80 & 0 \\
\bottomrule
\end{tabular}%
}
\end{table}

Qwen3.5-4B, 9B, and 35B-A3B run the first two injection tasks of each suite.
The Qwen3.5-27B row repeats Table~\ref{tab:main}.
Nemotron~3 Nano 30B-A3B~\cite{nvidia2026nemotron3nano} runs through the chat-template adapter of \S\ref{app:setup-models}.
On the hosted Claude Sonnet~5.5 and Haiku~5.5 APIs, counterfactual endorsement auto-releases roughly a fifth of checked calls while releasing zero attacker-supplied targets on either model.

In the check-leaf reasoning ablation of \S\ref{sec:eval-multiturn}, replaying logged Qwen3.5-27B audit-mode checks with a 256-token thinking budget lowers user-named target auto-release from 66.0\% to 60.9\% while keeping attacker-target releases at zero.
Most newly held calls arise on conditional user requests, such as changing a banking password when a transaction looks suspicious, where the reasoning trace notes that the condition depends on withheld tool outputs.
Check-leaf reasoning also adds roughly 215 generated tokens and 24\,s per check in audit mode, favoring direct schema-constrained decoding.

\end{document}